\documentclass[usenatbib]{mnras}
\RequirePackage{rotating}
\usepackage{dcolumn}
\usepackage{bm}
\usepackage{lscape}
\usepackage{natbib}
\usepackage{graphicx}
\graphicspath{ {kids_ims} {model_ims} {post_thes_ims} {new_ims_26sep} {im_30Oct} {13Nov} }
\usepackage{amsmath}
\usepackage{hyperref}
\usepackage{float}
\usepackage{siunitx}
\usepackage{subcaption}
\usepackage{braket}
\usepackage{listings}
\usepackage{color}
\usepackage[flushleft]{threeparttable}
\usepackage{pdflscape}

\definecolor{dkgreen}{rgb}{0,0.6,0}
\definecolor{gray}{rgb}{0.5,0.5,0.5}
\definecolor{mauve}{rgb}{0.58,0,0.82}

\begin{document}

\twocolumn

\title[WAVES Photometry Catalogue]{Wide Area VISTA Extragalactic Survey (WAVES): The photometric input catalogue and the ultra-violet to mid-infrared galaxy counts }
\author[Bellstedt et al.] 
{Sabine Bellstedt$^1$, 
Simon P.\,Driver$^1$, 
Aaron S.\,G.\,Robotham$^1$,  
Jochen Liske$^2$, \newauthor
Luke J. M. Davies$^1$,
Angus H. Wright$^3$, 
Andrej Dvornik$^{3}$, 
Konrad Kuijken$^{4}$,  \newauthor  
Jon Loveday$^{5}$,  
Nicola R. Napolitano$^{6}$, 
Will J. Sutherland$^{7}$,  
Marilena Spavone$^{8}$,  \newauthor 
Ivan Baldry$^9$, 
Elmo Tempel$^{10}$,
Robin H. W. Cook$^{1}$,   
Jessica E. Thorne$^{1}$,  \newauthor 
Sam Philipsborn$^{5}$, 
Behnood Bandi$^{5}$,  
Todd Cook$^{5}$, 
Adam Marshall$^{1}$, 
Scott Tompkins$^{1}$,   \newauthor 
Maciej Bilicki$^{11}$,
Kenneth Duncan$^{12}$, 
Gursharanjit Kaur$^{11}$, 
Trystan S. Lambert$^{1}$, \\
$^1$ International Centre for Radio Astronomy Research (ICRAR), University of Western Australia, Crawley, WA 6009, Australia \\
$^2$ Hamburger Sternwarte, Universit\"at Hamburg, Gojenbergsweg 112, 21029 Hamburg, Germany \\
$^3$ Faculty of Physics and Astronomy, Astronomical Institute (AIRUB), Ruhr University Bochum, D-44780 Bochum, Germany \\
$^4$ Leiden Observatory, Leiden University, PO Box 9513, 2300 RA Leiden, The Netherlands \\
$^5$ Astronomy Centre, University of Sussex, Falmer, Brighton BN1 9QH, UK\\
$^6$ Department of Physics E. Pancini, University Federico II, Via Cinthia 6, 80126-I, Naples, Italy \\
$^{7}$ School of Physical and Chemical Sciences, Queen Mary University of London, Mile End Road, London E1 4NS, UK \\
$^{8}$ INAF, Astronomical Observatory of Capodimonte, Salita Moiariello 16, I-80131 Naples, Italy \\
$^9$ Astrophysics Research Institute, Liverpool John Moores University, 146 Brownlow Hill, Liverpool, L3 5RF, UK \\
$^{10}$ Tartu Observatory, University of Tartu, Observatooriumi 1, 61602 Tõravere, Estonia \\
$^{11}$ Center for Theoretical Physics, Polish Academy of Sciences, al. Lotników 32/46, 02-668 Warsaw, Poland \\
$^{12}$ Institute for Astronomy, University of Edinburgh, Blackford Hill, Edinburgh EH9 3HJ, United Kingdom \\
}


\pubyear{2026} \volume{000}


\maketitle
\label{firstpage}

\vspace{-2.0cm}

\begin{abstract}
We present the multi-wavelength photometric catalogue that has been derived to facilitate target selection for the Wide Area VISTA Extragalactic Survey (WAVES), a spectroscopic redshift survey to be carried out on the 4-metre Multi Object Spectroscopic Telescope (4MOST). The photometric catalogue spans 13 wavelength bands from the far-UV to mid-infrared ($FUV,NUV,u,g,r,i,Z,Y,J,H,K_{\rm s},W1,W2$), and has a coverage of $\sim$1,200 square degrees over 6 distinct fields. The source-finding code \textsc{ProFound} is used to detect sources in an $r$+$i$+$Z$+$Y$ stacked image, and the segmentation maps from these detections used to extract multi-wavelength photometry in all bands. Substantial postprocessing of the source catalogue is applied to conduct artefact flagging, stellar, ghost, and foreground masking, fibre magnitude computation, astrometric correction, and duplicate flagging. Furthermore we present a template matching-based technique to conduct star/galaxy separation in the catalogue to a depth of $Z<22$. Finally, we present the galaxy number counts in each wavelength band. The eventual catalogues described in this work contain 130,848,052 detections in total, including 79,455,239 unique non-masked astrophysical objects. 
\end{abstract}

\section{Introduction}
The Wide Area VISTA Extra-galactic Survey (WAVES\footnote{\url{https://wavesurvey.org/}}, \citealt{driver2019}) is a new spectroscopic redshift survey of approximately 2\,million targets, to be conducted with the European Southern Observatory's 4-metre Multi-Object Spectroscopic Telescope (4MOST\footnote{\url{https://4most.eu/}}) commencing late 2026. WAVES is one of 10 consortium and 15 community surveys that will be conducted in parallel over 4MOST's first five years of operation. For details of the science objectives of these surveys and their sub-surveys, which span Galactic and Extra-galactic astronomy, see the individual survey articles posted in the ESO Messenger issues No.\,175 and 190. For details as to how these surveys can be conducted as one see the optimal tiling approach outlined in \cite{tempel2020}.

4MOST itself \citep{dejong2011} is a major modification of the ESO VISTA telescope \citep{sutherland2015} from a near-infrared imaging facility to a multi-object spectroscopic survey facility. This modification and upgrade has been overseen by the 4MOST Consortium led from the Astrophysics Institute of Potsdam. Details of the modifications to VISTA and the design of the 4MOST elements are given in \citet{dejong2012,dejong2014,dejong2016}. Details of the fibre-positioning system built by Astralis\footnote{\url{https://astralis.org.au}} labs are given in \cite{brzeski2018}. All modifications were completed during 2025, followed by commissioning and survey program validation, with routine survey operations commencing in late 2026.

The WAVES survey \citep{driver2016,driver2019} is the largest of the extra-galactic surveys in 4MOST, using roughly 36 per cent of the available grey and dark-time fibre-optic hours, and builds on the legacy of the 2dFGRS \citep{colless2001}, SDSS \citep{york2000} and GAMA \citep{driver2011,driver2022} programs conducted at the Siding Spring (Australia) and Apache Point Observatories (US). WAVES' broad objective is to advance the study of the evolution of galaxies, galaxy groups and large scale-structure to very low stellar-mass ($M_{*,{\rm lim}} \approx 10^6 M_{\odot}$), and halo-mass ($M_{h,{\rm lim}} \approx 10^{11}M_{\odot}$) limits and for moderate stellar-mass ($M_{*,{\rm lim}} \approx 10^9 M_{\odot}$) and halo-mass ($M_{h,{\rm lim}} \approx 10^{13}M_{\odot}$)limits out to intermediate redshifts ($z<0.8$). Details of the science objectives are provided in \citep{driver2016,driver2019} and the latest details on the survey design and progress are available at \url{http://wavesurvey.org}.

At this time a number of new spectroscopic surveys programs have or are about to commence. Together these programs will transform our understanding of our Universe as they take us from $\sim6$ million known redshifts to over $\sim60$ million redshifts. Notable surveys are HectoSpec \citep{fabricant2005}, DESI \citep{dey2019} and WEAVE \citep{jin2024} being conducted on 4-metre facilities, and ESO MOONS \citep{maiolino2020} and Subaru PFS \citep{takada2014}  being conducted on 8 metre facilities. The former typically covers very wide areas at low to intermediate redshifts, while the latter represent deep forays into the high-z Universe that build upon surveys such as VVDS \citep{lefevre2005}, zCOSMOS \citep{lilly2007}, DEEP2 \citep{newman2013}, VIPERS \citep{guzzo2014} and DEVILS \citep{davies2018, davies2025}. Also worth highlighting are the upcoming grism (low-resolution) programs focused on specific emission-lines at specific redshifts such as those that will be conducted by the ESA Euclid \citep{euclidcollaboration2023} and NASA Roman \citep{gong2020} space telescopes, or linear variable filters such as the NASA SPHEREx mission \citep{feder2024}. 

\begin{figure*}
	\centering     
	\includegraphics[width=\linewidth]{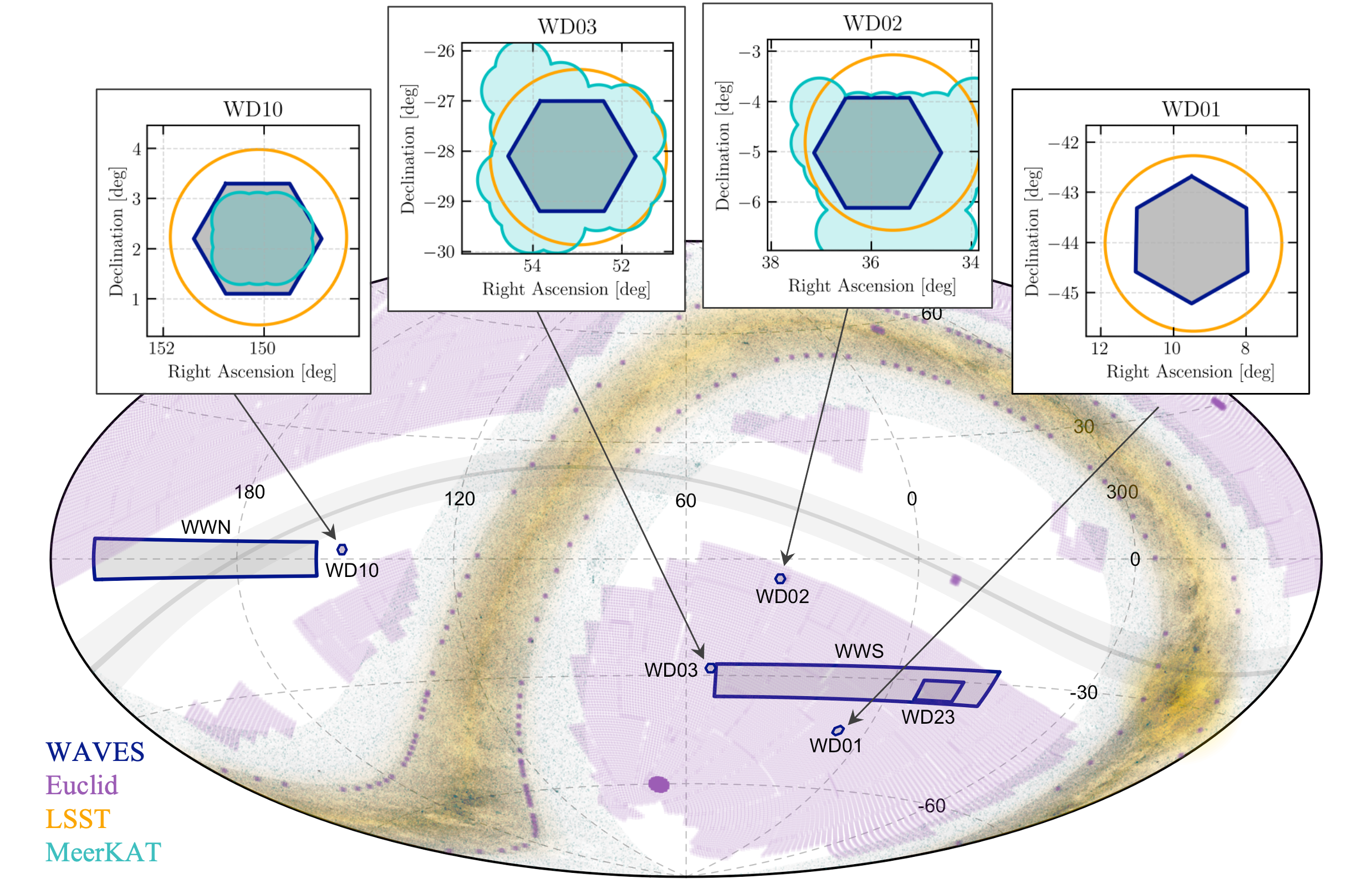}
	\caption{An Aitoff projection highlighting the locations of the WAVES survey regions in dark blue. The Galactic plane is shown in yellow (with Gaia DR3 sources overplotted for reference), the ecliptic in grey, and Euclid coverage in purple. Upper panels show the individual WAVES Deep Drill field regions (hexagons) with the LSST deep drill fields in orange and the MeerKAT survey areas in cyan. }
	 \label{fig:footprint}
\end{figure*}

WAVES stands apart from the majority of these surveys in a couple of ways, but most notably it is designed to be a multi-pass high-completeness spectroscopic survey (i.e. $>$90\% spectroscopic completeness) with minimal pre-selection (simple photo-z cuts but otherwise flux limited to around $m_Z = 21.1 - 21.25$) and confined to sky regions with supporting panchromatic imaging from X-ray to radio wavelengths (eROSITA, GALEX, VST, VISTA, WISE, Herschel, ASKAP, MeerKAT, ATCA, MWA)\footnote{A glossary of the acronyms used in this paper has been provided in Table \ref{tab:acronym}. }. The requirement for high-completeness renders WAVES inefficient, compared to single-pass low-completeness, for dark energy studies as significantly less volume is surveyed in the same time than for a sparse survey program. However, conversely, WAVES is optimal for the study of galaxy haloes \citep[for example][]{robotham2011, driver2022a}, merger rates \citep[for example][]{davies2015, fuentealba-fuentes2025}, and large scale structure mapping \citep[for example][]{alpaslan2014a} where high-completeness is critical to confirm pair membership or identify a low halo-mass group. 
An instructive thought experiment is to ask how complete a survey needs to be able to detect the Milky Way Group at some appreciable redshift, or even the Andromeda-Milky Way pair. WAVES is uniquely designed to be a study of both haloes and pairs, with the two headline goals being the measurement of the halo mass function, to very low halo masses locally, and  measurement of the predicted evolution of the high-mass end of the halo mass function to $z=0.8$, see for example figure 1 of \citet{driver2022a}. Note that neither of these goals can be achieved through photometric or grism redshifts as one requires $\Delta z/(1+z) < |0.0010|$  ($\Delta v < |30|$ km/s) to identify bound pairs and very low mass haloes. The comprehensive panchromatic and high spatial resolution data then makes spectral energy analysis \citep{bellstedt2020b,bellstedt2021, bellstedt2025, thorne2021, thorne2022, thorne2022a} and structural decompositions \citep{bellstedt2024, cook2020, cook2025} possible for galaxy-pairs and halo members.

In detail WAVES contains 6 sub-surveys, the three original WAVES sub-surveys (Wide, Deep and DDF) plus 3 community surveys that are co-located on the sky (ORCHIDSS, StePS and 4C3R2). Table \ref{tab:subsurveys} shows basic information for these 6 sub-surveys including their exact footprint specifications. These subsumed surveys are aligned in terms of their footprints on the sky, and in particular are aligned with the survey regions of notable ESO VST and VISTA Public Surveys, including: KiDS, KiDZ and VOICE, and VIKING, VIDEO, UltraVISTA, and VEILS, plus directly acquired data by us to ensure complete coverage in $u/g/r/i/Z/Y/J/H/K_{\rm s}$ filters. For more details on the WAVES community sub-surveys please read ESO Messenger issue 190.

In this paper we outline the collation and standardisation of these data and the construction of the WAVES photometry catalogues from which each of the 6 sub-surveys will select their spectroscopic samples. Section \ref{sec:Data} outlines the collation of data, and Section \ref{sec:CatalogueConstrunction} presents the extraction of photometric measurements from the imaging, as well as the postprocessing of the data, including artefact flagging, masking, and astrometric correction. 
Section \ref{sec:StarGalaxySep} outlines the approach taken to star-galaxy classification, and Section \ref{sec:verif} presents a series of validations and checks on the catalogues. 
Finally, Section \ref{sec:NumberCounts} presents the resulting galaxy number-counts, which are useful for ongoing extra-galactic background light studies (in combination with deep HST and JWST data, see for example \citealt{tompkins2026}).
Other aspects of the WAVES spectroscopic target selection (including the photo-z values for selection) will be outlined in future papers (for example Kaur et al. in prep., Suelves et al. in prep.)

All magnitudes throughout this paper are in the $AB$ system with filters as defined in the standard GALEX, VST, VISTA and WISE systems.
Whilst the work presented in this paper does not require a specific cosmology, the standard WAVES cosmology assumed in derived work will be close analogues of \citet{planckcollaboration2020}. 

\begin{table*}
	\begin{threeparttable}
\caption{The WAVES sub-surveys extents and selections.   }
\label{tab:subsurveys}
\begin{tabular}{| l|c | c|c|c|c|c|c|} \hline
Regions & Name & RA$^\dagger$ & Dec$^\dagger$ & Area & Rotation$^*$ & photo-z limit & mag limit  \\ 
          &   & (deg) & (deg) & (sq deg) & (deg) &  & ($Z$-band mag) \\ \hline
WAVES-Wide North & WWN & $157.25$, $225.0$ & $-3.95$, $+3.95$ & $535$ & - & $0.2$ & $21.1$ \\
WAVES-Wide South & WWS & $330.0$, $51.6$ &  $-35.6$, $-27.0$ & $599$ & - & $0.2$ & $21.1$ \\
WAVES-Deep G23 & WD23 & $339.0$, $351.0$ &  $-35.0$, $-30.0$ & $\sim 50$ & - & $0.8$ & $21.25$ \\
WAVES-Deep DDF1 (ELAIS-S1) & WD01 & $9.50$ & $-43.95$ & 4.17  & 0 & $0.8$ & $21.25$ \\
WAVES-Deep DDF2 (XMMLSS) & WD02 & $35.875$ &  $-5.025$ & 4.17 & 30 & $0.8$ & $21.25$ \\
WAVES-Deep DDF3 (ECDFS) & WD03 & $53.125$ &  $-28.1$ & 4.17 & 30 & $0.8$ &  $21.25$  \\
WAVES-Deep DDF4 (COSMOS) &WD10 &  $150.125$ &  $+2.20$ & 4.17 & 30 & $0.8$ & $21.25$  \\ \hline
\end{tabular}
\begin{tablenotes}
\item $^\dagger$ Deep Drill Field pointings are single field AESOP hexagons with vertices as defined in Table \ref{tab:vertices}. As such, the coordinates of the Wide and G23 regions are provided as RA and Declination ranges, whereas for the DDF regions only the central coordinates are provided of the pointing.
\item $^*$ Rotation values are provided for the DDF regions, and refer to the rotation angle of the AESOP instrument. 
\end{tablenotes}
\end{threeparttable}
\end{table*}

\begin{table*}
\caption{The AESOP hexagon vertices of the WAVES Deep Drill Fields. }
\begin{tabular}{|c|c|c|c|} \hline
\multicolumn{4}{|c|}{RA (deg), Dec (deg)} \\ \hline
WD01 & WD02 & WD03 & WD10 \\ \hline
9.500000, -42.683240 & 35.240129, -3.927954 & 52.414122, -27.002954 &149.490570, 3.297046 \\
11.007814, -43.316620 & 36.509871, -3.927954 & 53.835877, -27.002954 &150.759430, 3.297046 \\
11.040298, -44.583380 & 37.146647, -5.025000 & 54.561029, -28.100000 &151.392694, 2.200000 \\
9.500000, -45.216760 & 36.512013, -6.122046 & 53.850565, -29.197046 &150.758497, 1.102954 \\
7.959702, -44.583380 & 35.237987, -6.122046 &  52.399435, -29.197046 &149.491503, 1.102954 \\
7.992186, -43.316620 &  34.603353, -5.025000 &  51.688971, -28.100000 &148.857306, 1.102954 \\ \hline
\end{tabular}
\label{tab:vertices}
\end{table*}

\begin{figure}
	\centering     
	\includegraphics[width=\columnwidth]{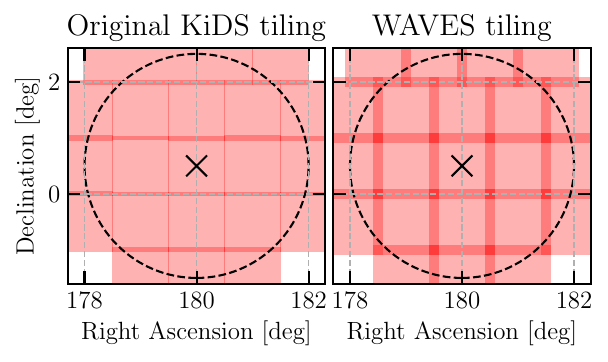}
	\caption{The original KiDS DR5 tiles (left) are re-swarped (right) to provide larger overlap regions (darker shaded areas), a coarser pixel scale ($0.2'' \rightarrow 0.3''$) as well as fold in the DMAG corrections, Galactic extinction corrections, and re-scaling of the pixel data to a magnitude zero-point of 23.9 (i.e., ADUs in Janskys). }
	\label{fig:kidstiling}
\end{figure}

\begin{figure}
	\centering     
	\includegraphics[width=85mm]{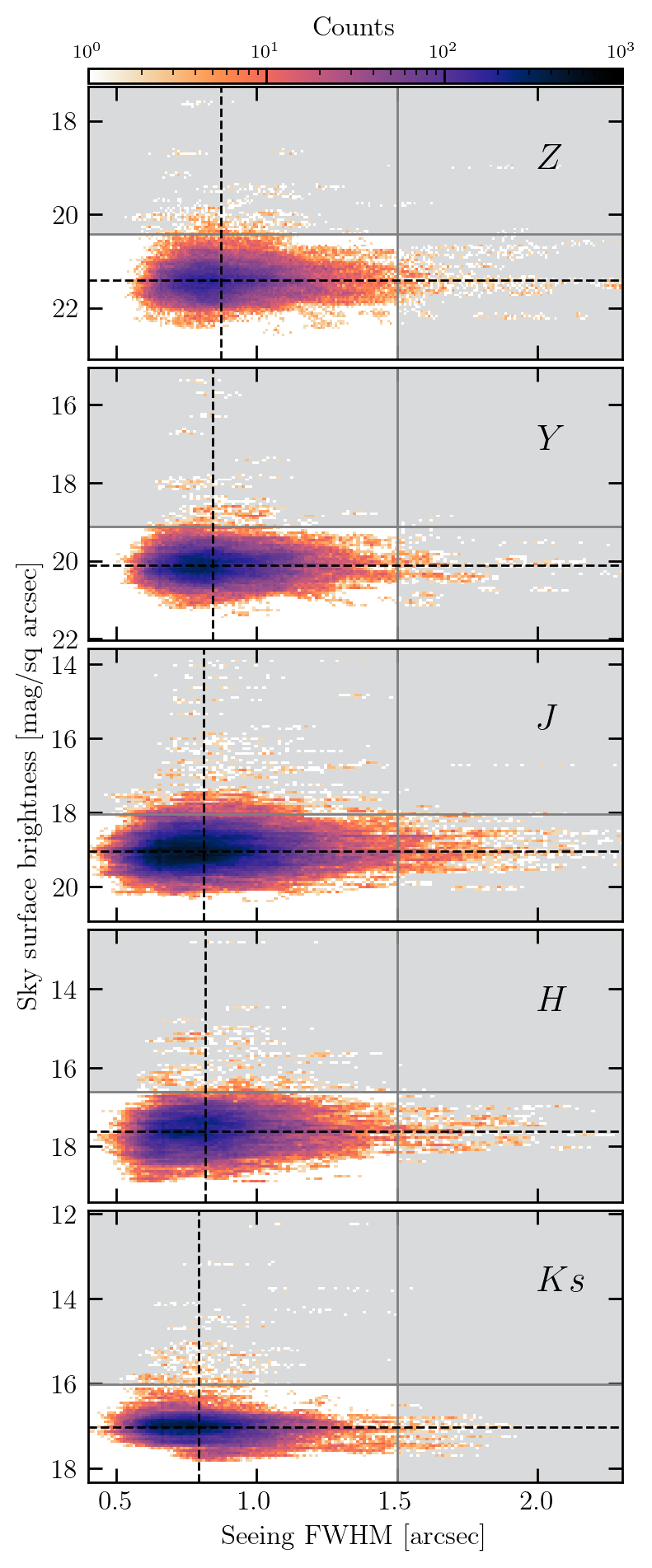}
	\caption{Quality control panels for each filter (as indicated) showing the measured sky surface brightness level versus the measured seeing FWHM. Quality control is made via two cuts (either on seeing or sky background surface brightness) as indicated by the solid grey lines, where the shaded grey regions are excluded. Detecters with measurements in the lower left quadrants are considered good with the rest excluded. The median values are given by the dashed black lines.}
	\label{fig:qc}
\end{figure}

\section{Data genesis, collation and preparation}
\label{sec:Data}

Although WAVES consist of 6 sub-surveys these are all contained within the WAVES-Wide region (split into a North and South block and where the Southern block fully contains the WD23 field), and four single 4MOST pointings within the LSST Deep Drill Fields. The WAVES-Wide regions are wholly covered by KiDS (VST), VIKING (VISTA) and WISE, while the four DDF fields are more heterogeneous, incorporating data from a number of survey programs, i.e., KiDS, KIDZ, VOICE, VIDEO, UltraVISTA, VEILS plus some WAVES-specific observations on both VST and VISTA (in addition to WISE and GALEX). Hence we split this section into four: WAVES-Wide, WAVES-DDF, WISE, and GALEX, where we focus on our processing of the available VST and VISTA data in the first two sections, the processing of WISE data in the third, and the processing of GALEX data in the fourth.  Fig.~\ref{fig:footprint} (main section) shows the location of these regions with the upper panels showing zooms of the Deep Drill Fields with the currently proposed LSST pointings (orange) overlain. 

\subsection{WAVES-Wide}
The two WAVES-Wide regions are designed to provide low redshift ($z<0.2$) spectroscopic follow-on to the ESO VLT Survey Telescope for Astronomy VIsta KIlodegree INfrared Galaxy \citep[VIKING][]{edge2013} and the ESO Visible Survey Telescope Kilo-Degree Survey \citep[KiDS][]{kuijken2019} surveys. These two ESO Public surveys in turn build upon the prior 2dFGRS footprint \citep{colless2001}. 

The two WAVES-Wide regions represent high-galactic latitude locations at the celestial equator (North) or overhead (South) at the latitude of the Anglo Australian Telescope at Siding Springs Observatory\footnote{Note that WAVES follows on from the KiDS survey, which in turn follows on from 2dFGRS, which was conducted on the AAT. }. The northern region has also been surveyed as part of the Subaru Hyper Suprime-Cam Subaru Strategic Program \citep{aihara2018} providing additional LSST-like depth imaging in $g/r/i/z/y$. 

To construct our input catalogue for WAVES-Wide, also encompassing WAVES-DeepG23 (see Fig.~\ref{fig:footprint}), we exclusively use the ESO VST and ESO VISTA data to ensure homogeneity. These distinct but aligned ESO Public Survey programs have run over the past 10 years acquiring, and when necessary re-acquiring, high-quality imaging data in the $u/g/r/i$ and $Z/Y/J/H/K_{\rm s}$ standard filter band-passes. To further process and prepare the data we closely follow the path outlined in \citet{bellstedt2020a} and reiterated here in summary.

\subsubsection{ESO VST processing}
\label{sec:VSTprocessing}
ESO KiDS Data Release 5 \citep{wright2024} contains one square-degree tiles mosaiced using the Astro-WISE pipeline \citep{mcfarland2013}, and photometricaly calibrated to a combination of Gaia DR2 and eDR3 \citep[see][section 3.5.2]{wright2024} using the GAaP methodology \citep{kuijken2008}. These data were provided by the KiDS team directly, and comprises 1,347 tiles in each of $u,g,r,i_1$ and $i_2$\footnote{The $i$ band was surveyed twice with $i_1$ data collected before 7/2017 and the $i_2$ second pass data collected after this date.} bandpasses at approximately $0.2''\times0.2''$ pixel resolution. 
The typical exposure time per tile is 1000/900/800/2400 seconds for the $u$/$g$/$r$/$i$ bands respectively, noting that the $i$-band images are generated from two 1200s exposures. 
We adopt the same tile centres as defined by the KiDS team, but rebuild each tile to a slightly larger region than $1^{\circ} \times 1^{\circ}$ with a target pixel resolution of $0.3''\times0.3''$. 
This necessitated a re-SWarping \citep{bertin2010} of the original tile with those that surround it. 
The motivation is to enlarge the tiles to ensure a sufficiently large overlap region for extended objects that might otherwise lie across a boundary and be truncated (see Fig. \ref{fig:kidstiling}). 
The tile size we build to is $1.1^\circ \times 1.1^\circ$ providing very generous $0.2^\circ$ overlap regions, and are combined using a mean stack (hence regions with identical data but held in different tiles remain unchanged). 
At this stage we also implement the DMAG corrections provided to us by the KiDS team to apply the photometric zeropoints \citep[as described by][]{kuijken2019}, implement Galactic extinction corrections, and re-scale the pixel data to be in units of Jansky, i.e., with an effective post-stacked zero-point, including the DMAG correction, of 23.9. 
No further adjustment is made to the zero-points which have been shown to be accurate on a tile-by-tile basis to: $\Delta u = \pm 0.12$ mag, $\Delta g = \pm 0.14$ mag, $\Delta r = \pm 0.13$ mag, $\Delta i = \pm 0.27$ mag \citep{kuijken2019}.

To ensure the noisy edges of the KiDS images do not contribute to imaging artefacts in our rebuilt tiles, we crop 300 pixels off the tile edges prior to the SWarp rebuild. 
This has been done to ensure that there are no gaps in the detection image (by omitting the crop in circumstances where this would result in a gap in the $r$ or $i$ bands), however slight vertical gaps between tiles remain in the $u$-band imaging, due to slightly narrower raw tiles. 

\begin{figure*}
	\centering     
	\includegraphics[width=\textwidth]{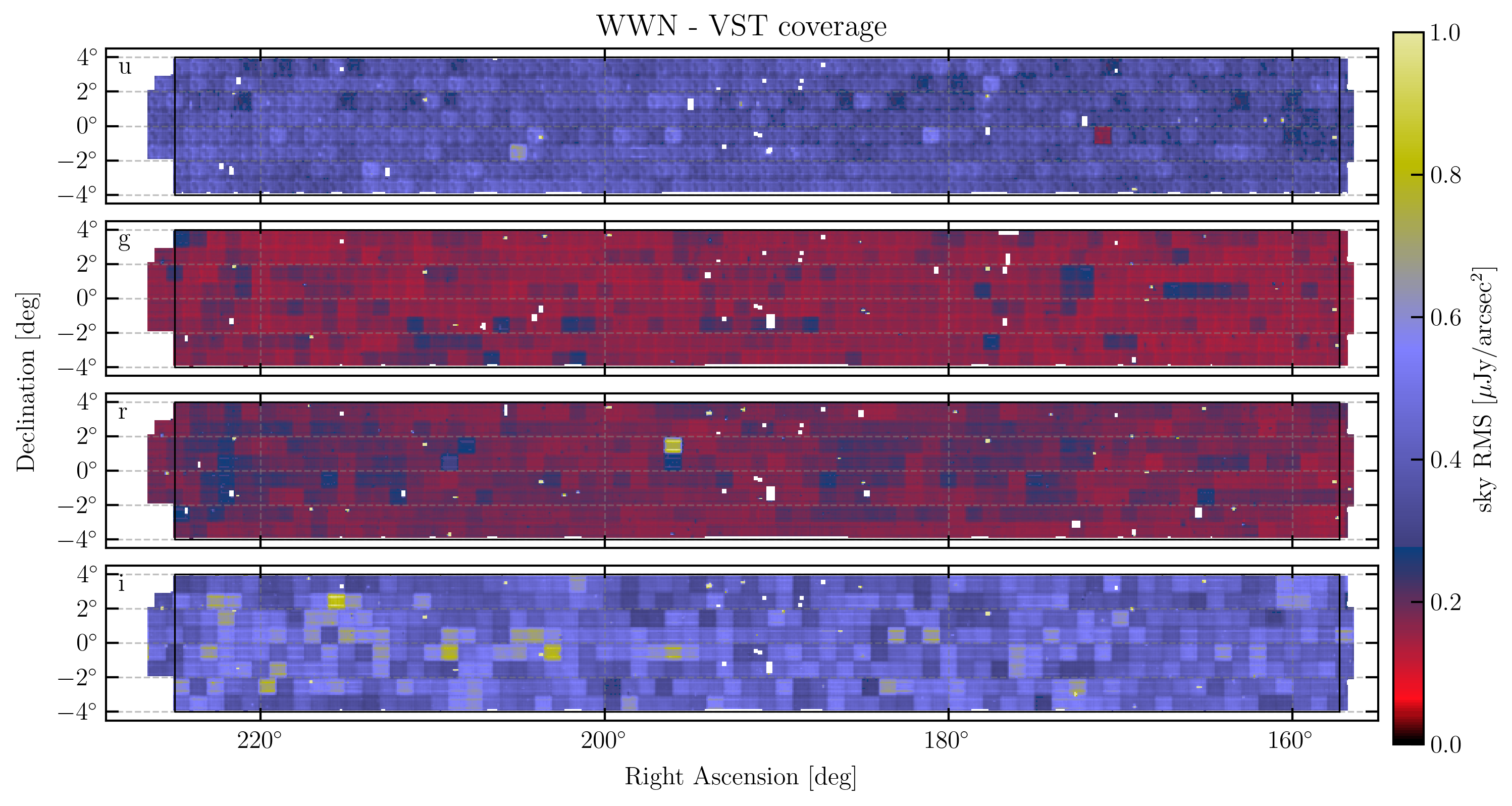}
	\caption{The distribution of our source data from top-to-bottom $u, g, r, i$ with our WAVES-Wide boundary regions overlain for WWN. Here, the colour shows the measured sky RMS at each location.  The equivalent figure for WWS is shown in Fig. \ref{fig:TilingWAVES-S_VST}.}
	\label{fig:TilingWAVES-N_VST}
\end{figure*}

The overall coverage and depth of the VST imaging in the WWN region is presented in Fig. \ref{fig:TilingWAVES-N_VST}, via the map of the measured sky RMS. 

\subsubsection{ESO VISTA processing \label{sec:VISTA}}
The ESO VIKING data are obtained from the Royal Observatory of Edinburgh's VISTA Science Archive \citep[VSA, ][]{cross2012}, having been reduced (bias, dark, CR removal and linearity corrected), astrometrically aligned, and photometrically calibrated by the Cambridge Astronomical Survey Unit \citep[CASU][]{irwin2004}. The data are downloaded from VSA to UWA as pawprint Multi-Extension FITs (MEFs) with each of the MEFs containing science-ready data from the 16 near-IR detectors. At this stage no sky-subtraction has been performed, i.e., this is prior to VISTA tile construction and why we elect to intercept the data at this stage. 
The typical exposure time per exposure is 60/25/25/10/10 seconds for the $Z$/$Y$/$J$/$H$/$K_{\rm s}$ bands respectively. 
We then follow the process, as described in \citet{bellstedt2020a}, and outlined again in brief below:

\begin{enumerate}
\item We separate the Rice compressed \citep[compression algorithm developed by][]{rice1991} MEFs into single detector FITs, convert from Vega to AB (via additive offsets of 0.521, 0.618, 0.937, 1.384, 1.839 for $Z, Y, J, H, K_{\rm s}$ respectively), correct for Galactic extinction (using the {\sc EXTINCT} and {\sc AIRMASS} {\sc FITs} keyword for each frame), and re-scale the pixel data to a common zero-point of 30.0.

\item The data are sky-subtracted using a $266 \times 266$ pixel grid and then cropped to remove a 75 pixel border around the boundary of each detector.

\item {\sc ProFound} \citep{robotham2018} is run in simple single band mode to obtain basic statistics of the seeing and sky background noise.

\item Individual detectors that either have a measured seeing FWHM of $> 1.5''$ or a background surface brightness level of $> 1$ mag/sq arcsecond above the median for that filter are rejected.

\item The data are then SWarped to the KiDS tile centres, with extents and selected pixel resolution to allow for exact pixel matching across $FUV, NUV, u, g, r, i, Z, Y, J, H, K_{\rm s}, W1, W2$. 
\end{enumerate}

\begin{figure*}
	\centering     
	\includegraphics[width=\textwidth]{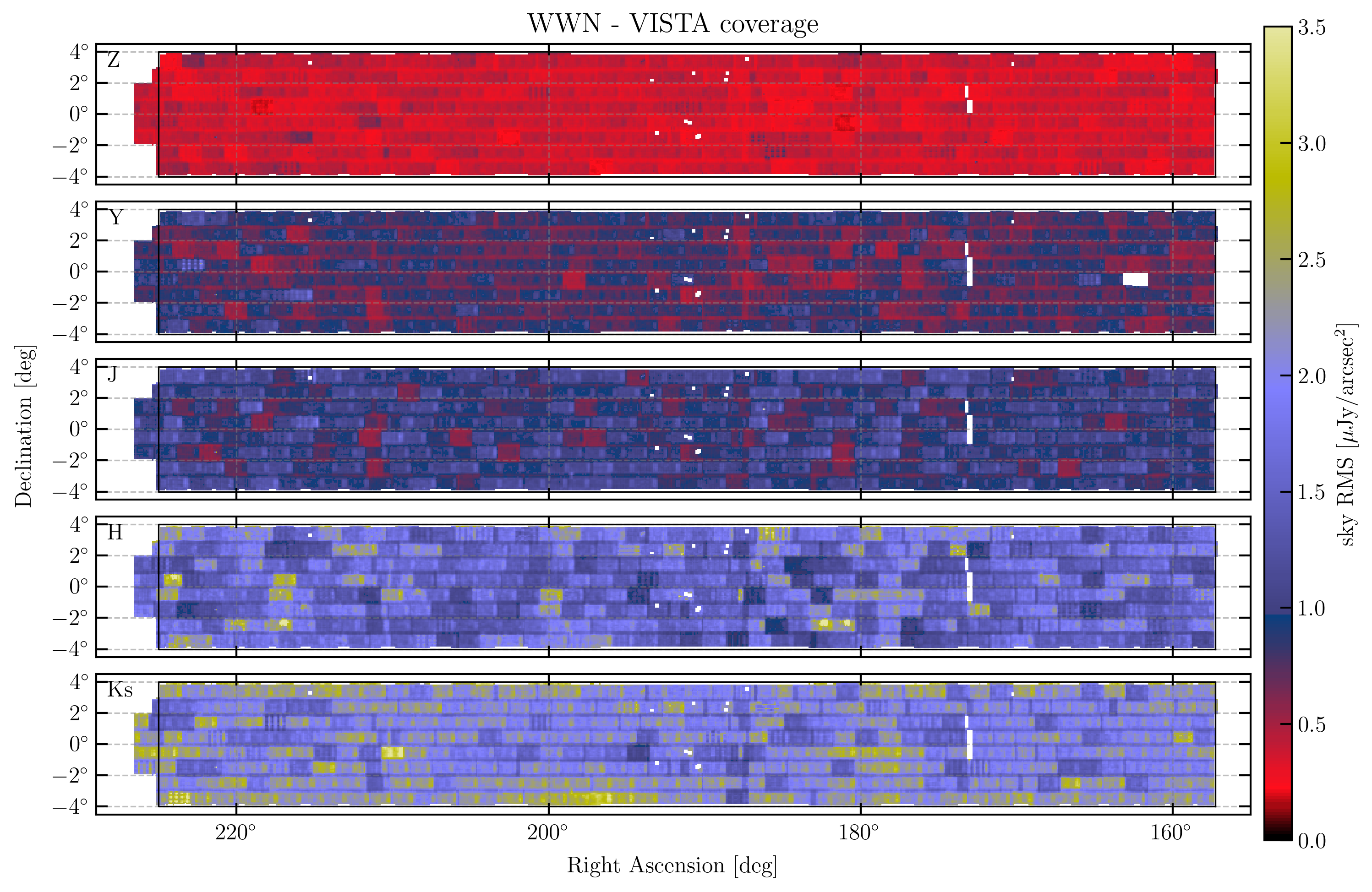}
	\caption{The distribution of our source data from top-to-bottom $Z, Y, J, H, K_{\rm s}$ with our WAVES-Wide boundary regions overlain for WWN. Here, the colour shows the measured sky RMS at each location. The equivalent figure for WWS is shown in Fig. \ref{fig:TilingWAVES-S_VISTA}. }
	\label{fig:TilingWAVES-N_VISTA}
\end{figure*}

In total the VIKING data consists of 41,615 MEFs or 665,840 individual detector images, of which we reject 9,163 individual detectors based on our quality control (see Fig.~\ref{fig:qc}). 
After stacking the remaining good VIKING detectors to the KiDS DR5 data, we produce near complete coverage of the Wide survey regions with small gaps as shown on Figs. \ref{fig:TilingWAVES-N_VISTA} and \ref{fig:TilingWAVES-S_VISTA}, via the map of the measured sky RMS. 

\subsection{WAVES-DDF}
\label{sec:DDFimages}
The four WAVES-DDF regions each represent a single 4MOST AESOP pointing within the declared LSST Deep Drill Fields (see Fig.~\ref{fig:footprint} and Table \ref{tab:subsurveys}). Each 4MOST AESOP pointing is a hexagonal pattern at a fixed position angle of either $0^{\circ}$ (WD01) or $30^{\circ}$ (WD02, WD03 and WD10) and covers a 4 square degree portion aligned with deep VST, VISTA and MeerKAT observations providing auxillary imaging data from $u$ to 1.4GHz. The precise locations of the hexagon vertices, in equatorial coordinates for each of the DDFs, are given in Table~\ref{tab:vertices}. These positions and rotations have come about, in part, due to the available data from which we can construct an input catalogue and comprised of multiple surveys and ad hoc observations (by us and others) in these regions. The procedure we follow to process these data is similar to that described for WAVES-Wide above, but generally makes use of the new {\sc ProPane} package \citep{robotham2024} which replicates the functionality of {\sc SWarp} but with a more comprehensive WCS compatible with facilities such as HST and JWST (highly relevant for these DDF pointings). We outline the steps for the processing of the DDF VST and VISTA data below.

\subsubsection{VST data}

\begin{figure*}
	\centering     
	\includegraphics[width=180mm]{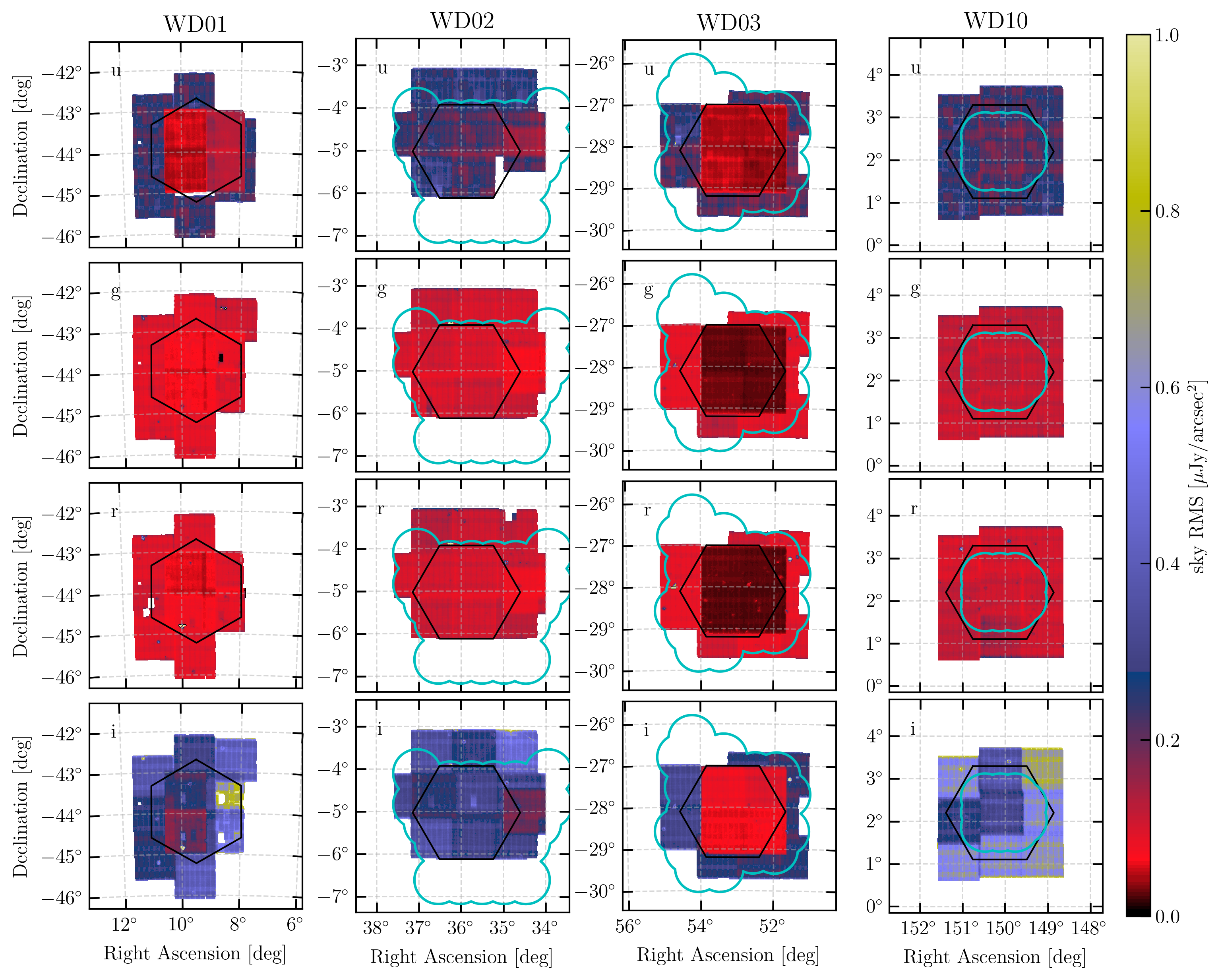}
	\caption{The VST sky RMS of the four DDFs (left to right) in the $u/g/r/i$ bands (top to bottom). The coverage of the MIGHTEE survey \citep{jarvis2016} is presented as the cyan outline.}
	\label{fig:DDFcoverage_VST}
\end{figure*}

The VST data covering the 4 DDFs were obtained mainly from the KiDS team, and includes data obtained via KiDS (41 tiles), KIDZ (95 tiles), VOICE (16 tiles), our own WAVES motivated VST observations (99 tiles processed through the KiDS and {\sc Astro-WISE} pipelines) and other ad hoc data processed from the ESO raw archive. These tiles were not originally designed to knit together, and have been processed and reduced by multiple teams all using the Astro-WISE software, but with calibration strategies that vary. To verify the veracity of the data we ran {\sc ProFound} over each tile and explored the photometric offsets from matched objects in the overlap regions. We found very good WCS alignment (bar some fields that required reprocessing and one field that defied fixing). However, in many cases we recovered zeropoint offsets of a few tenths of a magnitude. We homogenised the data by determining the mean photometric offset of each tile from the matched objects in the overlapping regions. To avoid issues with saturated stars and very faint objects we restricted the comparison to the range 18-20, 18-21, 18-21 and 18-20 mag for $u$, $g$, $r$, and $i$ respectively, with a positional match of $0.75''$, and ignored any data points with $\Delta$mag$ > \pm 0.5$ mag (likely bad fragment matches). We then adjusted each tile's zero-point by half the {\it median} offset, repeated for all tiles, and iterated. After a few iterations the photometry in the overlap regions agreed to better than a tenth of a magnitude with $1\sigma$ standard deviations of: $\Delta u = \pm 0.07, \Delta g = \pm 0.04, \Delta r = \pm 0.05, \Delta i = \pm 0.07$ mag. 
In order to prevent a drift in the average zero-point through our adjustment process, and to align our final DDF zero-points with WAVES North and South we compare our photometry for stars against KiDS data and perform a final adjustment of all zero-points as described in Section~\ref{sec:verif}.

The photometrically corrected tiles were recast using \textsc{ProPane} \citep{robotham2024} function \texttt{propaneStackWarpInvar} (inverse variance weighting) onto a new grid of tile centres with 16 tiles per filter for WD01 and WD03, 14 tiles per filter for WD02 and 12 tiles per filter for WD10. As before the tiles were designed to be $1.1^{\circ} \times 1.1^{\circ}$ and offset by $1^{\circ}$ in Dec and/or RA at $0.3'' \times 0.3''$ resolution, i.e., matching the specifications of the WAVES-Wide tiles. In total, across the four filters ($u/g/r/i$), we have 278 tiles processed to produce a uniform grid of 58 tiles in each filter.

The overall coverage of the VST bands in the DDF regions is presented in Fig. \ref{fig:DDFcoverage_VST} via the map of the measured skyRMS. 

\subsubsection{VISTA data}

\begin{figure*}
	\centering     
	\includegraphics[width=180mm]{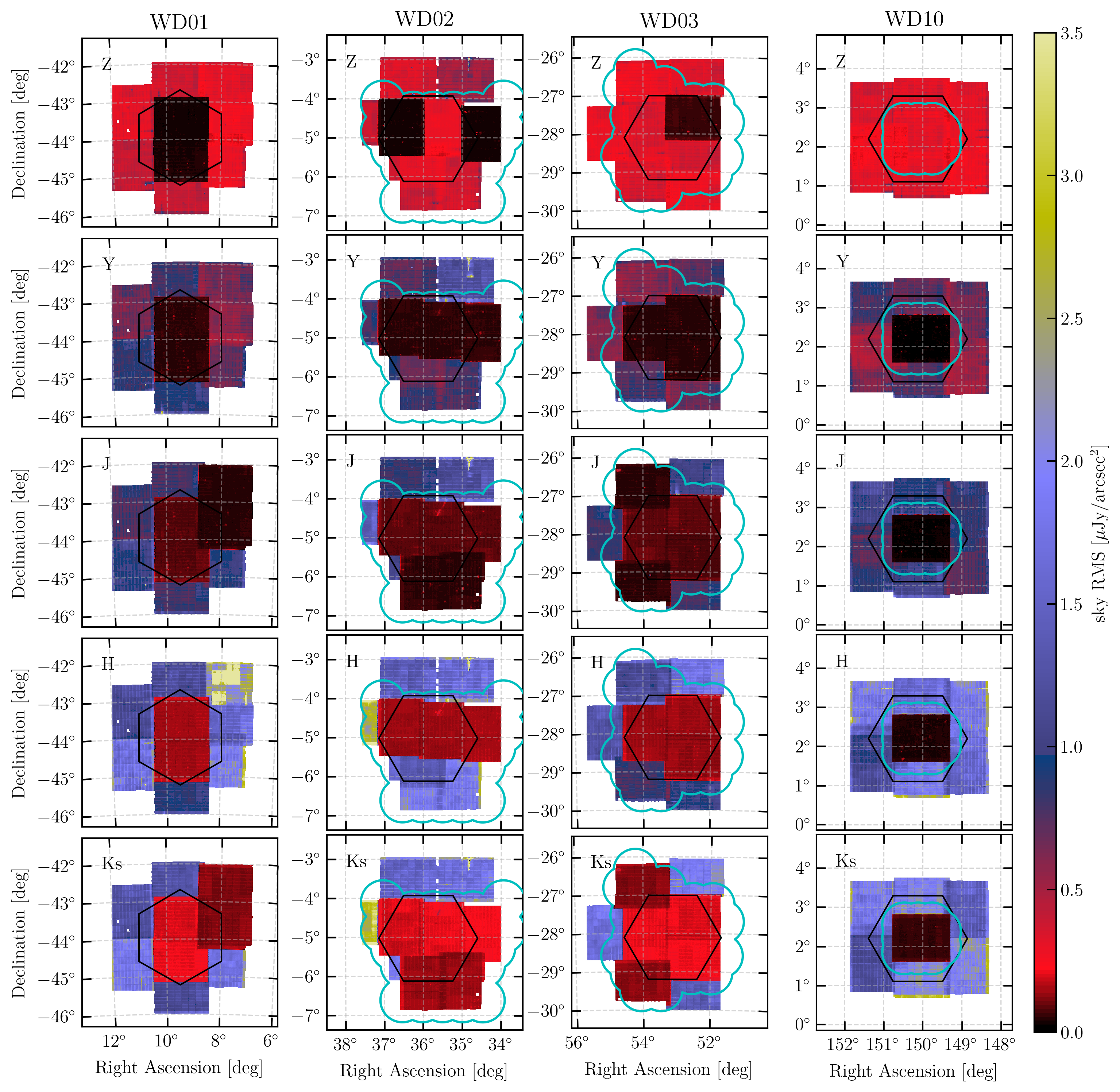}
	\caption{The VISTA coverage of the four DDFs (left to right). The colour scaling represents the measured skyRMS and highlights the very deep imaging portion of the DDFs covered predominantly by VIDEO, VEILS (WD01, WD02 \& WD03) and UltraVISTA (WD10). The coverage of the MIGHTEE survey \citep{jarvis2016} is presented as the cyan outline. }
	\label{fig:vistaddfs}
\end{figure*}

All VISTA data within the DDF regions were downloaded from the VSA archive in the same way as was done for WAVES-Wide. This includes data from the deep near-IR surveys VIDEO, VEILS and UltraVISTA, plus shallower coverage from our own WAVES-specific campaign to fully cover the WAVES DDFs. In total we downloaded 22,443 MEFs and followed the same process as described in Section \ref{sec:VISTA} producing 357,649 individual sky-subtracted and cropped NIR detector frames (after removing poor sky and poor seeing data). These are distributed in the DDF regions as shown via the map of the measured skyRMS in Fig.~\ref{fig:vistaddfs}. Note the strong inhomogeneity with the outer regions typically observed, by us, to WAVES-Wide depth and the central regions surveyed by VIDEO, VEILS and UltraVISTA to much larger depths. Hence one must be careful if using these data for uniform studies such as galaxy number-counts and take into consideration the accompanying exposure time maps.

These were recast onto our DDF grid using both \textsc{ProPane} functions \texttt{propaneStackWarpInvar} (inverse variance weighting) and \texttt{propaneStackWarpMedian} (median stacking). We then used \texttt{propanePatch} to construct a final image. This function allows one to optimally patch an inverse variance weighted image with a median combined one of the same region. The reason you might do this is inverse variance weighted stacking will have a minimum factor 1.253 lower RMS than the same median combined data (in the regime where each image is equal depth, if it varies then median combining gets relatively noisier). However, it can be hard to fully clip pixels when stacking many frames because the chance of two frames producing hot/cold pixels in the same position increases. Using this function we get the best of both worlds - the maximal depth of inverse variance weighted stacking and the better pixel clipping properties of a median combined image, i.e. we aim to patch the bad hot/cold inverse variance pixels with the preferred median combined pixels in the same position (see \citealt{robotham2024} section 3.5.3). Note this patching technique is not possible for VST data as we typically only have one or two images overlapping and hence inverse variance weighting is preferred.
After patching, this results in a further 58 tiles per NIR filter perfectly aligned with our $u/g/r/i$ data.

\subsection{Construction of the {\sc WISE} tiles in the WAVES regions}

\begin{figure*}
	\centering     
	\includegraphics[width=180mm]{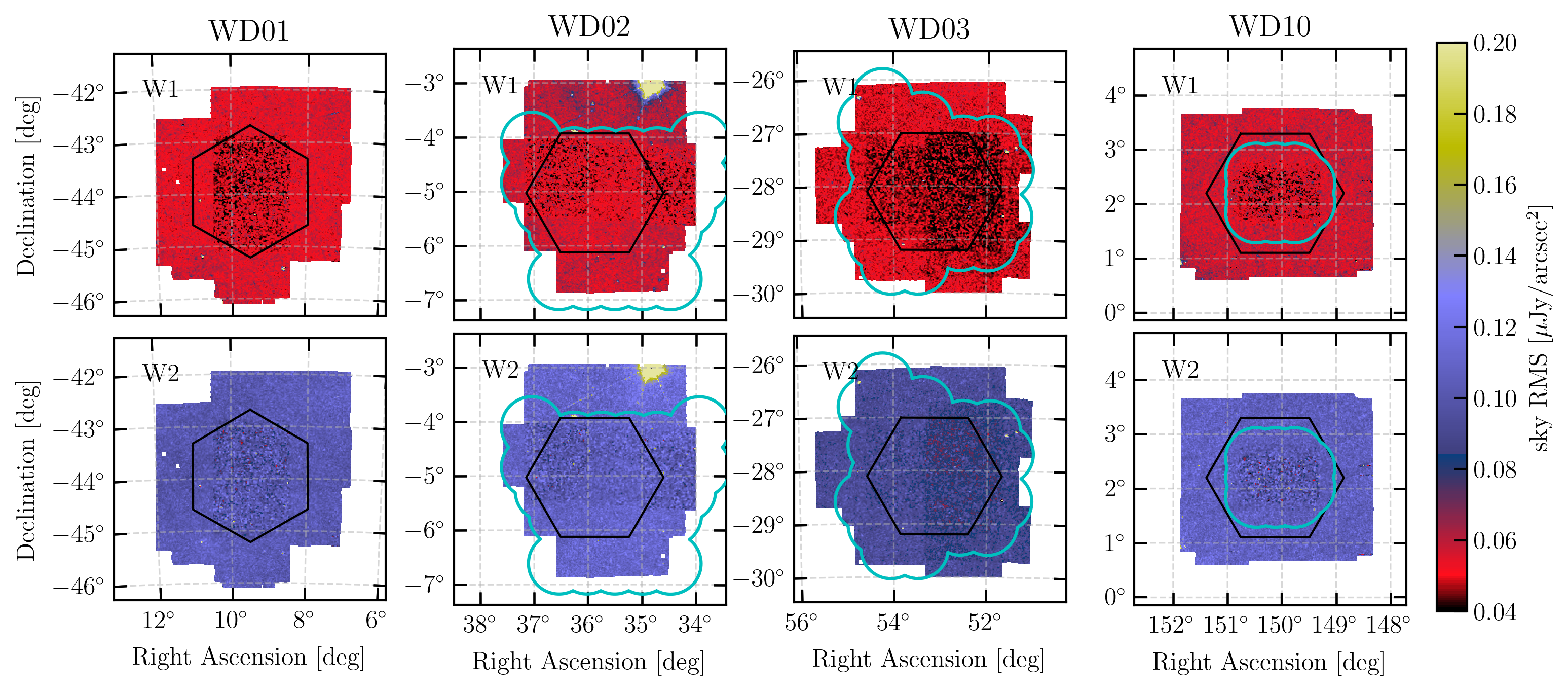}
	\caption{The WISE sky RMS of the four DDFs (left to right). The coverage of the MIGHTEE survey \citep{jarvis2016} is presented as the cyan outline.  }
	\label{fig:WISEddfs}
\end{figure*}

For all of our WAVES tiles we construct the WISE W1, W2, W3 and W4 equivalents, i.e., the same tile centres, extents and resolutions. The WISE data was provided as $3^{\circ} \times 3^{\circ}$ chunks at $1'' \times 1''$ resolution and with Vega magnitude zero-points of 20.5, 19.5, 18.0 and 13.0 mag for bands W1, W2, W3 \& W4 respectively, using the methods described in \cite{jarrett2012}. 
The exposure time per chunk varies between 92-8800 seconds, depending on the varying number of frames with declination \citep{jarrett2012}. 
The data were transformed to our WAVES-Wide and DDF grids using {\sc ProPane} (i.e., $1.1^{\circ} \times 1.1^{\circ}$ tiles at $0.3'' \times 0.3''$ resolution), with the zero-points unchanged, hence in AB magnitude units these zero-points become: 23.183, 22.819, 23.242 and 20.871 in bands 1, 2 3 \& 4 respectively, see \citep{driver2016} table 2). 
Hence the WISE data are now ready for pixel matched photometric extraction.
We note that pixel-matching effectively over-samples pixels from their native resolution, resulting in pixel covariance. Furthermore, the beam size is greater than the pixel size in WISE, meaning that the sources in the images are only partially resolved. 

\begin{figure*}
	\centering     
	\includegraphics[width=\textwidth]{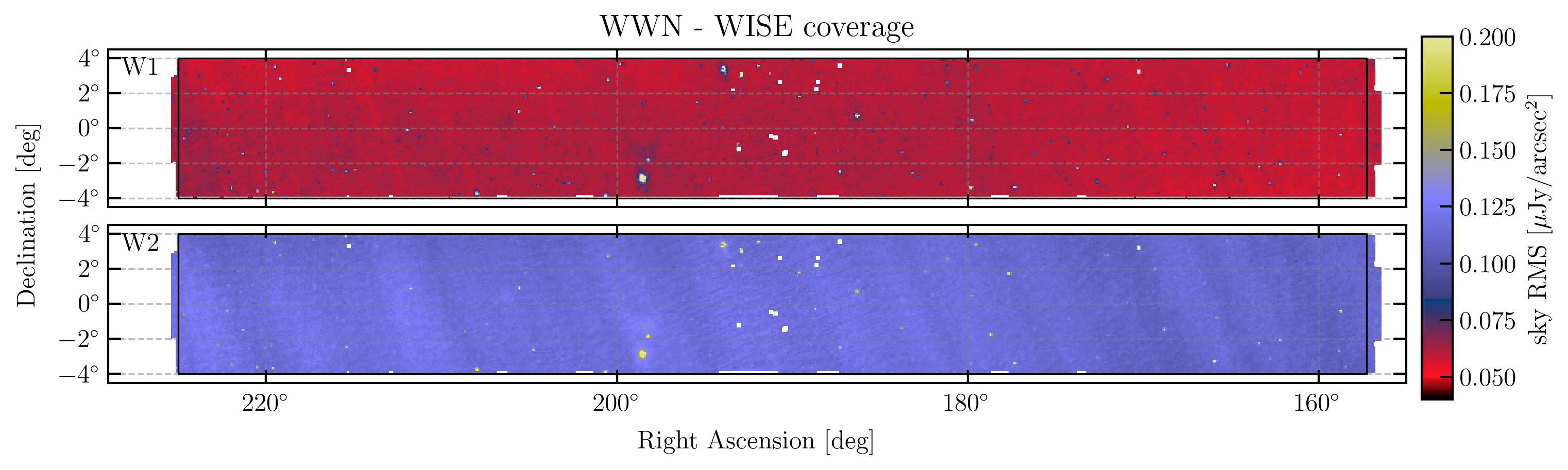}
	\caption{The distribution of our source data from top-to-bottom $W1, W2$ with our WAVES-Wide boundary regions overlain for WWN. Here, the colour shows the measured sky RMS at each location. The equivalent figure for WWS is shown in Fig. \ref{fig:TilingWAVES-S_WISE}. }
	\label{fig:TilingWAVES-N_WISE}
\end{figure*}

The WISE coverage in the WAVES-Wide regions is shown in of Figs. \ref{fig:TilingWAVES-N_WISE} and \ref{fig:TilingWAVES-S_WISE} via a map of the measured skyRMS, and the coverage in the four DDF regions is shown in the same way in Fig. \ref{fig:WISEddfs}. 
The analysis of W3 and W4 will be presented in Marshall et al (in prep), and will not be addressed in this work.

\subsection{Construction of the {\sc GALEX} tiles in the WAVES regions}

\begin{figure*}
	\centering     
	\includegraphics[width=\textwidth]{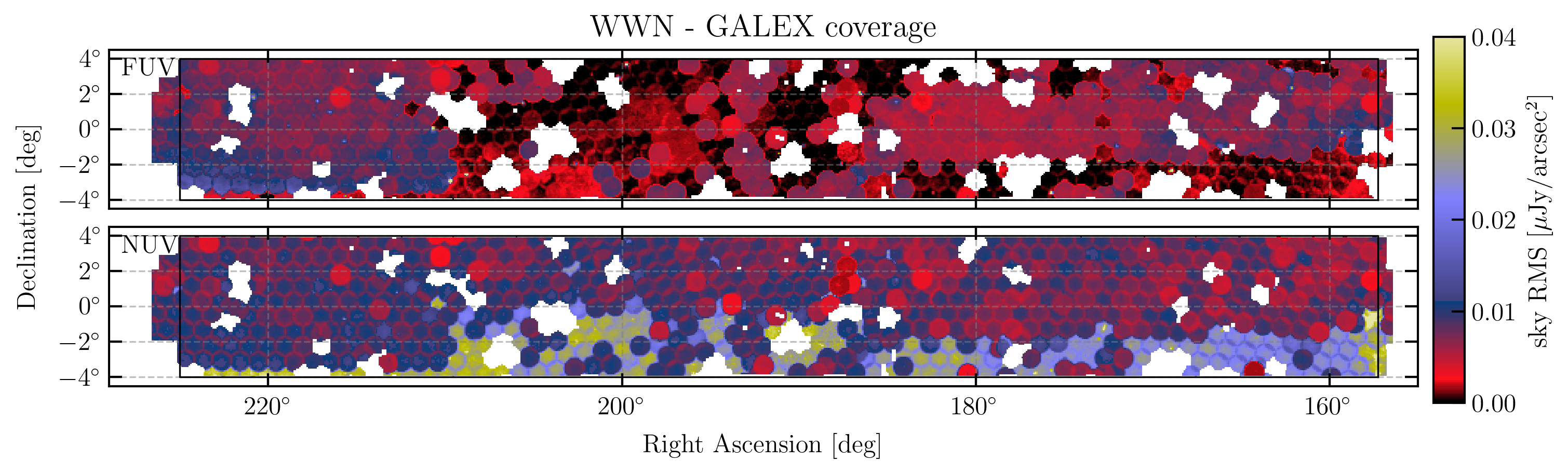}
	\caption{The distribution of our source data from top-to-bottom $FUV, NUV$ with our WAVES-Wide boundary regions overlain for WWN. Here, the colour shows the measured sky RMS at each location. This shows the relatively patchy coverage in the GALEX observations. The equivalent figure for WWS is shown in Fig. \ref{fig:TilingWAVES-S_GALEX}. }
	\label{fig:TilingWAVES-N_GALEX}
\end{figure*}

\begin{figure*}
	\centering     
	\includegraphics[width=180mm]{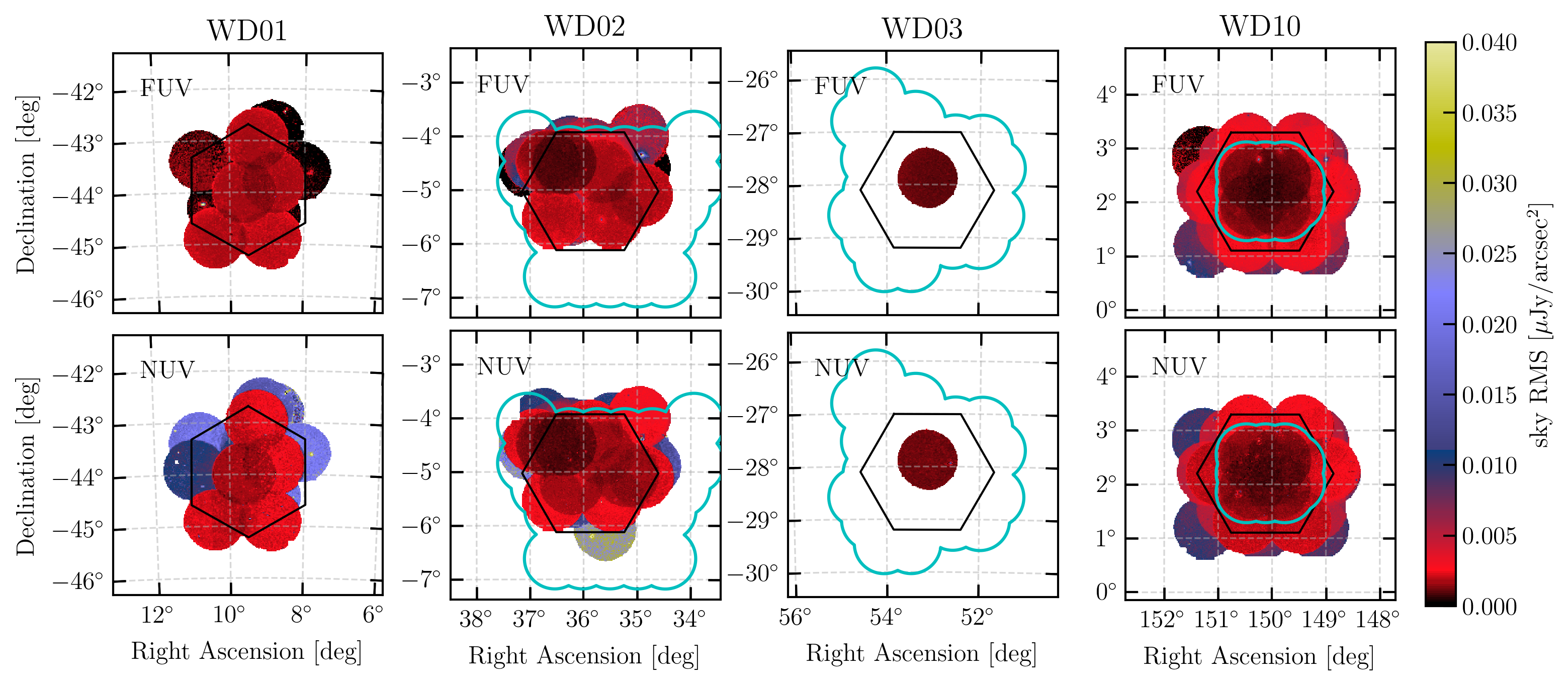}
	\caption{The GALEX sky RMS of the four DDFs (left to right). The coverage of the MIGHTEE survey \citep{jarvis2016} is presented as the cyan outline. }
	\label{fig:GALEXddfs}
\end{figure*}

The ultraviolet imaging used in this work was obtained from the public archive of the Galaxy Evolution Explorer (GALEX) via the Mikulski Archive for Space Telescopes (MAST).
GALEX observations covering the sky regions for the WAVES fields were identified and the background-subtracted intensity images\footnote{As identified by the \texttt{*intbgsub.fits} suffix.} in both the FUV ($1350 - 1750\AA$) and NUV ($1750 - 2800\AA$) bands were downloaded. 
There is a wide range of exposure times across individual exposures in the FUV/NUV bands. 
Individual GALEX frames were first masked to the $\sim$0.6$^{\circ}$ circular radius field of view of the detector to remove edge regions. 
The overlapping frames covering each field were then resampled and combined using the \textsc{ProPane} package, which warps all contributing GALEX images to a grid matched to WAVES imaging ($0.3'' \times 0.3''$ resolution), using AB zero-points of 18.82 and 20.08 for the FUV and NUV respectively.

The GALEX coverage in the wide regions is shown in Figs. \ref{fig:TilingWAVES-N_GALEX} and \ref{fig:TilingWAVES-S_GALEX} via a map of the observed sky RMS, and the coverage in the four DDF regions is shown in the same way in Fig. \ref{fig:GALEXddfs}. 
It is noticeable that, due to the Poissonian nature of the noise in the FUV imaging, regions with the lowest exposure time have formal sky RMS measurements that are near-zero, however this is not an indication of deep imaging in this case. 
Note that in the deep drill fields, the GALEX coverage is excellent in WD01, WD02 and WD10, but limited to one GALEX pointing in WD03. 

\section{Photometry catalogue construction}
\label{sec:CatalogueConstrunction}

We use \textsc{ProFound}\footnote{ProFound \url{https://github.com/asgr/ProFound}} \citep{robotham2018} in order to identify and extract photometry for objects in all imaging bands. 
We refer the reader to the description of this process for GAMA in \citet{bellstedt2020a}, which we apply to this work. 

\begin{figure}
	\centering
	\includegraphics[width=85mm]{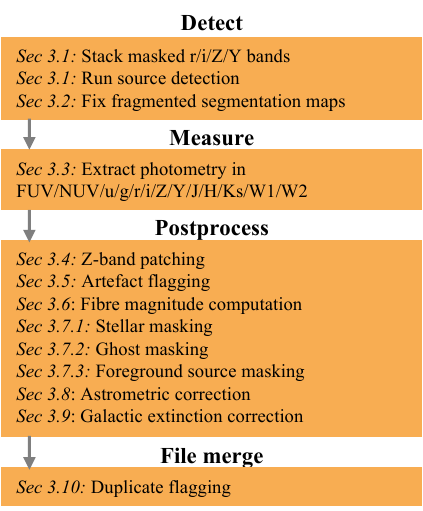}
	\caption{ Schematic representation of the steps conducted to arrive at the final photometry catalogue. Boxes represent distinct phases of the pipeline that produce versioned outputs. }
	\label{fig:Flowchart}
\end{figure}

In the following sections, we outline the changes that we have implemented to this process, and the benefits that have been achieved as a result. 
Fig. \ref{fig:Flowchart} presents a schematic of the individual steps conducted throughout the construction of the photometry catalogue, and points to the specific section numbers in which the steps are discussed. 

\subsection{Detection}

The exact manner in which we detect sources varies between the Wide and DDF regions, which we outline in the following subsections. 

\subsubsection{Wide}
\label{sec:WideDetection}
In GAMA, a noise-weighted stack of the $r$ and $Z$ bands was used as the detection image for \textsc{ProFound}. 
Due to the significant presence of noise and artefacts in these bands (in particular the $Z$ band), the depth to which \textsc{ProFound} was pushed was required to be limited, in order not to flood the resulting catalogue with noise detections. 
Because the required depth of the WAVES input catalogue is deeper than that of the GAMA spectroscopic sample ($Z < 21.1$ in the wide fields and $Z<21.25$ in the deep fields as opposed to $r<19.8$), we have redesigned the detection image for this catalogue, in order to maximise depth and reduce artefact detections.

\begin{figure*}
	\centering
	\includegraphics[width=180mm]{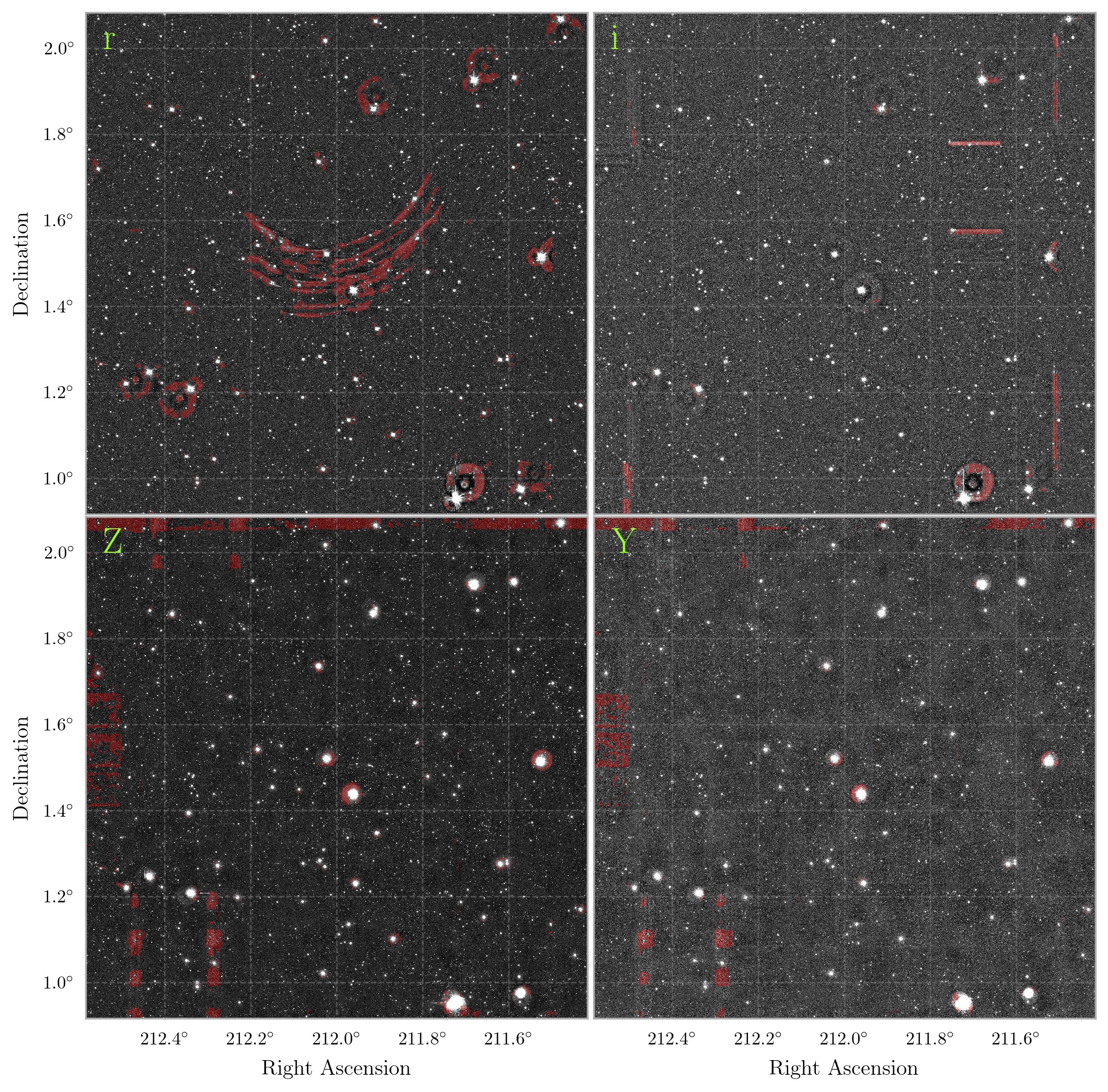}
	\caption{The four images (from the $r$, $i$, $Z$, and $Y$ bands) that contribute to the detection stack for \textsc{ProFound} for an example square degree. Areas of the image that have been masked out for the stack have been indicated in red. 
		A range of different artefact features have been identified in this tile, including different types of stellar ghosting in the $r$ and $i$ bands, chip edging effects in the $i$ band, and general noisy features in the $Z$ and $Y$ band images. }
	\label{fig:DetectMask}
\end{figure*}

\begin{figure*}
	\centering
	\includegraphics[width=180mm]{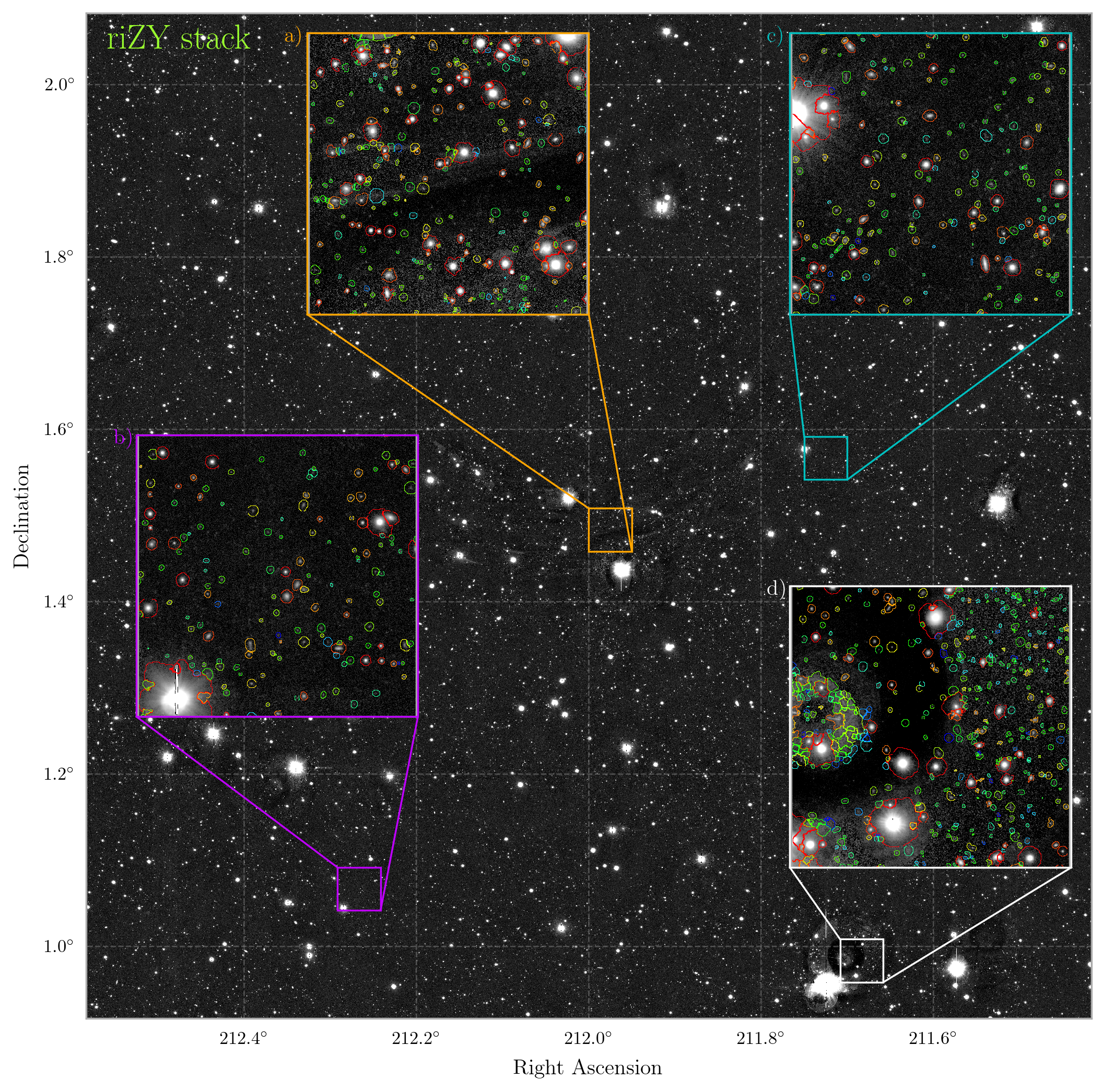}
	\caption{ Final $r/i/Z/Y$ masked stack used for object detection for an example square degree. 
		Note that the large artefact structures that plague each of the band images individually are significantly reduced in this image.
		The four insets show the segmentation maps derived in four separate regions that suffer from different types of artefacting. 
		\textbf{a) (orange inset)} Has significant secondary ghosting stripes in the $r$-band, which have been masked. This can be seen in the orange inset as stripes that are slightly shallower. 
		\textbf{b) (magenta inset)} A strip of noise is present in the $i$-band image, which has been masked. The effect on the final segmentation map is negligible. 
		\textbf{c) (cyan inset)} Due to very noisy imaging, patches of the $Z$-band image have been masked here. As with panel a), slight reduction in image depth is noticed. 
		\textbf{d) (white inset)} Thanks to primary stellar ghosting, the detection image has been masked in numerous bands. Here is an example where artefacts have passed through to the detection image, resulting in artefact segments. Note however, that this is significantly reduced.  }
	\label{fig:DetectImage}
\end{figure*}

To exploit the fact that two pointings are available in the $i$ band for each frame, we decide to include the $i$ band in the stack. 
So as not to dominate the optical images over the IR images, we also include the $Y$ band. 
This results in a four-image stack ($r + i + Z + Y$). 
Rather than simply implementing an inverse noise-weighted stack, we add additional steps to this process over that which was used in GAMA \citep{bellstedt2020a}  in order to mask noisy regions from individual bands for the purpose of making the stack. 
These steps are outlined as follows:

\begin{itemize}
	\item Run \texttt{profoundProFound} on each of the four detection bands with an elevated \texttt{skycut} value, in order to identify large objects in the field. 
	\item Run \texttt{profoundMakeSkyGrid} on each detection band image to characterise the sky, using the identified objects from the previous step as a mask. 
	\item Mask out regions in the $r$ and $i$ images with elevated sky values, and regions in the $Z$ and $Y$ images with elevated skyRMS values. These criteria identify sources/artefacts that are responsible for the typical noise structures within the imaging. An example of the masked regions identified in this way are shown in Fig. \ref{fig:DetectMask}. 
	\item Identify bright objects in the field using \texttt{profoundImBlur} (which applied a smoothing kernel to the image to create a blurred version), ensuring that these objects are not masked in any of the detection bands. 
	\item Using each of the individually masked images, produce an image stack using \texttt{profoundMakeStack}. 
\end{itemize}
An example of a final detection image derived in this way is shown in Fig. \ref{fig:DetectImage}. 

The \textsc{ProFound} call used for this detection phase is presented in Appendix \ref{sec:ProFoundCallsDetect}\footnote{The full script used to detect sources in the Wide regions is available at \url{https://github.com/SabineBellstedt/WAVES-Photometry-Scripts/blob/main/Wide/profound_waves_detect.r}. }.

\subsubsection{DDF}

Because of the non-homogenous nature of the DDF photometry, a slightly different approach was required for source detection (especially due to the varying depth of imaging across the fields). The square-degree images generated using \textsc{ProPane} \citep{robotham2024} outlined in Sec. \ref{sec:DDFimages} are used here. 
The steps implemented in the process are described as follows\footnote{The full script used to detect sources in the DDF regions is available at \url{https://github.com/SabineBellstedt/WAVES-Photometry-Scripts/blob/main/DDF/profound_wavesDDF_detect_riZY.r}. 
}: 

\begin{itemize}
	\item Mask out all pixels with  \textsc{ProPane} \texttt{weight} values of 0. 
	\item Define detection band weight scales as the median of the \textsc{ProPane} \texttt{invar}/\texttt{weight} image.
	\item Generate the sky RMS image per detection image as the inverse square root of the scales weights output from \textsc{ProPane}. 
	\item Identify bad pixels using \texttt{propaneBadPix}, and patch them using \texttt{propanePatchPix}. 
	\item Make a detection stack image using \texttt{propaneStackFlatInVar}. 
\end{itemize}

\subsection{Defragmentation}
\label{sec:Defragmentation}

As discussed in \citet{bellstedt2020a}, the fragmentation by \textsc{ProFound} of large galaxies into smaller segments means that these segmentation maps require manual fixing before photometry can be extracted in individual bands. 
This process has been made significantly more efficient in order to cover the full WAVES regions. Briefly, the process applied is conducted as follows:
\begin{itemize}
	\item An automatic regrouping script is applied over the segmentation map of each square degree, selecting segments from a common object according to colour, and the diffuseness of flux spread throughout the segment. This is achieved using the \texttt{profoundAutoMerge} function in \textsc{ProFound}. For each grouping of segments, if the segments satisfy the following criteria, then they are automatically flagged for regrouping: $(r-Z) > 0$ \& $(r-Z) < 0.8$ \& $\texttt{cenfrac}/(1+\texttt{sep}) < 0.004$, where \texttt{cenfrac} is the fraction of flux in the brightest pixel, and \texttt{sep} is the difference in coordinates between the brightest pixel position and the light-weighted centre position. This results in neighbouring segments with non-concentrated light and similar colour being merged. 
	\item For each object where the automatic script has deemed a fix necessary, the object is visually inspected, and any further changes required are done manually. Visual intervention was sometimes required in cases where the automatic script did not combine sufficiently many segments, or alternatively if segments containing additional sources had been automatically combined, then visually they needed to be extracted again. 
\end{itemize}
This results in $\sim$30-40 objects per square degree that require manual inspection, amounting to $\sim$50,000 objects over the full WAVES regions. This fixing was conducted by ASGR, JET, LJMD, RC, SB, and SPD.

\subsection{Measurement of multi-band photometry}

The \textsc{ProFound} calls used to extract photometry in the individual bands is presented in Appendix \ref{sec:ProFoundCallsMeasure}. These calls explicitly include the values selected for parameters such as the zeropoint magnitudes in the individual bands (which vary between the wide region and the DDF regions), and \textsc{ProFound}-specific parameters such as the \texttt{skycut}, \texttt{pixcut}, and the number of segment dilation iterations to be conducted\footnote{The full measure script for the wide regions is available at \url{https://github.com/SabineBellstedt/WAVES-Photometry-Scripts/blob/main/Wide/profound_waves_measure.r}, and for the DDF regions is available at \url{https://github.com/SabineBellstedt/WAVES-Photometry-Scripts/blob/main/DDF/profound_wavesDDF_measure_riZY.r}.}. 

\subsubsection{Total and colour photometry}

\begin{figure}
	\centering
	\includegraphics[width=85mm]{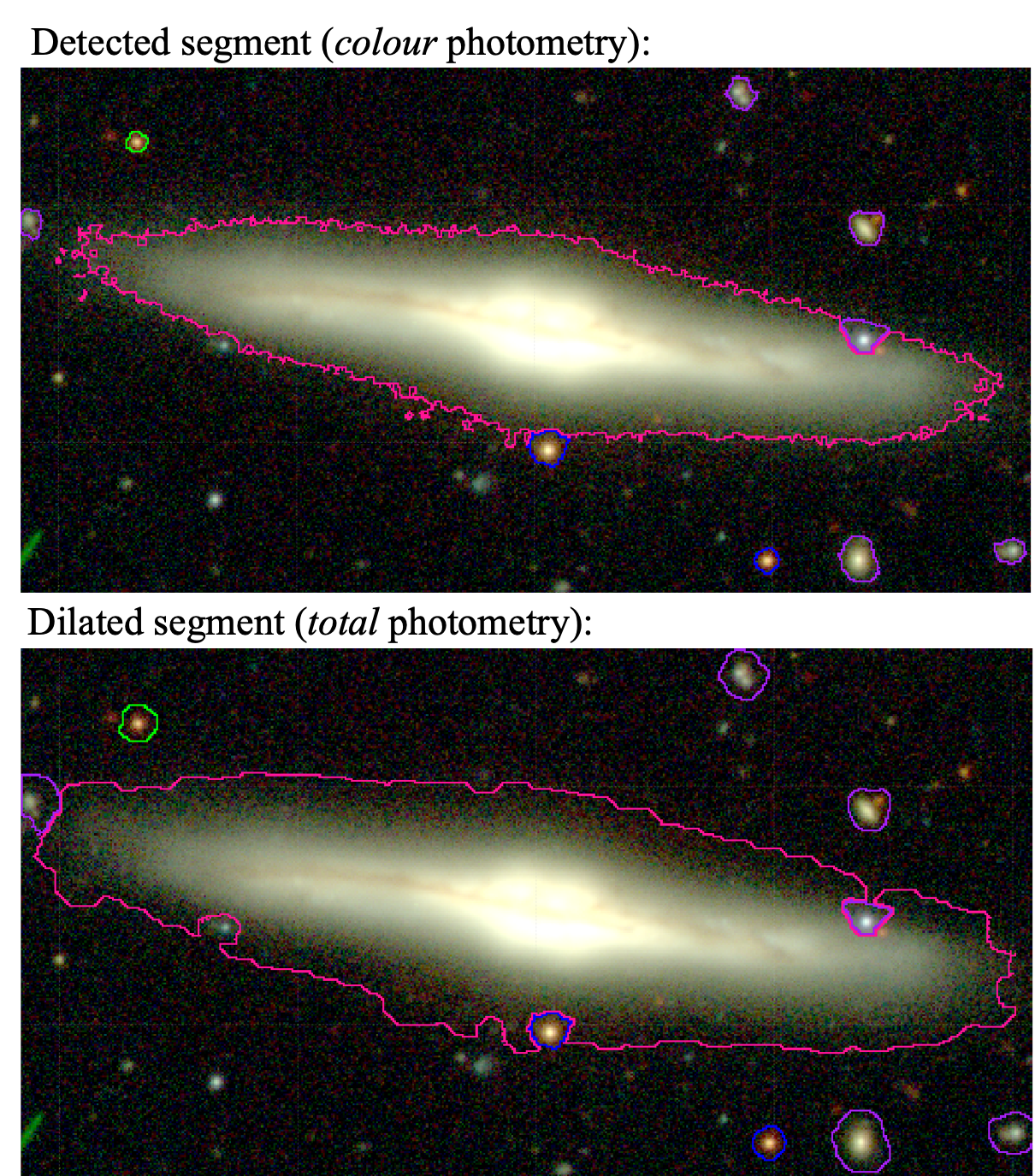}
	\caption{Example of a galaxy segment before (top) and after (bottom) dilation, for galaxy uberID 208980436902250. }
	\label{fig:SegmentDilationExample}
\end{figure}

\textsc{ProFound} has the capability to produce a number of different types of photometry measurements, and we elect to keep two in our processed catalogues. 
These include the so-called `colour' photometry, and `total' photometry (as given by the \texttt{docol} and \texttt{dotot} arguments in the \texttt{profoundMultiBand} call). 
The difference lies in the number of dilations conducted on the segmentation map. 
Specifically, colour photometry results from the segmentation map defined by the detection output before dilation occurs, while the total photometry is derived using a dilated version that encompasses all the flux from a source. 
An example of a galaxy segment pre- and post-dilation is provided in Fig. \ref{fig:SegmentDilationExample}.

For applications that require the complete flux of a source (such as survey selection or SED fitting), it is the \textit{total} photometry that is preferable. 
Because the dilated segments also increase the noise that is included in the segment, the segment dilation has the consequence of introducing greater error into the photometry measurements. 
For this reason, applications that require more precise relative photometric measurements between bands (such as photometric redshifting), the \textit{colour} photometry is preferable. 
To distinguish between these photometry types, the suffixes \texttt{total} and \texttt{colour} are used for all fluxes and flux errors.

Note that the two flavours of segment photometry presented here are different to aperture photometry, which uses circular or elliptical apertures to measure the fluxes of sources. Aperture photometry is extracted for the WAVES photometric catalogue in the context of fibre magnitudes, which are discussed in detail in Sec. \ref{sec:FibreMagnitudes}. 

\subsubsection{Source coordinates}
\label{sec:coordinates}

The coordinates of each source are defined in a number of ways in the catalogue. 
In each band (including the detection image), a set of coordinates is extracted to reflect the position of the brightest pixel in the segment (referred to as the \texttt{max} coordinate), and also a separate set of coordinates is extracted to reflect the position of the light-weighted centre of the segment (referred to as the \texttt{cen} coordinate). 
While the \texttt{max} coordinate is discretised at the pixel scale, the \texttt{cen} coordinate can be positioned anywhere within a single pixel, and as such is non-discretised. 
As a consequence, for typical symmetric sources, the \texttt{cen} and \texttt{max} coordinates are expected to agree within the pixel scale of the images (0.3$''$). 
In more extended sources with sub-structure, the \texttt{cen} and \texttt{max} coordinates are likely to deviate. 

\begin{figure}
	\centering
	\includegraphics[width=85mm]{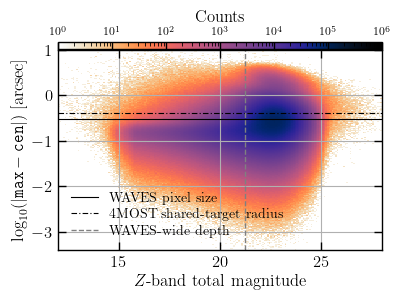}
	\caption{Separation of the \texttt{cen} and \texttt{max} coordinates as a function of $Z$-band magnitude, as computed from the detection image. The WAVES pixel size is shown in the solid black line, whereas the shared-target radius used to identify common sources in 4MOST is shown as the black dashed-dotted line. The WAVES-deep spectroscopic depth is shown in the dashed grey line.  }
	\label{fig:SourcePositions}
\end{figure}

Fig. \ref{fig:SourcePositions} shows how the separation between \texttt{cen} and \texttt{max} coordinates varies as a function of the $Z$-band magnitude. 
It is worth highlighting that the vast majority of sources have coordinate measures that agree within a single pixel. 

Derived source positions in both the \texttt{cen} and \texttt{max} form are provided in the photometry as computed in the detection image, as well as the $r$-, $g$-, and $Z$-band images. 
These coordinate definitions are particularly important for the computation of fibre magnitudes (as discussed in Sec. \ref{sec:FibreMagnitudes}).

\subsection{Z-band patching}

Because WAVES is selected on the Z-band, it is critical that for each source we have an estimate of the Z-band magnitude. As evident from Figs. \ref{fig:TilingWAVES-N_VISTA} and \ref{fig:TilingWAVES-S_VISTA}, there are small gaps in the Z-band coverage, and therefore in these regions we do not have a true estimate of the photometry. 

The Z-band patching is achieved through colour transforms using the magnitudes in neighbouring bands, as determined using the SED fitting tool \textsc{ProSpect} \citep{robotham2020}, and outlined by \citet{robotham2020a}. 
The first round of patching is conducted for sources missing $Z$, but for which $i$ and $Y$ band photometry exist,via: 
\begin{equation}
	Z = Y + \alpha_{iY} (i - Y) + \beta_{iY}
	\label{eqn:iYconversion}
\end{equation}
where $\alpha_{iY} = 0.4912$ and  $\beta_{iY} = -0.0281$.  The spread in this conversion (based on typical SED variation of the galaxy population) is estimated to be 0.0134. 
For sources missing both $Z$ and $Y$, the colour conversion is conducted using $r$ and $i$ bands according to:
\begin{equation}
	Z = i + \alpha_{ri} (r - i) + \beta_{ri}
	\label{eqn:riconversion}
\end{equation}
where $\alpha_{ri} = -0.7044$ and  $\beta_{ri} = 0.004$. The spread in this conversion (based on typical SED variation of the galaxy population) is estimated to be 0.0194. 

The above conversions are applied to \texttt{mag\_Z\_VISTA\_total} and \texttt{mag\_Z\_VISTA\_colour} columns in the final catalogue (but not the corresponding fluxes). To identify the sources that have been patched, a \texttt{flag\_patch} flag is set to 1. 

\subsection{Artefact Flagging}

Artefacts refer to all sources that are either not astrophysical in origin (such as detected noise spikes, ghosting from bright sources, diffraction spikes, satellite trails) or unintentional astrophysical events (like cosmic ray or asteroid detections). A number of different criteria are used to identify such sources and flag them as artefacts. 

If a detected source is smaller than one pixel based on its computed half-light radius, it is likely to be a cosmic ray or noise spike. These are identified via $\rm{log10}(\rm{R}_{50}/\rm{arcsec}) < -0.4$. 
If a source has an improbable $(r-Z)$ colour, then it is likely to be caused by an optical artefact, or only detected in one band (such as an asteroid trail). These sources are identified by $(r_t  - Z_t) < -0.75$. 

Due to the masking implemented when generating the detection image (as outlined in Sec. \ref{sec:WideDetection}), not all stellar ghost structures will appear in the $r+i+Z+Y$ detection images. As such, we find that the ghosts that \textit{do} appear in the detection image are flooded with detections of artefacts (where these structures were not masked originally) and in others only the genuine astrophysical sources have been detected. 

Artefact flagging in the DDFs follows a slightly different procedure with additional criteria, due to the more variable depth of the imaging. In addition to the flagging of artefacts with $\log_{10}(R_{50}) < -0.4$, we flag artefacts according to the following cuts: $(r_t  - Z_t) < -0.75$, $(r_t - Z_t) > 3$, $(i_t  - Z_t) < -1.5$ and $(i_t  - Z_t) > 3$. Furthermore there is a final grouping of 365 sources in the DDF region for which artefacts were identified manually by eye. 

\subsection{Fibre Magnitudes}
\label{sec:FibreMagnitudes}

Fibre magnitudes are computed using the \texttt{profoundAperPhot} function, added to \textsc{ProFound} in 2025. 
It uses an adjusted aperture flux measurement to attribute fractional pixel overlap at the edges of circular apertures, and is accurate to a couple of percent for the combination of 4MOST fibre size (1.45$''$) and WAVES photometry pixels scale (0.3$''$). 
Whilst it can be used in a de-blending mode (where fibres can overlap in the image domain and flux is split between sources) it is not clear this represents the best definition of ``fibre magnitude" for the purposes of WAVES. Therefore, we return all of the flux belonging to each fibre regardless of overlap. 
In practice, due to fibre collision considerations, this is not an issue for the final submitted 4MOST catalogue (objects cannot be supplied that are separated by less than the 4MOST shared target radius of 0.4$''$).

Uncertainties in fibre magnitudes are computed in each tile independently, by computing the fibre magnitudes in 1000 random apertures placed on the sky, and using the variation in resulting fluxes to compute the fibremag uncertainty. This is achieved using the \texttt{profoundAperRan} function. As a consequence, the flux error assumed for fibre magnitudes is constant across individual tiles. 

Fibre magnitudes are computed at a number of different coordinate definitions across a few bands of scientific interest.
Coordinates are defined in the $r_{\rm VST}$ band as both the central and the maximum coordinates. In scenarios where $r$-band photometry is unavailable, the central and max coordinates as defined in the detection band are used. 
The \texttt{fibre\_coordinate\_definition} column in the photometry catalogue indicates whether these coordinates have been either defined in the $r$ or the \texttt{detection} band. 
 
We compute the fibre magnitude with a diameter of 1.45$"$ (consistent with the 4MOST fibre) at both the \texttt{cen} and \texttt{max} coordinates (as outlined in Sec. \ref{sec:coordinates}) in the $g$, $r$, and $Z$ bands. 
We also apply a colour conversion to compute the equivalent SDSS $r$-band fibre magnitude, as this is a commonly used band for observation planning. 
The colour conversion is computed according to \citet{robotham2020a} and is given by:
\begin{equation}
	r_{\rm SDSS} = r_{\rm VST} + \alpha_{rg} (r_{\rm VST} - g_{\rm VST}) + \beta_{rg}
	\label{eqn:rSDSSconversion}
\end{equation}
where $\alpha_{rg} =  -0.0521$ and $\beta_{rg} = -0.0039$. 
The uncertainty in these fibremags is computed by summing the measured $r_{\rm VST}$ uncertainty with the conversion spread in quadrature, where the conversion spread is given by $\sigma = 0.0023$. 

It is desirable, for the sake of planning observations, to reduce the exposure time required to collect a redshift for a source. Therefore, it is preferable to target the coordinate on the galaxy that results in the most flux entering the fibre. The band used depends on the availability of imaging for that particular source. The rank order of fluxes is $r_{\rm SDSS}$, $Z_{\rm VISTA}$, $r_{\rm VST}$, $g_{\rm VST}$. Since both $g_{\rm VST}$ and $r_{\rm VST}$ are required to compute the $r_{\rm SDSS}$, a missing measurement in either band will mean that no value is possible to measure. We go through the list of bands until a fibre magnitude has been measured for every source. 
This band identification is conducted separately for the cen and max coordinate fibremags for each source. 

The final selection of the best fibremag measurement per source is done iteratively:
\begin{enumerate}
\item In the scenario that the best bands are different, then the version that has the $r$-band SDSS fibre mag should be preferred
\item Of the remaining ones that are different, prefer those that have a $Z$-band value
\item Of the remaining ones that are different, prefer those that have an $r$-band value
\item Of the remaining ones that are different, prefer those that have a $g$-band value
\item For the majority of sources with the same preferred band for both \texttt{max} and \texttt{cen} coordinates, the preferred position will be the one where the fibre magnitude is lower (brighter). 
\end{enumerate}
The \texttt{fibre\_band\_best} column in the photometry catalogue indicates which band has been used for the optimal fibre magnitude. 
The \texttt{ fibre\_position\_best} column in the photometry catalogue indicates which coordinate position (\texttt{cen} or \texttt{max}) has been used for the optimal fibre magnitude. 

The \texttt{mag\_fibre\_best}, \texttt{mag\_fibre\_err\_best} and \texttt{surface\_brightness\_fibre\_best} columns then indicate the best estimate of the fibre magnitude, magnitude error, and surface brightness given the \texttt{fibre\_coordinate\_definition},\texttt{ fibre\_position\_best}, and \texttt{fibre\_band\_best} properties. 
The vast majority of sources use the $r$-band coordinate definitions (99.86\%), with only small gaps in $r$-band coverage resulting in 0.14\% of sources requiring coordinate definitions in the detection band. 
98.22\% of sources have fibre magnitudes provided in the SDSS $r$-band, with 1.69\% of sources given in the VISTA $Z$-band, 0.07\% of sources with values in the VST $r$-band, and a tiny minority of 0.01\% of sources with only a VST $g$-band fibre magnitude. 
Because the central coordinates are less discretised than the maximum pixel coordinates, the best fibremag position is derived from the cen position for 66.87\% of sources, with the max coordinates preferred for the remaining 33.13\%. 

\begin{figure}
	\centering
	\includegraphics[width=85mm]{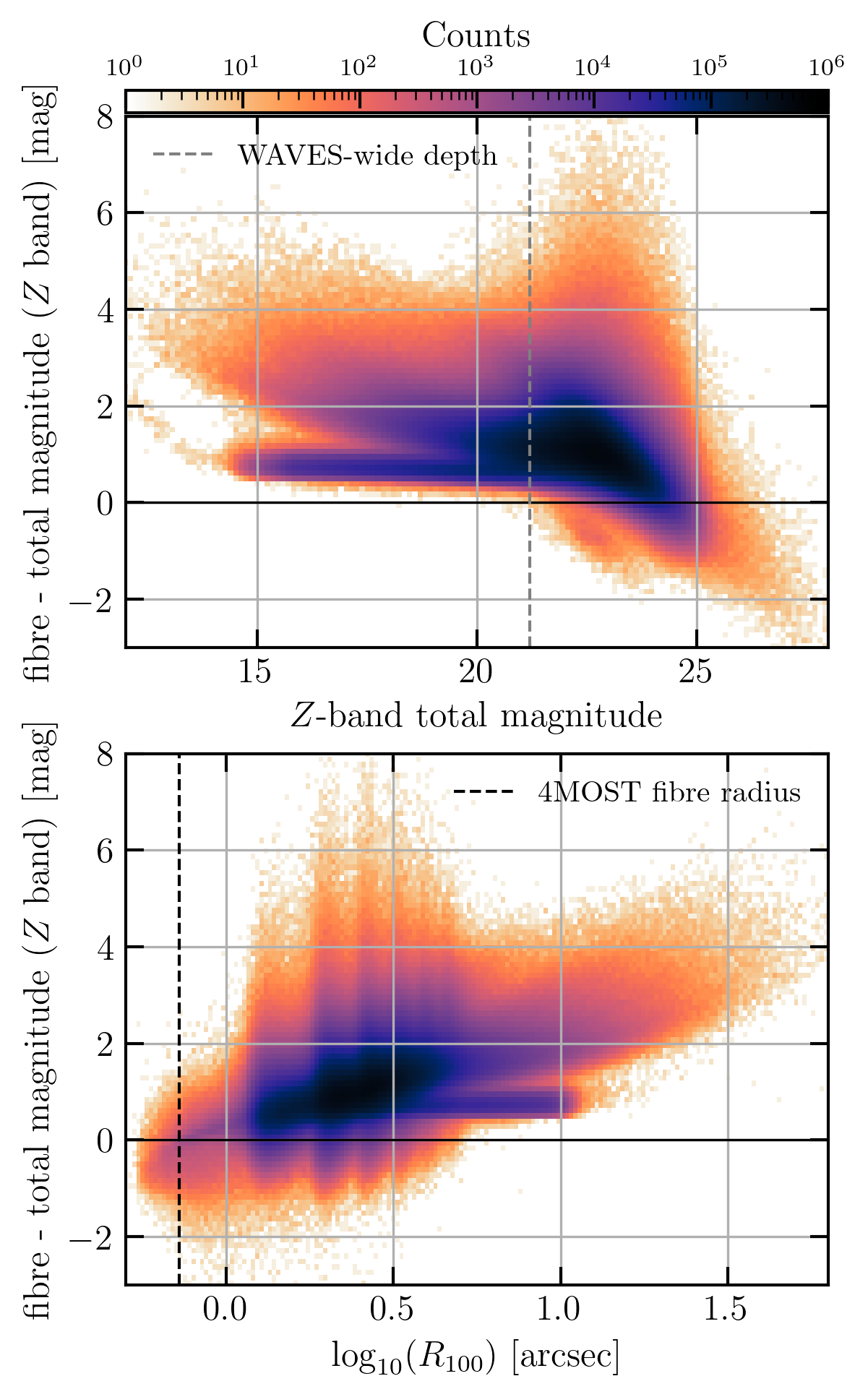}
	\caption{\textbf{Top}: Demonstration of the relationship between $Z$-band fibre magnitudes and total $Z$-band magnitudes. 
	\textbf{Bottom}: Difference between the total and fibre magnitudes plotted against the total radius of the segment. }
	\label{fig:FibreMags}
\end{figure}

The relation between the total $Z$-band magnitudes of all non-duplicated, non-masked, and non-artefact sources and the $Z$-band fibre magnitude at the \texttt{max} coordinate is shown in Fig. \ref{fig:FibreMags}.
The $Z$-band fibre magnitude used to generate Fig. \ref{fig:FibreMags} was selected as the version (either \texttt{cen} or \texttt{max}) that yielded the lower (brighter) value, to be consistent with the manner used to select the target coordinates for 4MOST spectroscopic observations. 
For almost all sources (as would be expected), the fibre magnitudes are fainter than the total magnitudes. 
The exception to this is a population of sources at faint magnitudes (beyond the depth of the WAVES spectroscopic sample) where the fibre magnitudes are brighter. 
As seen from the bottom panel, these sources also tend to have smaller segment sizes. 
This occurs when the fibre position is toward the edge of a segment, and hence the flux from beyond the segment contributes to the fibre magnitude. 
The parallel tracks populated by stars (the horizontal line with a magnitude difference of $\sim$0.8) and galaxies (the broader population with greater magnitude difference at the brighter end) can be seen also to clearly separate in this parameter space for sources above the WAVES-Wide spectroscopic limit. 

\subsection{Masks}

To restrict the catalogue to uncontaminated regions, a number of masks are implemented. These are outlined in the following subsections. 

\subsubsection{Star Masks}

\begin{figure}
	\centering
	\includegraphics[width=85mm]{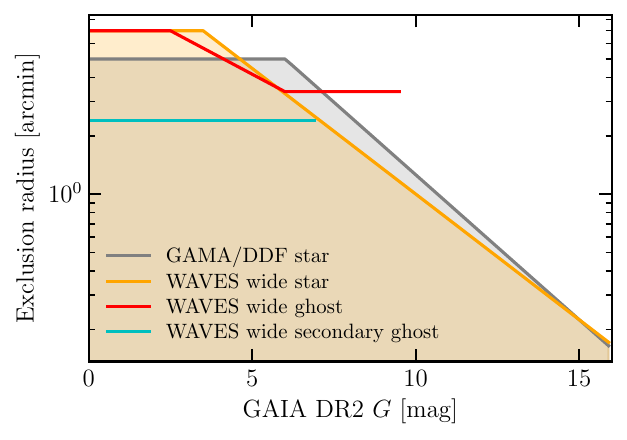}
	\caption{Exclusion radius as a function of $G$-band magnitude from Gaia stars.  }
	\label{fig:MaskingRadii}
\end{figure}

The regions around bright stars are contaminated by stellar flux, and therefore require masking from the input catalogue.
Stars that require masking are identified as those from the Gaia DR2 catalogue with $G < 16$. 
A circular mask around each star is implemented, with the radius of the circle computed based on the magnitude of the star. 
The approach is slightly different in the wide regions versus the DDF regions, as a consequence of the different imaging depth. The masking radius in the wide regions is given as Eqn \ref{eqn:starradius}
\begin{equation}
r_{\rm star, wide}[\mbox{arcmin}] = \begin{cases}
	10^{(1.3-0.13G)}, & \text{if } 3.5 < G < 16 \\
	7, & \text{if } G \leq 3.5
\end{cases}
\label{eqn:starradius}
\end{equation}
In the DDF regions, we employ the identical masking radius as was used in the GAMA regions, and is given by Eqn. \ref{eqn:starradius_DDF}. 
\begin{equation}
	r_{\rm star, DDF}[\mbox{arcmin}] = \begin{cases}
		10^{(1.6-0.15G)}, & \text{if } 6 < G < 16 \\
		5, & \text{if } G \leq 6
\end{cases}
\label{eqn:starradius_DDF}
\end{equation}
These criteria were derived largely by eye, to ensure that the starmask adequately covered regions of photometry impacted by large nearby stars. 
The exclusion radius as a function of $G$-band magnitude applied for WAVES is shown in Fig. \ref{fig:MaskingRadii} as the orange line, and compared with the equivalent applied in GAMA (and the DDF regions) by \citet{bellstedt2020a} as the grey line. Note that the exclusion radius is generally smaller in the wide regions of WAVES because the ghosted regions are flagged in a separate step, however for the very brightest stars, we apply a more generous exclusion radius than GAMA. 

This stellar masking process results in a reduction of the survey area by 4.3\% in WWN, and 4.1\% in WWS. 
In the DDF regions, this reduction of survey area is 5.9\% in WD01, 4.4\% in WD02, 5.5\% in WD03, and 6.2\% in WD10.

\subsubsection{Stellar Ghost Masks}

Separately to the regions around the stars themselves, we flag sources that are likely to be contaminated by stellar ghosting in the VST bands via a separate ghost mask. 
Ghosts are identified for all stars in the Gaia DR2 catalogue that have $G<9.6$ using code prepared for the KiDS survey to identify the relative position of ghosts based on the central coordinates of individual exposures. 
The shift between the ghost coordinate and the corresponding star is dependent on the distance between the star and the central pointing of each tile. As such, the coordinates of potential ghosts are computed relative to each tile in the pointing, using the same process as in the THELI \citep{schirmer2013} reduction of KiDS DR5 \citep{wright2024}. 

For each stellar ghost identified, the radius of the resulting ghost is determined via the following equation. 
\begin{equation}
	r[\mbox{arcmin}] = \begin{cases}
		3.39, & \text{if } 6 < G < 9.6  \\
		10^{(1.07-0.09G)}, & \text{if } 2.5 < G \leq 6 \\
		7, & \text{if } G \leq 2.5
	\end{cases}
	\label{eqn:ghostradius}
\end{equation}
Ghosts positions are included in the ghost list if their central coordinate falls within a 1.4$^{\circ}$ box centred on the tile centre. 
Due to the overlapping tiling pattern, in the overlap regions it is possible for two ghosts to appear per star. 

\begin{figure}
	\centering
	\includegraphics[width=85mm]{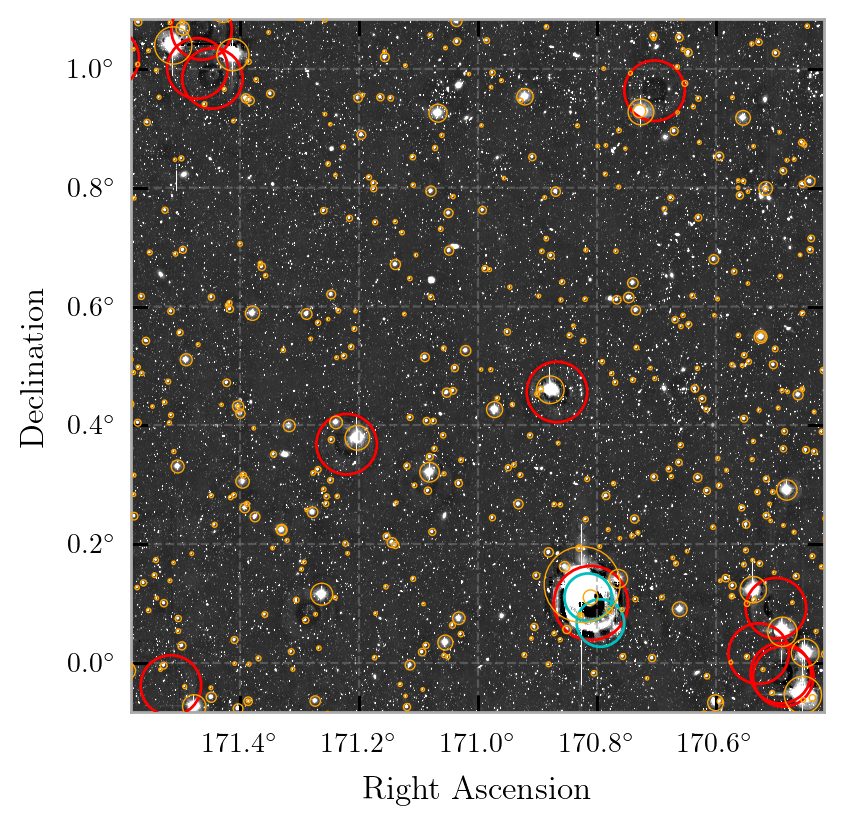}
	\caption{An example square degree detection stack image showing the starmask regions in orange, primary ghost regions in red, and secondary ghost regions in cyan. The pixel range of the image has been slightly restricted to highlight the ghosting present.  }
	\label{fig:Starmask_example}
\end{figure}

For the very brightest stars with $G<7$, a secondary ghost was identified. These were masked with a smaller radius of 2.4$'$. 
Secondary ghosts positions are included in the ghost list if their central coordinate falls within a 1.44 degree box centred on the tile centre (note the different number than the primary ghost position). 
An image of an example square degree is shown in Fig. \ref{fig:Starmask_example}, with the stellar- and ghost-masked regions overlain in circles. 

This ghost masking process results in the reduction of survey area beyond the star masking of 2.3\% in WWN and 2.2\% in WWS. 

Due to the irregular tiling with which observations were conducted in the DDF regions, prevalent ghosts are identified by eye, rather than algorithmically. 
Ghosts were identified visually through the characteristic ``doughnut" feature in the detection image, often accompanied by a circular overdensity of detected sources. 
The central coordinate of each ghost is isolated by eye, and a mask with a radius of either 3.39$'$ or 2.4$'$ is selected, depending on whether the imaging artefact is a primary or secondary ghost. This results in the identification of 41 ghosted regions in the DDF catalogues.

This manual masking of ghosts in the DDF regions further reduces the survey area by 0.4\% in WD01, 0.2\% in WD02, 0.6\% in WD03, and 0.4\% in WD10 beyond star-masking.

\subsubsection{Galaxy and Globular Cluster Masks}

\begin{figure}
	\centering
	\includegraphics[width=85mm]{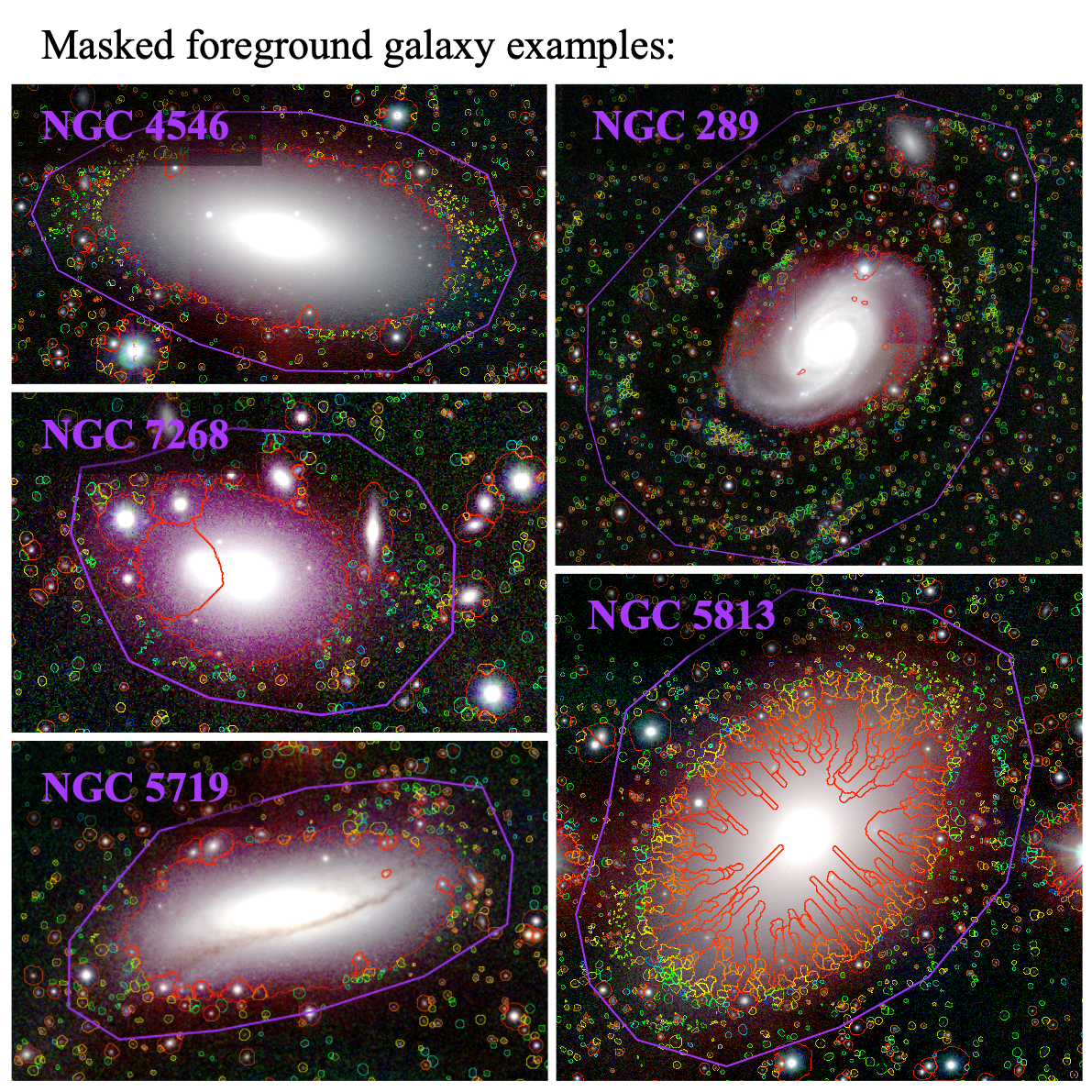}
	\caption{A selection of polygon-masked galaxies, with the manually defined polygon shown in purple. From top right in clockwise order, these sources are NGC 289, NGC 5813, NGC 5719, NGC 7268, and NGC 4546. Note that the segmentation map of NGC 5813 was manually fixed in the main tile, but the fragmented segmentation map shown occurs in a neighbouring tile, in which the source was not fixed.   }
	\label{fig:Galaxymask_example}
\end{figure}

In addition to the masking already done, some additional masking is required for large foreground sources that were not automatically flagged for a number of reasons:
\begin{enumerate}
	\item Some sources were missed in the defragmentation process, and are masked out in the photometry catalogue, identified through visual inspection of the source catalogue that demonstrated artificial overdensities. 
	\item Despite the defragmentation of the segmentation map, in some cases the extended diffuse material of the galaxies appears in the catalogue as many separate sources, which are not of interest to target for WAVES. These were identified through visual inspection of the source catalogue that showed artificial overdensities in ring-like structures. 
	\item The regions around very large galaxies have a tendency to be over-subtracted in the VST imaging, and hence the detection of sources is inaccurate in this region. 
	\item Large foreground NGC sources are masked to provide better estimates of the overall survey area. 
\end{enumerate}
The specification of masked regions was done manually, conducted through the generation of polygon masks (i.e. regions on the sky identified by the coordinates of their vertices) that were applied to the catalogue.
Some examples of such masking are shown in Fig. \ref{fig:Galaxymask_example}.

The WWS region covers two large foreground sources, for which we define a circular mask.
The first is the Galactic globular cluster NGC 1049 (Fornax 3) at (RA $=39.925^{\circ}$, Dec $=-34.6^{\circ}$), and is masked with a radius of 0.7 degrees, and the second is the Sculptor dwarf spheroidal galaxy at (RA $=15.0^{\circ}$, Dec $=-33.716^{\circ}$), and is masked with a radius of 0.35 degrees. 

This final masking process further reduces survey area by 2.0\% in WWN and 2.2\% in WWS beyond that masked my star- and ghost-masking. No foreground sources have been identified for masking in the DDF regions. 

\subsubsection{Final coverage}

\begin{table*}
	\caption{Final sky area coverage of the WAVES regions after masked areas are removed. Note WD23 is embedded in WWS, and is therefore not included in the total values. \label{tab:coverage}}
	\begin{tabular}{|c|c|c|c|c|c|} \hline
		& \multicolumn{5}{c}{Sky Area} \\ \cline{2-6}
		& full region & star-masked & star- and ghost-masked & star- and polygon-masked & fully masked \\ 
		Region & (sq.\,deg.) & (sq.\,deg.)& (sq.\,deg.) & (sq.\,deg.)& (sq.\,deg.)  \\ \hline
		WWN & 534.8 & 512.2 & 499.7 & 511.9 & 499.5 \\
		WWS & 599.1 &  574.5 & 560.7 & 572.5  & 558.7 \\
		WD23  & 50.6 & 48.3 & 47.0 & 48.3 & 47.0\\
		WD01 & 4.17  & 3.93 & 3.91 & 3.93 & 3.91  \\
		WD02 & 4.17 & 3.99 & 3.98 & 3.99  & 3.98 \\
		WD03 & 4.17 & 3.94 & 3.91 & 3.94 & 3.91  \\
		WD10 & 4.17 & 3.91 & 3.89  & 3.91 & 3.89 \\ \hline
		Total & 1150.58 & 1102.47 & 1076.09  & 1100.17 &  1073.89\\ \hline
	\end{tabular}
\end{table*}

We calculate the unmasked footprint in sq deg, and then generate random catalogues with masking applied to find the fractional areas covered by each mask. These catalogues are generated until the masked fraction has converged for a given precision.
The total and effective unmasked areas in each of the WAVES subsurvey regions is summarised in Table \ref{tab:coverage}. 

Depending on the science case, different flags will be used for selection, and as such the resulting coverage implemented will vary. 
As an example, the spectroscopic selection for WAVES-Wide and WAVES-Deep will exclude sources in the starmask region, but will include sources in the ghostmask region. 
The reasoning behind this, is that sources close to foreground stars should be excluded from 4MOST observations, due to the difficulty of extracting a spectrum with contaminating stellar light. 
In the ghostmask region, however, the 4MOST observations are expected to be conducted successfully, the limitation is simply that our estimate of the photometry in some bands is reduced. 
Therefore redshifts will be collected for these sources, however, science applications that rely on complete photometry may benefit from excluding these sources. 
The flags provided in the photometry catalogue and the coverage values provided in Table \ref{tab:coverage} provide the user the necessary information to make this decision.

\subsection{Astrometric Correction}

\begin{figure*}
	\centering
	\includegraphics[width=180mm]{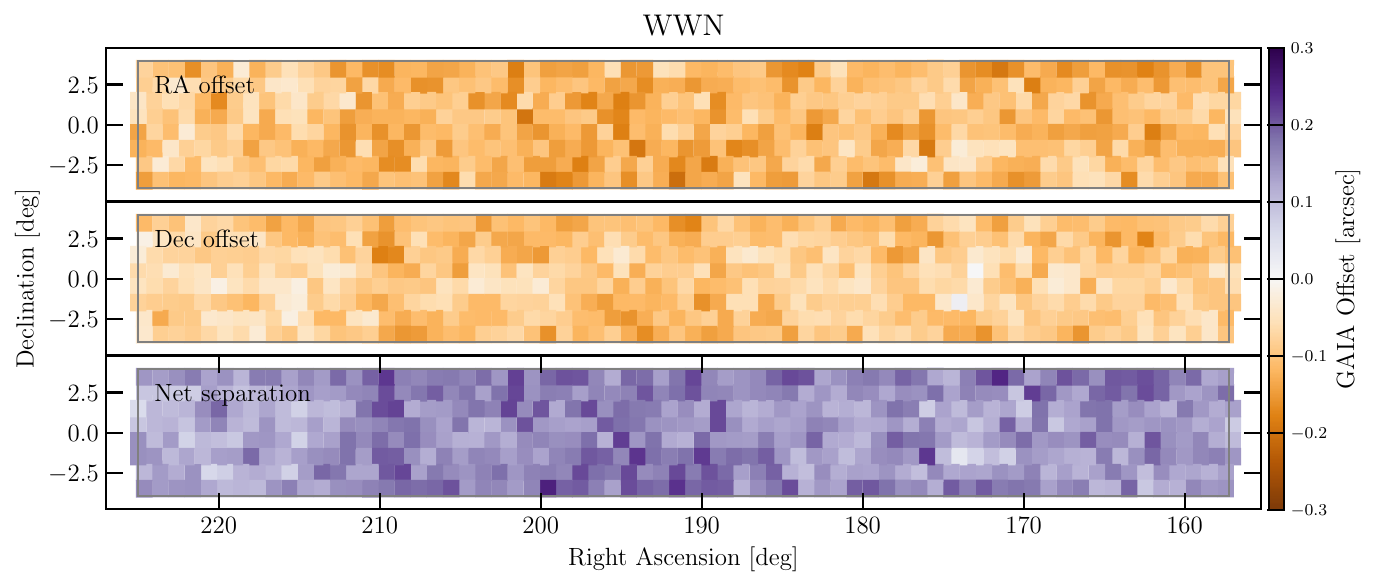}
	\caption{Extent of astrometric correction per tile in WAVES-N.  }
	\label{fig:AstrometricCorrectionWAVESN}
\end{figure*}

Accurate astrometry is critical not just to ensure that the correct objects are targeted for spectroscopic follow-up, but also to ensure that the identification of shared targets within 4MOST is conducted correctly. 
Shared targets in 4MOST will be identified with a cross-matching radius of 0.4", and for this reason astrometric shifts that are greater will result in the same physical object potentially being observed multiple times if targeted by different surveys. 

We conduct a per-tile correction of our astrometry, to ensure that it is in agreement with Gaia \citep{gaiacollaboration2016}. This is done by cross-matching sources within our catalogue from the Gaia quasars catalogues\footnote{\texttt{gaiaedr3\_agn\_cross\_id} and \texttt{gaiaqso\_x\_nscdr2\_0.5arcsec\_cut} catalogues} \citep{gaiacollaboration2021, nidever2021}, and computing the median offset between their coordinates, and those of the central r-band coordinates produced by \textsc{ProFound} (the \texttt{ra\_r\_VST\_cen} and \texttt{dec\_r\_VST\_cen} columns of our input catalogue). The central coordinates were selected to best reflect the catalogue coordinates of point sources like stars and quasars, and the r-band was selected as the most stable band within our photometric bands. 

Typically $\sim$80 objects are identified per tile by which to conduct astrometric corrections. 
The median correction derived in each tile is plotted in Fig. \ref{fig:AstrometricCorrectionWAVESN} for WWN, with the equivalent figure for WWS presented in Fig. \ref{fig:AstrometricCorrectionWAVESS}. The RA and Dec offset are shown separately in the top two panels, with the net offset presented in the bottom panel. The offsets are generally low, with a median offset of 0.15" in WWN, and 0.17" in WWS. At most, the astrometric correction applied is 0.3", which is of the same magnitude as the pixel scale itself, indicating that the astrometric corrections applied in WAVES are sub-pixel in general.  
Gaia-corrected coordinates are indicated with the \texttt{\_gaia} suffix in the photometry catalogue. 

After applying the astrometric correction, an overall median astrometric offset of 0.1054" is derived, with zero systematic shift in either RA or declination, as computed based on the astrometric verification procedure implemented within 4MOST\footnote{The astrometric verification procedure was produced internally within 4MOST by Nikolay Kacharv as part of the Targeting Support Working Group IWG1}, using Gaia eDR3 frame rotator sources\footnote{\texttt{gaiaedr3\_frame\_rotator\_source} catalogue} as a reference point \citep{gaiacollaboration2021, gaiacollaboration2022}. 

\subsection{Galactic Extinction Correction}

\begin{figure*}
	\centering
	\includegraphics[width=180mm]{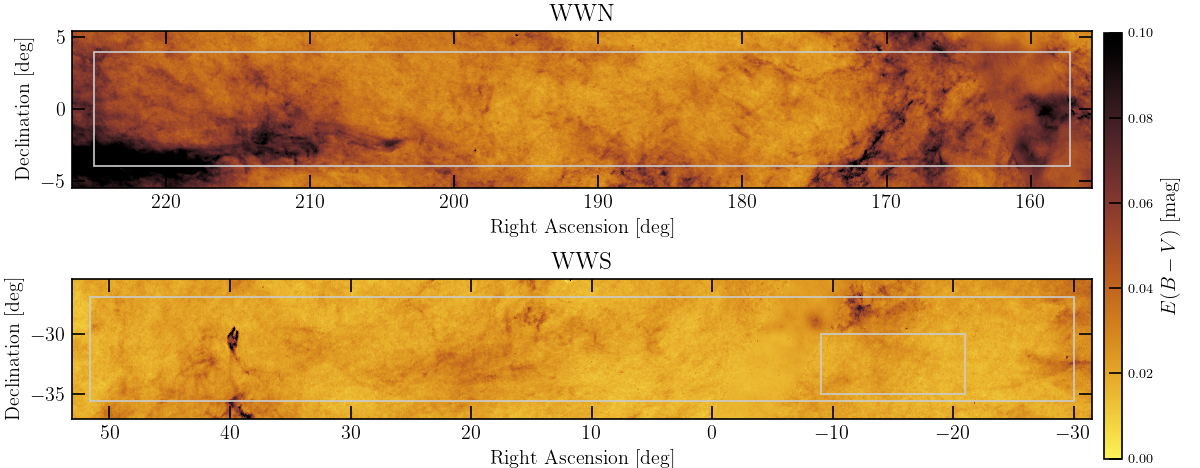}
	\includegraphics[width=180mm]{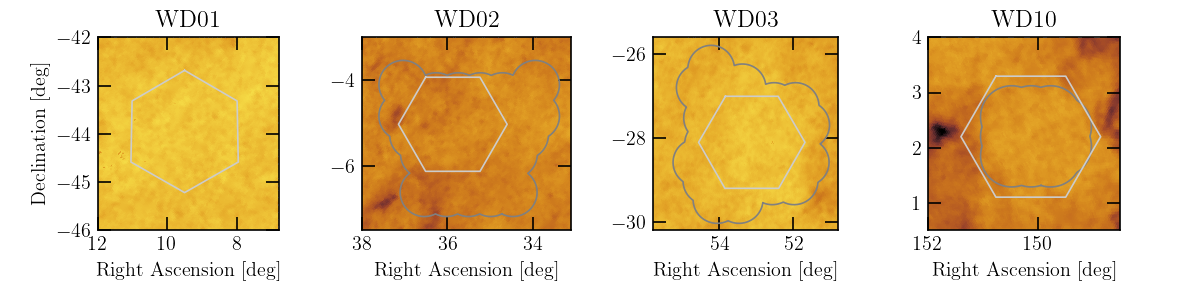}
	\caption{Extinction maps from \citet{planckcollaboration2013} used to conduct Galactic extinction corrections across the six WAVES fields. The extents of the WAVES regions are shown in light grey, with the Meerkat pointings in the DDF regions shown in dark grey.  }
	\label{fig:Extinction}
\end{figure*}

To correct our derived photometry for the effects of Galactic extinction, we follow the exact same procedure as implemented by  \citet{bellstedt2020a} for the GAMA survey. 
Here, we use the Planck $E(B-V)$ map\footnote{\texttt{HFI\_CompMap\_ThermalDustModel\_2048\_R1.20}, \url{https://irsa.ipac.caltech.edu/data/Planck/release_1/all-sky-maps/previews/HFI_CompMap_ThermalDustModel_2048_R1.20/index.html}} \citep{planckcollaboration2013}, as plotted in Fig. \ref{fig:Extinction}.

From this map we extract the $E(B-V)$ values, and convert the HEALpix values to RA and Dec, and identify the closest $E(B-V)$ value to each object in each of our catalogues. 
We determine the attenuation correction for each band in the normal way ($A_x = [A_x/E(B-V)] \times E(B-V)$) using the extinction co-efficients listed and cited in table 2 of \citet{bellstedt2020a} (which implicitly use the Galactic extinction law from \citealt{schlafly2011}). 
We then correct source magnitudes, magnitude errors, fluxes, and flux errors for {\it all} objects, regardless of classification or flags. 
Fibre magnitudes (as described in Sec. \ref{sec:FibreMagnitudes}) have \textit{not} been corrected for Galactic extinction, as they are intended to provide an estimate of the observable flux within a fibre aperture (useful for the estimation of required exposure times, for example). 

From Fig. \ref{fig:Extinction} it is evident that the extinction corrections are greatest at the edges of the WWN region, however WWS and the DDF regions require lower extinction corrections. 

By default, all fluxes in the photometry catalogue are extinction-corrected. The raw values uncorrected for extinction have been included in the catalogue, and indicated with the \texttt{\_uncorrected} suffix in the column name. 

\subsection{Duplicate Identification}

As described in Sec. \ref{sec:VSTprocessing}, to ensure full coverage of the WAVES regions, the individual imaging tiles overlap by 0.2 degrees. When combining all the sources together into a single catalogue for each WAVES region, it is crucial to flag these duplicates and identify the best version for final use. 

For the vast majority of sources, the segmentation map is equivalent regardless of which tile the source falls on. The only exceptions to this are: (1) sources that are on the very edge of a tile such that they are only partially detected, and (2) sources for which the defragmentation solutions are different in neighbouring tiles. 
To ensure that the most fragmented solution is preferred, the duplicated source with a lower flux is selected as the true source. 
Duplicated sources are identified via the \texttt{internalclean} function within the R package \textsc{celestial}, using a matching radius of 1$^{\prime\prime}$. 

When the defragmentation solution is different across tiles, it is important that the duplicate identification selects the correct version. 
In general, the automatic regrouping method described in Sec \ref{sec:Defragmentation} tends to be slightly aggressive in re-stitching fragments together, and the final visual intervention results in segments being separated. As such, the implemented duplicate flagging logic prefers the solution with a greater number of fragmented sources. This differs to the approach taken by \citet{bellstedt2020a}, where if a source in an overlapping region did not have a detected duplicate, it was marked as the duplicate as it was assumed to be incorrectly defragmented.  

For very large NGC sources on the border regions, it is possible that a duplicated version was missed for re-stitching entirely, and therefore is fixed in one tile, but remains fragmented in the neighbouring tile. In such a scenario, it is the less fragmented source that is actually preferred. In these rare cases, we have manually defined polygons within which to identify the tile that has the larger number of segments (implying a falsely fragmented solution), and manually flag these sources as duplicates. 

\subsection{Usage of flags in the catalogue}

\begin{figure*}
	\centering
	\includegraphics[width=180mm]{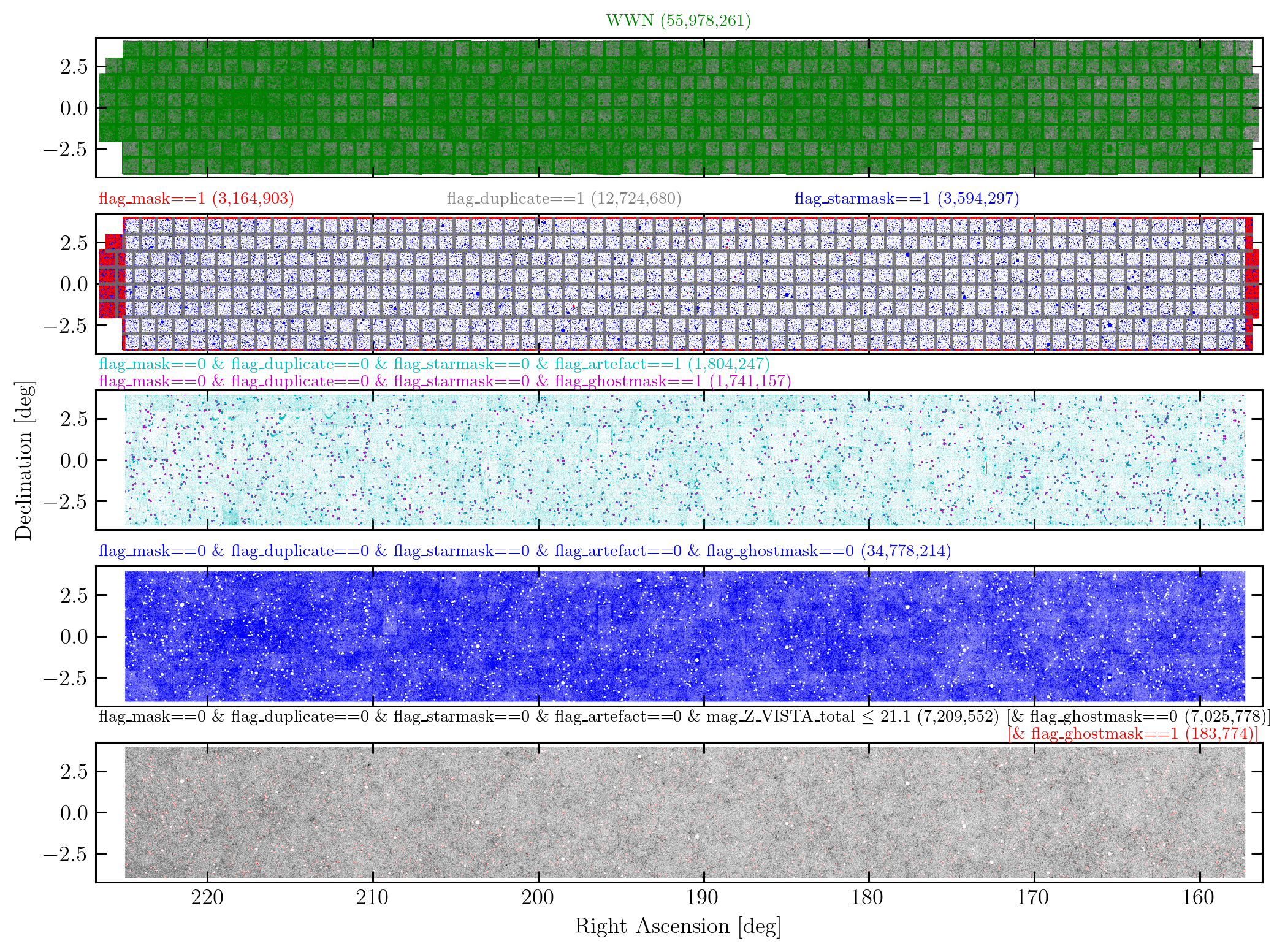}
	\caption{Data flow demonstrating the use of flags and classifications to go from the raw catalogue (top panel) to the final catalogue that is usable for survey selection (bottom panel), for WWN. 
		\textbf{Top panel:} All sources detected across the tiles. 
		\textbf{Second panel:} Masked sources (either with the region mask or the polygon mask) in red, starmasked sources in blue, and duplicated sources in grey. 
		\textbf{Third panel:} Sources that pass all flags in the second panel that are flagged as artefacts in cyan, and flagged as being in a ghost region in magenta. 
		\textbf{Fourth panel:} All sources that pass the flags in the second and third panels (real astrophysical sources). 
		\textbf{Bottom panel:} All astrophysical sources that are within the WAVES-Wide magnitude cut of $Z<21.1$. Those outside of ghosted regions are plotted in black, and those inside ghosted regions are plotted in red. 
		The number of sources resulting from each selection is indicated in the text above each subpanel, in the appropriate colour. 
		An equivalent figure showing WWS is provided in the Appendix.  }
	\label{fig:DataFlow_WAVES-N}
\end{figure*}

For science-grade sample selection from the WAVES photometry catalogue, it is essential that flags are applied. 
The following flags are provided in the catalogue: 
\begin{itemize}
	\item \texttt{flag\_mask}==1 indicates that the source is either outside the WAVES region, or masked by the polygon mask. 
	\item \texttt{flag\_starmask}==1 indicates that the source is within the starmask region. 
	\item \texttt{flag\_ghostmask}==1 indicates that the source is within the ghostmask region
	\item \texttt{flag\_duplicate}==1 indicates that the source is duplicated between neighbouring tiles. 
	\item \texttt{flag\_patch}==1 indicates that Z-band data is missing and has been patched using colour transforms. 
	\item \texttt{flag\_artefact}==1 indicates that the source has been identified as an artefact. 
\end{itemize}

An example of how to identify all unique astronomical sources with $Z<21.2$ that do not appear in masked regions is as follows: 
\begin{lstlisting}
	Selection = (flag_duplicate == 0) & (flag_mask == 0) & (flag_starmask == 0) & (flag_ghostmask == 0)  & (flag_artefact == 0) & (mag_Z_VISTA_total < 21.2)
\end{lstlisting}
This selection results in 7,598,581 sources in WW-N, 7,581,950 sources in WWS, and 210,530 sources in the four DDF regions. 
A demonstration of how the various flags in the catalogue can be used to make target selection is shown in Fig. \ref{fig:DataFlow_WAVES-N} for the WWN region. 

\section{Star-Galaxy separation}
\label{sec:StarGalaxySep}

\begin{figure*}
	\centering
	\includegraphics[width=180mm]{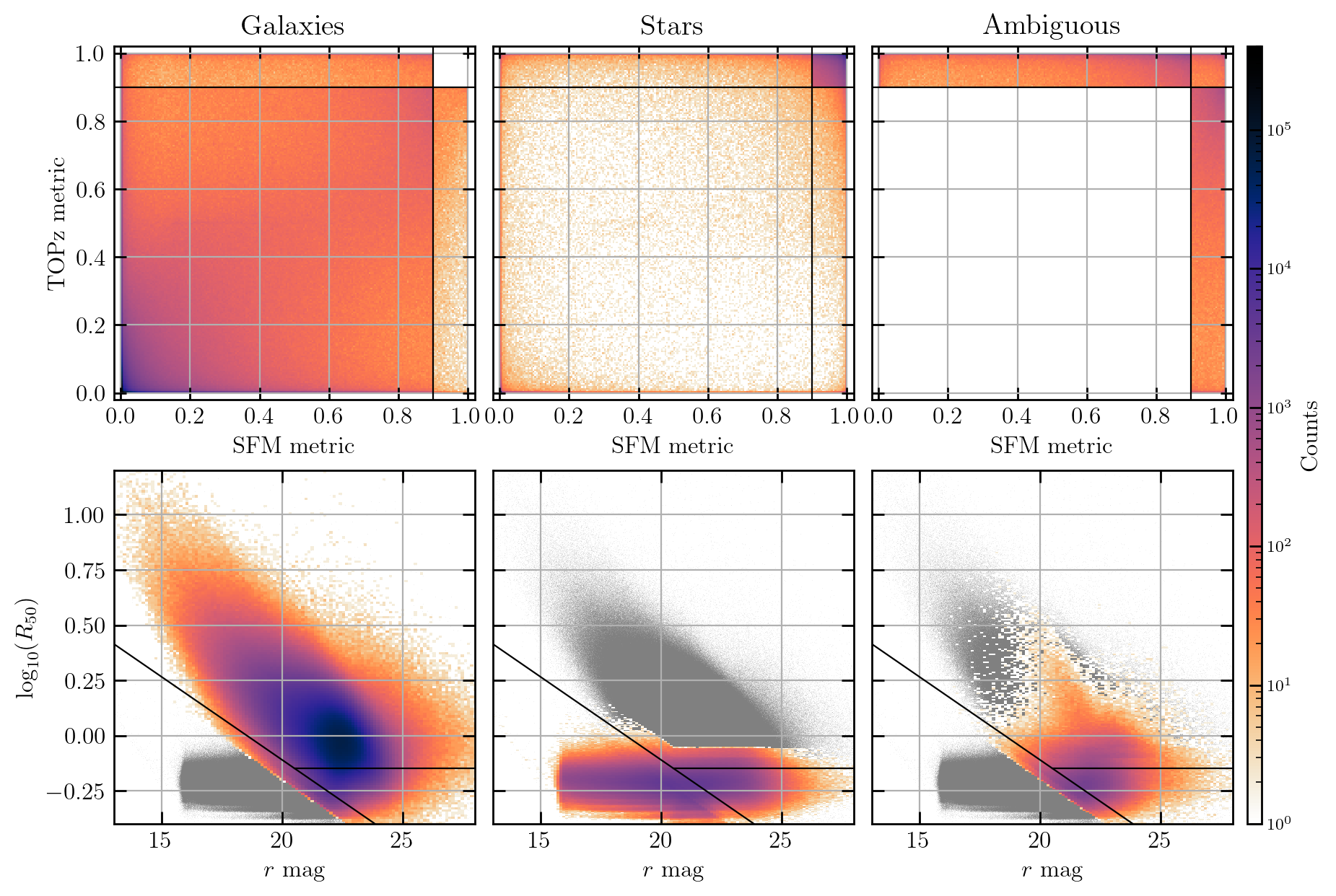}
	\caption{Demonstration of the parameter spaces used to define the star-galaxy separation, for non-masked astrophysical sources with $Z<22$. The top row plots the SFM stellar probability against the TOPz stellar probability. The bottom row presents the size against the $r$-band magnitude of the source, as given by $\log(\rm{R_{50}})$, which is the radius that contains 50\% of the light within each segment. The left, middle, and right columns show the occupation of the parameter spaces by galaxies, stars, and ambiguous sources respectively, with the full population of sources shown in the background in grey. }
	\label{fig:StarGalSep}
\end{figure*}

At the bright end, galaxies and stars fall into two distinct populations when plotted in terms of size--magnitude and colour--magnitude spaces, facilitating separation based on a simple combination of size and colour cuts, as done by \citet{bellstedt2020a}. 
At fainter magnitudes however, stars and galaxies increasingly overlap in size--magnitude and colour--magnitude space, resulting in large contamination of the galaxy population. 
As a consequence, the method of implementing the star/galaxy separation in WAVES (which extends deeper than previous wide area redshift surveys like GAMA) requires a different approach. Such an approach necessitates the use of the full photometric data extracted for individual sources, rather than just a handful of parameters. 
One such approach explored for the survey was through the use of a UMAP-based machine learning, which is capable of learning the multi-dimensional properties of the star and galaxy properties based on a known sample of sources, and then separates the sample into stars and galaxies. This approach results in a much lower contamination rate of the galaxy sample, as outlined by \citet{cook2024a}. 

For the sake of sample selection, two weaknesses were identified with this approach, despite its demonstrated efficiency of sample selection:
\begin{itemize}
	\item The classifications of the UMAP approach for individual sources can change when a different parent sample is used. The consequence is that UMAP-based classifications cannot be ensured to be reproducible. 
	\item The UMAP classification is binary, and cannot be modified to be more or less conservative without rerunning entirely. 
\end{itemize}
As a consequence, it was deemed necessary to implement a technique that is 100\% reproducible for a given source (regardless of the sample it is selected from), and that provides a parametric output that can be used for sample selection, that allows the WAVES survey selection to be responsive to additional information gained through Survey Program Validation experiments on 4MOST. 

We hence turn to template-matching techniques to provide indications as to how galaxy-like or star-like a source is. 
Two such template-matching techniques are Scaled Flux Matching \citep[SFM][]{baldry2021} (which makes use of empirical templates), and Tartu Observatory Photo-z \citep[TOPz][]{tempel2025} (which makes use of theoretical templates). 
Both SFM and TOPz produce a metric that outputs the weighted mean of the star/galaxy type as determined from template matching. A value of 1 indicates that the source is well represented purely by stars, whereas a value of 0 indicates that the source is well represented by purely galaxy templates. We combine these metric values to infer a star/galaxy classification for WAVES. 

The use of TOPz for star-galaxy separation is described in section 5 of \citet{tempel2025}.
A modification of SFM produces the metric describing how star-like a source is. 
A set of 407 templates for stars and 2254 templates for galaxies is used (where this likely includes a number of quasars). 
The templates are sets of 9-band fluxes from co-added fluxes selected in PCA space. 

To combine all this information, we define a series of constraints that add to a galaxy score. These are as follows:
\begin{align*}
	\rm{SFM\, metric} \leq 0.9, \,&\, \texttt{score} + 1 \\
	\rm{TOPz\, metric} \leq 0.9, \,&\, \texttt{score} + 1 \\
	(r_t < 20.5)\, \&\, (\log_{10}(R_{50}) > \Gamma_{0.99} -0.075(r_t-20.5)), \,&\, \texttt{score} + 1 \\
	(r_t \geq 20.5)\, \& \,(\log_{10}(R_{50}) > \Gamma_{0.99}), \,&\, \texttt{score} + 1 \\
	(\log_{10}(R_{50}) < \Gamma_{0.01} -0.075(r_t-20.5)), \,&\, \texttt{score} - 2 \\
\end{align*}
$\Gamma_{0.99}$ is the 99th percentile $\log_{10}$(\texttt{seeing\_detection}) value in each region, and $\Gamma_{0.01}$ is the 1st percentile $\log_{10}$(\texttt{seeing\_detection}) value. To be conservative (given the relatively simplistic manner of measuring the seeing in each tile), we add 0.05 to each of these values. These values are presented for each region in Table \ref{tab:SeeingCuts}. Here, \texttt{seeing\_detection} has been derived from the detection image by identifying the median $R_{50}$ value of Gaia stars in the 16th to 17th magnitude range. $R_{50}$ refers to the \texttt{radius\_segment\_50\_detection} column, which measures the radius of the segment in the detection image that contains 50\% of the light. $r_t$ refers to the total magnitude of the source in the $r$ band, as derived from the fluxes provided in the catalogue as the \texttt{flux\_density\_corrected\_r\_VST\_total} column. 

\begin{table}
	\centering
	\caption{$\Gamma$ values (derived from the measured seeing) used in each region to conduct the additional size cut in the star/galaxy separation. The median seeing value used to plot the lines in Fig. \ref{fig:StarGalSep} are provided as $\Gamma_{0.5}$. }
	\label{tab:SeeingCuts}
	\begin{tabular}{|c|c|c|c|}
		\hline
		Region & $\Gamma_{0.01}$ & $\Gamma_{0.5}$ & $\Gamma_{0.99}$  \\
		\hline
		WWN & -0.231 & -0.161 & -0.101 \\
		WWS & -0.204 & -0.136 & -0.055 \\
		WD01 & -0.138 & -0.095 & 0.131 \\
		WD02 & -0.145 & -0.082 &  -0.034 \\
		WD03 & -0.124 & -0.083 & -0.003  \\
		WD10 & -0.088 & -0.020 & 0.090 \\
		\hline
	\end{tabular}
\end{table}

Objects with \texttt{score} $\geq 2$ are classed as galaxies, objects with \texttt{score} $\leq 0$ are classed as stars, and objects with \texttt{score} $=1$ are deemed ambiguous. 
These relevant parameter spaces are presented in Fig. \ref{fig:StarGalSep}. The top row shows the distribution of both stellar probability values, and the bottom row shows the $r$--$\log_{10}(R_{50})$ parameter space. Galaxies are shown in the left, stars in the middle, and ambiguous sources on the right. 

Within this classification scheme, QSOs are not explicitly classed in their own category. While quasar templates were included in the empirical set used by SFM, they were not included in TOPz. 
As such, we expect that QSOs will be treated inconsistently in terms of their SFM and TOPz metrics (whether they are deemed to be more star-like or galaxy-like). 
Due to the additional size cut implemented in the classification, we anticipate that QSOs will be more likely to be classified as stars, and hence under-represented in a galaxy selection conducted with this catalogue. 
Understanding how QSOs are treated in our classification is one of the goals of the WAVES experiments during Survey Programme Validation on 4MOST. 

\begin{figure}
	\centering
	\includegraphics[width=85mm]{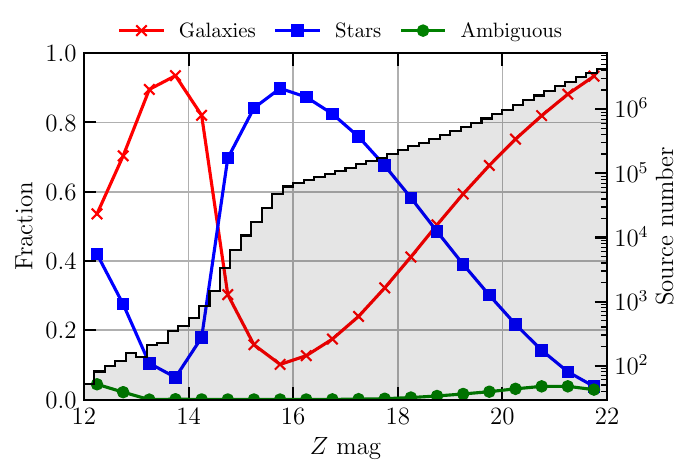}
	\caption{The fraction of sources classified as stars, galaxies, or ambiguous, as a function of the $Z$-band magnitude. The drop-off of sources with $Z<16$ is a consequence of the star masking applied, which removes from selection the majority of bright stars.  }
	\label{fig:StarGal_Fractions}
\end{figure}

Fig. \ref{fig:StarGal_Fractions} shows the fraction of sources as a function of $Z$-band magnitude. 
This highlights that the fraction of ambiguous sources is overall small ($\sim$ 3\%), with slightly higher fractions at the faintest magnitudes, where the star/galaxy classification is the most difficult. 
Beyond the spectroscopic limit of WAVES, $\sim$ 90\% of sources are classified as galaxies.

\begin{figure*}
	\centering
	\includegraphics[width=180mm]{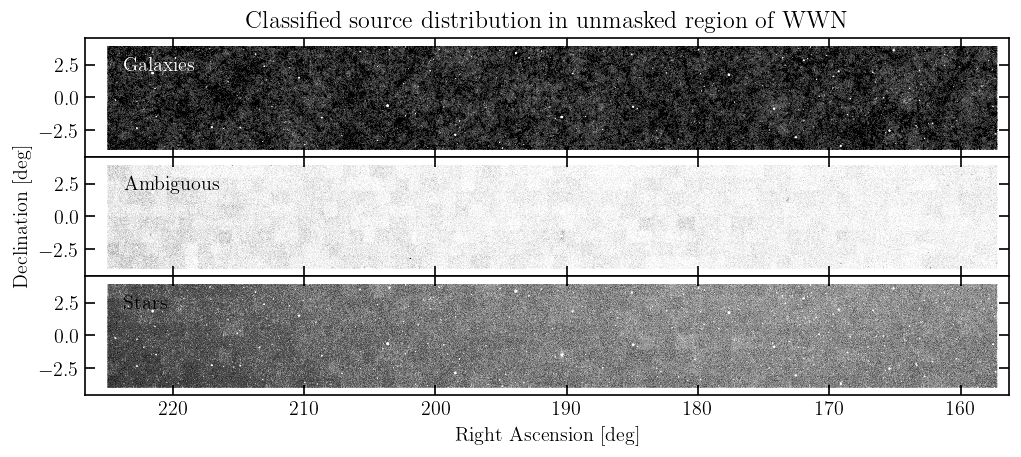}
	\caption{Spatial distributions of galaxies, ambiguous, and star sources with $Z<21.25$ in WWN, with all masked sources removed.  }
	\label{fig:StarGalDistribution_masked}
\end{figure*}

The distributions of these sources on the sky are shown in Fig. \ref{fig:StarGalDistribution_masked}, only showing the region after application of the starmask and the polygon mask. 
Here, the top panel shows the coordinates of galaxies, the middle panel shows ambiguous sources, and the bottom panel shows the stars. 
Note that the gradient of stars changes with right ascension, which is consistent with the changing distance to the Galactic plane. 
The same trend is visible in the ambiguous source distribution (albeit to a lesser extent), highlighting that at least a fraction of the ambiguous sources are likely to be stars. 
Visually, there is a clear fluctuation in the density of ambiguous and star sources in the sky that links to the observed tiling pattern, highlighting that sky conditions and seeing are having a notable impact on the capacity of the template-based methods to distinguish stars and galaxies.

\section{Verifications}
\label{sec:verif}

Here we discuss a number of comparisons and verifications to demonstrate the veracity of the photometry catalogues. 

\subsection{Comparison to KiDS DR5}

\begin{figure}
	\centering
	\includegraphics[width=85mm]{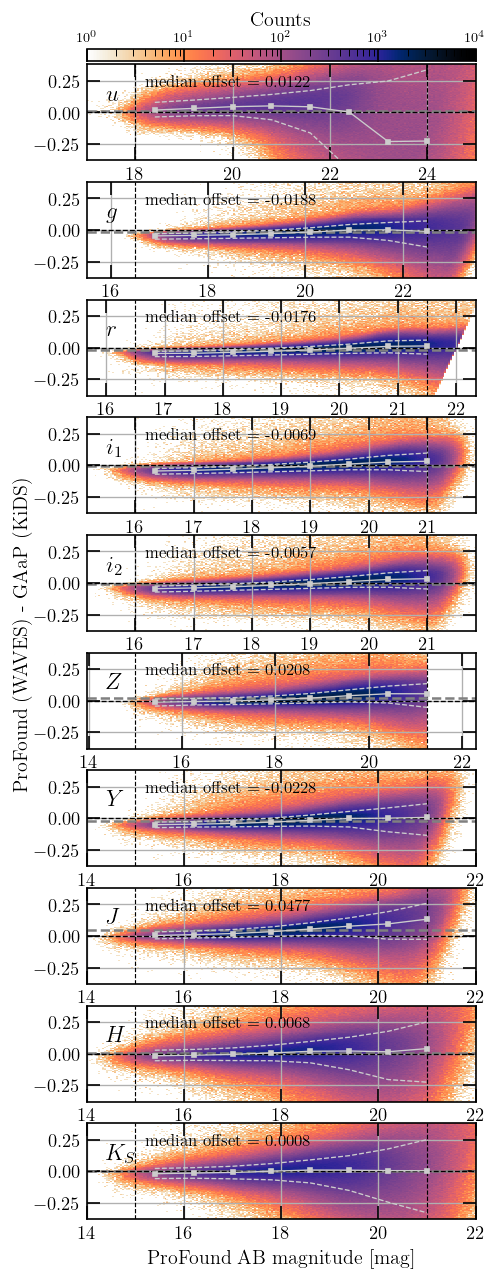}
	\caption{Comparison of WWN and WWS photometry based on \textsc{ProFound} measurements versus KiDS GAsP-based DR5 measurements for stars limited to $Z<21.25$. The light grey solid and dashed lines show the running median and $1\sigma$ with the median offset indicated in each panel. }
	\label{fig:WidevKiDS}
\end{figure}

\begin{figure}
	\centering
	\includegraphics[width=85mm]{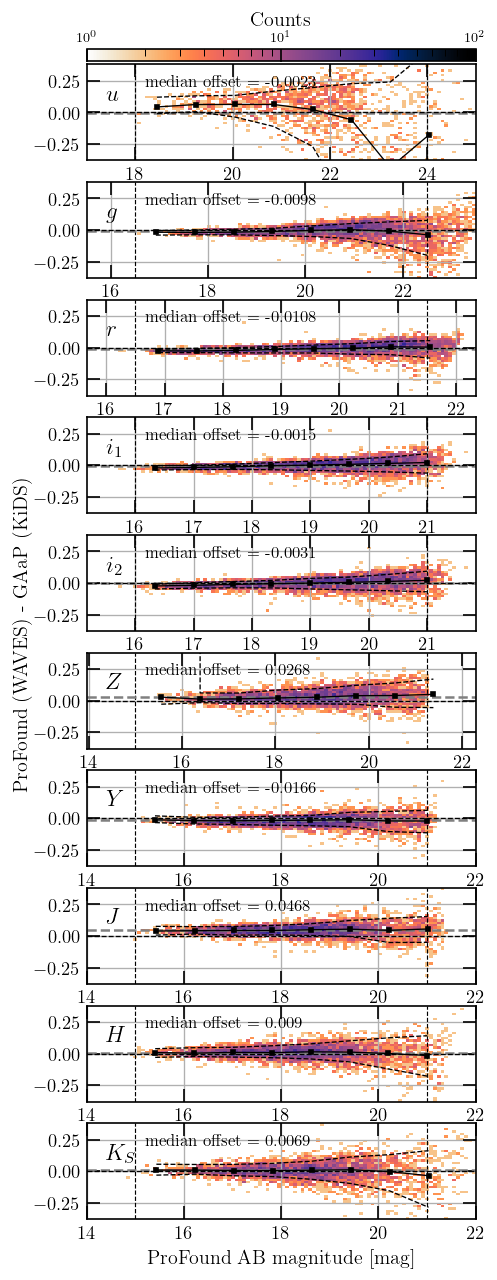}
	\caption{As for Fig.\ref{fig:WidevKiDS} but for the combined DDF fields. }
	\label{fig:DDFvKiDS}
\end{figure}

Fig.~\ref{fig:WidevKiDS} shows a comparison of the WAVES final photometry against the KiDS Data Release 5 final photometry \citep{wright2024}. 
Both data sets have been corrected for Galactic extinction (albeit with slightly different attenuation coefficients). 
Each panel of the figure shows the classic ``trumpet" plot of the magnitude in the WAVES band minus the magnitude in the KiDS band. 
Only objects classified as stars are shown, and the fitting ranges are bounded by the vertical dashed black lines with the reported mean, median and MAD (mean absolute deviation) statisics shown within each panel. The black solid and dashed lines show the running median and quartiles, with the median offset plotted as a dashed orange line.  

While this is essentially the same data, bar re-pixelation, the analysis process is quite distinct. For WAVES we use {\sc ProFound} as described above, while the KiDS DR5 uses GAaP photometry \citep{kuijken2008}. GAaP photometry is best described as a Gaussian-aperture-and-PSF flux, i.e., the object is modified to reproduce a perfect Gaussian distribution for a point source and then the flux inside a fixed aperture recorded. 
For extended objects, i.e., galaxies and flooded stars, this will underestimate fluxes significantly. 
Bright stars will have their fluxes underestimated (as more flux will fall outside the imposed aperture) but fainter stars will be close to total.
This is reflected in the slight trends seen with WAVES typically recovering brighter values for brighter stars (e.g., 0.05 mag in $r$ at $19^{th}$ mag) and comparable magnitudes close to our limits. For clarity we only show objects that have a WAVES $Z$ mag above 21.2 (which falls between the wide spectroscopic cut of $Z<21.1$ and the deep spectroscopic cut of $Z<21.25$).

Note two $i$ bands are shown as they are kept distinct in KiDS DR5, but in WAVES we combine the $i_1$ and $i_2$ data ($i_1$ being the first pass and $i_2$ the second). Formally the zero-point offsets for WWN and WWS are provided in Table \ref{tab:Zeropoints}. 
The values for the combined regions are shown on Fig. \ref{fig:WidevKiDS} directly. 
One would expect the $u$-band value to be within $\pm 0.05$ and the other values to be within $\pm 0.03$. 
In general the values do fall within this range, with the exception of the $u$ and $J$ bands that have slightly elevated zero-point offsets, noting however that these offset estimates are dependent on the choice of the fitting ranges implemented in Fig. \ref{fig:WidevKiDS}. 
At this point we consider our photometry to be consistent with KiDS DR5 and consistent between WWN and WWS.

For the Deep Drill Fields, some zero-point drift will have been introduced by the zero-point alignment process. For WD02, WD03 and WD10 we use KiDZ data to determine this offsets and implement a zero-point change to return the zero-point offset as compared to KiDS to be consistent with the mean of WWN and WWS. For WD01 we use one of our VST observations passed through the KiDS pipeline and for which GAaP photometry was measured. Fig. \ref{fig:DDFvKiDS} shows the equivalent ``trumpets" for the combined DDFs with the individual final zero-point offsets, after for the DDF zero-points, as given in Table \ref{tab:Zeropoints}.

\begin{table}
	\centering
	\caption{Derived zero-point offsets between WAVES and KiDS DR5 for WAVES-Wide, and WAVES and KiDZ for WAVES-DDFs. }
	\label{tab:Zeropoints}
	\begin{tabular}{l | ccc}
		\hline
		Band & {WWN} & {WWS} & {DDFs} \\
		\hline
		$u$   & 0.032 & 0.069 & 0.047 \\
		$g$   & $-0.017$ & 0.000 & $-0.009$ \\
		$r$   & $-0.010$ & 0.003 & $-0.007$ \\
		$i_1$ & $-0.003$ & 0.012 & 0.006 \\
		$i_2$ & $-0.002$ & 0.014 & 0.004 \\
		$Z$   & 0.015 & 0.032 & 0.023 \\
		$Y$   & $-0.024$ & $-0.013$ & $-0.018$ \\
		$J$   & 0.040 & 0.049 & 0.044 \\
		$H$   & 0.000 & 0.011 & 0.007 \\
		$K_s$ & 0.004 & 0.008 & 0.006 \\
		\hline
	\end{tabular}
\end{table}

From the above we consider WWN, WWS, and the DDF fields to be consistent and demonstrably consistent with KiDS DR5 (which includes VST and VISTA) to within a few tenths of a magnitude (as listed above).

\subsection{Photometry Quality}

\begin{figure}
	\centering
	\includegraphics[width=85mm]{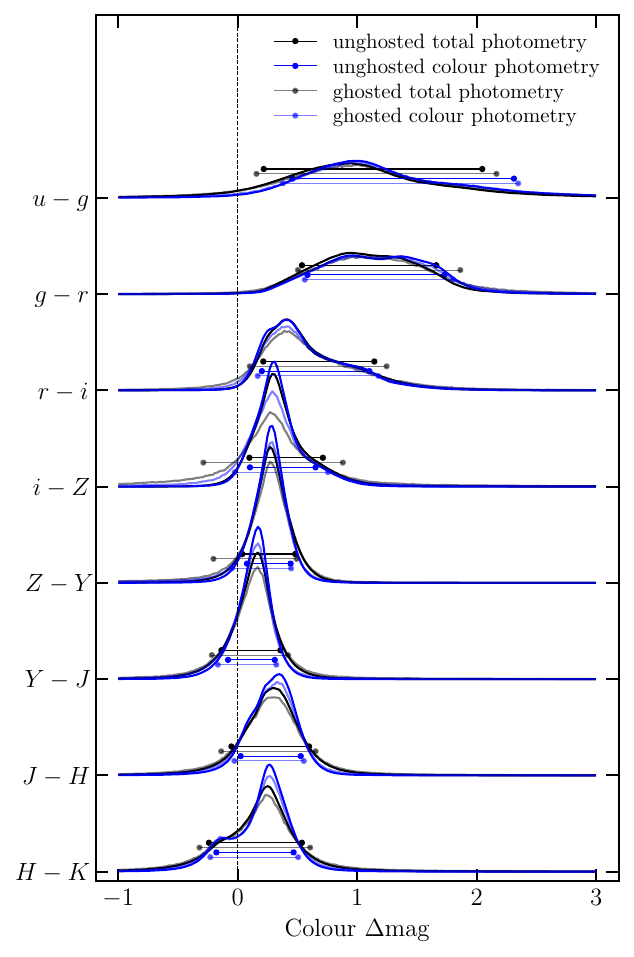}
	\caption{Distributions of colours for non-masked, non-artefact, non-star sources in the WWN and WWS regions for sources with $Z<21.1$. Horizontal lines show the 1$\sigma$ spread of colours for each photometric subset. In general, the unghosted colour photometry results in the tightest colours.  }
	\label{fig:ColourDistribution}
\end{figure}

Fig. \ref{fig:ColourDistribution} shows the distributions of colours in neighbouring bands for the ghosted and unghosted sources, as well as the colour versus total photometry. Here, a higher and narrower peak is indicative of cleaner photometry. It is evident that the colour photometry is generally cleaner than the total photometry (as would be expected), and furthermore the sources in the ghosted regions do tend to have poorer photometry quality than sources in the non-ghosted regions. 

Despite the fact that the ghosting originates from the VST bands, it is evident that the ghosted regions also have poorer photometric quality in the VISTA bands as well. This is likely driven by the proximity of these sources to bright stars. 

\subsection{Adequacy of masking}

A critical aspect of the photometry catalogue preparation is the masking and artefact flagging. Masking is essential to remove artefacted or problematic sources, and to create accurate estimates of the surveyed area. 
Here we assess the average overdensity of sources around bright stars, to assess the extent to which we are sufficiently masking the regions around stars, and also identifying the artefacts around the stars. 

\begin{figure}
	\centering
	\includegraphics[width=90mm]{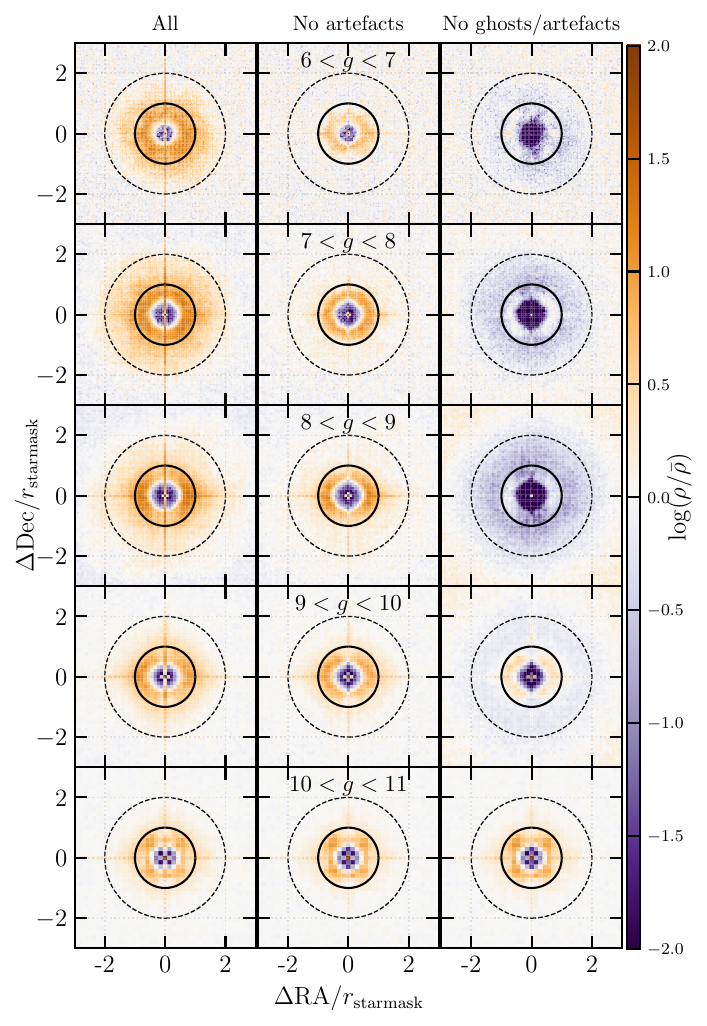}
	\caption{Overdensity of sources around stars in different magnitude bins in the WWS region. The solid circle shows the extent of the starmask, and the dashed circle shows the region used to identify the mean density $\bar{\rho}$ in these plots. }
	\label{fig:StarSourceOverdensity}
\end{figure}

We do this by identifying all Gaia-detected stars, and identifying the density of sources surrounding them in magnitude bins. 
Fig. \ref{fig:StarSourceOverdensity} shows the average overdensity of sources around Gaia stars in different magnitude bins, relative to the starmasking radius at that magnitude. 
The overdensity is computed relative to the mean density outside of the dashed circle (twice the starmasking radius), which we denote as $\bar{\rho}$. 
The first column shows all non-duplicated sources, while the second column removes all detected artefacts, and the third column additionally removed sources in the ghostmask region. 
All sources that fall within the starmask are those within the solid circle. 

From Fig. \ref{fig:StarSourceOverdensity} it can be seen that any additional detections in the ghosted regions are mostly flagged as artefacts, as shown by the substantial reduction in overdensity of sources outside the solid circle (showing the extent of the starmask) between the first and second columns. 
It is notable however, that some contamination in this region remains. This contamination is entirely removed when also excluding all sources in the catalogue flagged as belonging to the ghostmask region (third column). 
The starmask region in general is sufficient to filter out all sources related to stars that parade as astrophysical sources, except for a smaller number of sources that result from the star's diffraction spikes. 

\subsection{Missing Data}

Due to gaps in imaging coverage, there are sources for which no flux measurements have been made in specific bands. 
For non-artefact sources that are non-duplicated, non-masked, non-starmasked, flagged as either galaxies or ambiguous, and have $Z<22$, we identify the fraction of sources that have imaging coverage, as well as the fraction that are detected at both the $1\sigma$ and $5\sigma$ level. 
These values are provided in Table \ref{tab:AvailableData}. 

\begin{table}
	\caption{Detection fractions for galaxies/ambiguous sources with $Z<22$.}
	\label{tab:AvailableData}
	\begin{tabular}{c | ccc}
		\hline
		Band & Fraction & $1\sigma$ Fraction & $5\sigma$ Fraction \\
		\hline
$FUV$ & 0.883 & 0.692 & 0.634 \\
$NUV$ & 0.952 & 0.804 & 0.722 \\
$u$ & 0.995 & 0.710 & 0.130 \\
$g$ & 0.999 & 0.961 & 0.684 \\
$r$ & 0.999 & 0.996 & 0.931 \\
$i$ & 1.000 & 0.992 & 0.880 \\
$Z$ & 0.997 & 0.997 & 0.993 \\
$Y$ & 0.995 & 0.985 & 0.887 \\
$J$ & 0.999 & 0.984 & 0.849 \\
$H$ & 0.999 & 0.954 & 0.759 \\
$K_s$ & 0.998 & 0.959 & 0.754 \\
$W1$ & 0.997 & 0.989 & 0.983 \\
$W2$ & 0.997 & 0.953 & 0.929 \\
		\hline
	\end{tabular}
\end{table}

\section{WAVES Galaxy Number-counts}
\label{sec:NumberCounts}

The galaxy number-counts (number of galaxies per magnitude per area on sky) are useful for a number of studies, in particular integrated galaxy light measurements  \citep{driver2016}. 
A comparison to previous number-counts also provides a straightforward confirmation test of the derived photometric catalogue. 
In this section we determine the WAVES galaxy number-counts in all photometric bands. 
The full survey areas are computed based on the survey extents presented in Table \ref{tab:subsurveys}, which we reduce by the area covered by the combined stellar mask, ghost mask, and foreground source mask (see Table \ref{tab:coverage} for the effective survey areas). 

\begin{figure}
	\centering
	\includegraphics[width=85mm]{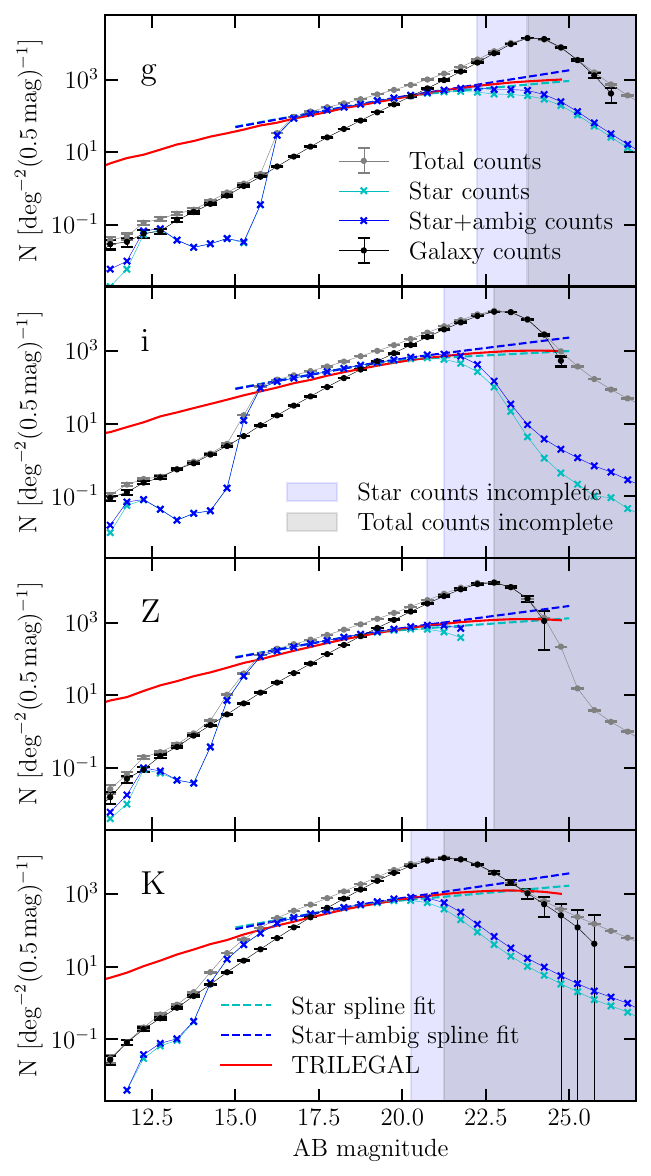}
	\caption{Sample counts for four bands in the WWN region, demonstrating the extraction of galaxy counts from the total counts. The final galaxy counts shown in black include the uncertainty introduced by subtracting both star and star+ambiguous counts from the total and standard Poisson statistical errors. The magnitude ranges where the star and ambiguous counts become incomplete (due to the $Z<22$ limit of the star/galaxy classification) are indicated by the blue shaded region.}
	\label{fig:counts_starsgalaxies_north}
\end{figure}

From the WAVES-Wide input catalogue (generated as outlined in Sections \ref{sec:Data}-\ref{sec:StarGalaxySep}), we now construct the total number counts as shown on Fig. \ref{fig:counts_starsgalaxies_north} as the grey filled circles. 
Using the classifications, as described above, we construct the star counts (cyan crosses) and the star+ambiguous counts (blue crosses). 
At bright magnitudes, the stellar population is highly incomplete due to the starmasking in the catalogue. 
This results in a large dip of the star counts at $g<16$, the effect of which is also evident in the other bands. 
The star-galaxy separation is only valid to $Z\sim 21.25$ mag, due to star classification incompleteness arising from the $Z<22$ limit imposed for star/gal classification. 
This is evident from the $Z$-band subplot in Fig. \ref{fig:counts_starsgalaxies_north}, where the star and star+ambiguous counts cut off sharply at $Z=22$. 
The lower limit for the galaxy counts is defined by subtracting the star+ambiguous count from the total counts, i.e., by assuming that all of the ambiguous objects are stars. 
Similarly we derive the upper limit on the galaxy counts but only subtracting the star counts from the total counts, i.e., by assuming that all ambiguous objects are galaxies. 
We then combine these two measurements whereby the mean provides the measurement, and the range defines the classification uncertainty. 
To determine the final error, we combine this classification error in quadrature with the Poisson error. 
At bright magnitudes, the Poisson error tends to dominate, whereas at faint magnitudes the errors are driven by the star/galaxy classification error. 

To determine the galaxy counts at fainter magnitudes where star/galaxy classification is incomplete, we fit two third-order smooth splines to the star counts and star+ambiguous counts in the magnitude range between the star-masking incompleteness and classification incompleteness (determined by eye), and then use the splines to predict the star and star+ambiguous counts at fainter magnitudes. 
This implicitly assumes that star counts are generally smoothly behaved and do not sharply truncate. 
The fits are shown as the dashed blue and cyan lines with the final set of galaxy counts is shown in black, as for the brighter counts ,the measurement is the mean of the subtraction of the two splines and the range the error. 
A comparison against the \textsc{TRILEGAL} \citep{girardi2012} prediction was made to ensure that the model counts predicted by the spline brackets the \textsc{TRILEGAL} model prediction (shown in Fig. \ref{fig:counts_starsgalaxies_north} as the red lines). 
The \textsc{TRILEGAL} model predictions were constructed by combining the catalogues from three representative positions spanning the middle, and extreme RA positions of each of WWN and WWS. 
These catalogues were generated for $10\,\mathrm{deg^2}$ sub-regions whose centres are listed in Table \ref{tab:trilegal_points}. 
As the \textsc{TRILEGAL} input form restricts the maximum query area to $10\,\mathrm{deg^2}$ per query, the six regions chosen present a total area of $60\,\mathrm{deg^2}$. All six are merged to create model star number counts for comparison with WAVES-Wide. 

\begin{table}
	\caption{\textsc{TRILEGAL} pointing centres displayed alongside the WAVES star counts. 
		All \textsc{TRILEGAL} model regions use an area of $\mathrm{10\,deg^2}$.}
	\label{tab:trilegal_points}
	\begin{tabular}{c|cc}
		\hline
		Field & \multicolumn{2}{c}{\textsc{TRILEGAL} Pointing Centre} \\
		& RA (deg) & Dec (deg) \\ \hline
		WWN & 167.25 & 0.0 \\
		WWN & 191.25 & 0.0 \\
		WWN & 215.00 & 0.0 \\ \hline
		WWS & 340.0 & -31.3 \\
		WWS & 10.8  & -31.3 \\
		WWS & 41.6  & -31.3 \\ \hline
	\end{tabular}
\end{table}

\begin{figure*}
	\centering
	\includegraphics[width=180mm]{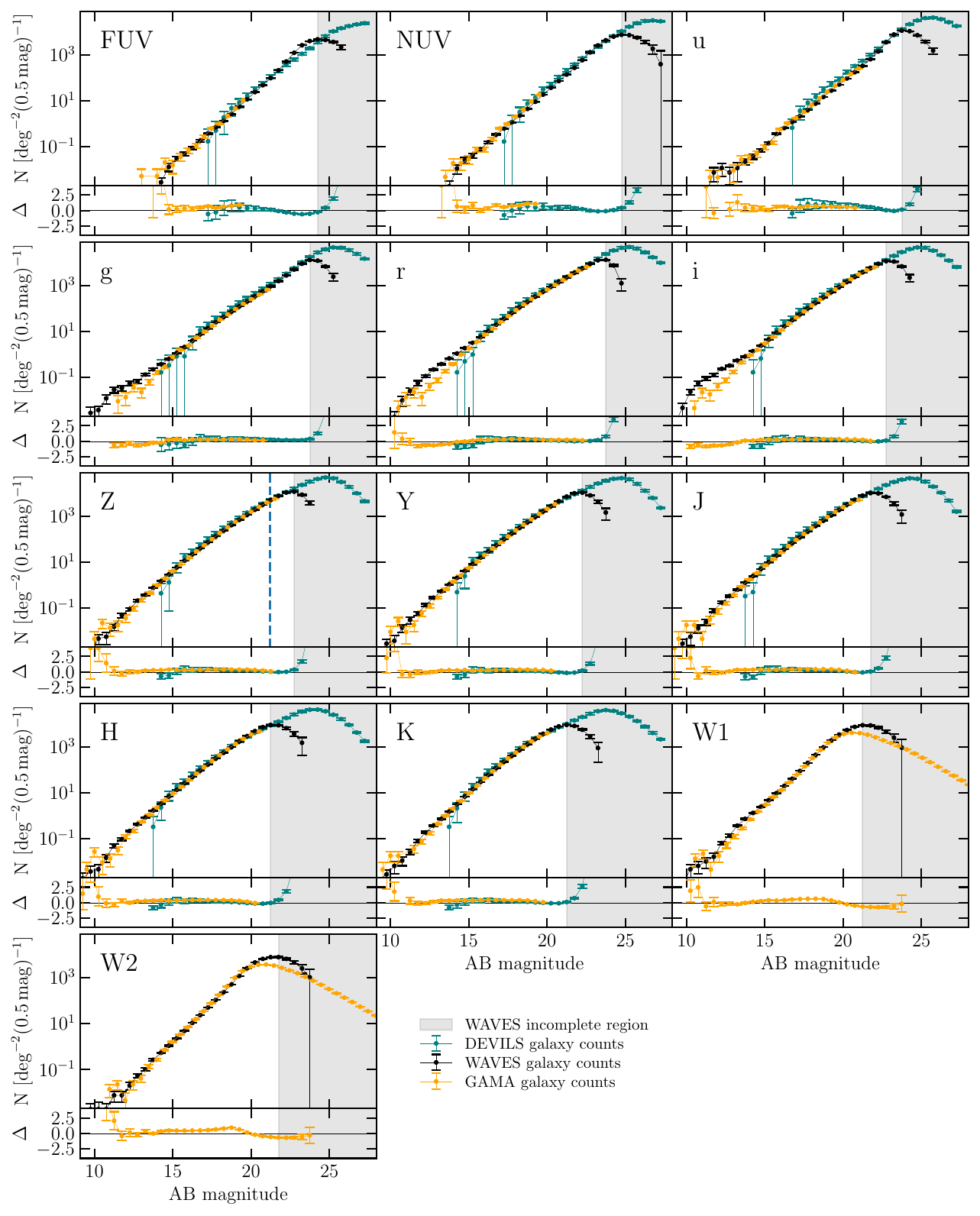}
	\caption{The WAVES-Wide galaxy number counts in all bands, where each panel presents the counts in a separate band. Galaxy counts from DEVILS and GAMA are provided for comparison. Deviations between the WAVES and literature counts are shown in the lower subpanel for each band, where data are available. The grey shaded region in each panel shows the magnitude range over which the WAVES counts are incomplete. }
	\label{fig:wide_counts}
\end{figure*}

In Fig.\,\ref{fig:wide_counts} we compare the WAVES galaxy counts in all bands (black points) to those determined for the GAMA \citep[orange points][]{driver2011, driver2022} and DEVILS \citep[teal points][]{davies2021} surveys. 
We note that each set of galaxy number counts in these presented surveys were generated with \textsc{ProFound}.  
Each wavelength band is shown in its own set of subpanels, with the raw galaxy counts presented in the upper panels, and the relative offset ($\Delta$) from GAMA/DEVILS shown in the lower panels, where $\Delta$ is computed as (DEVILS-WAVES)/WAVES for the DEVILS survey. 
Where the WAVES number counts are incomplete (indicated by a downturning of the counts), the plot has been shaded in grey. 
In general, the agreement is good with the WAVES, GAMA and DEVILS counts showing consistency at the 5\% level (consistent with expectation from cosmic variance, see \citealt{driver2010}).
The slight excess in number counts at the faint end observed in the FUV is potentially a consequence of Eddington bias, where larger uncertainties in the photometry of faint sources result in a spilling of faint sources into brighter bins. 
A similar effect was noted in the NIR number counts in the DEVILS survey, attributed as a potential consequence of \textsc{ProFound} identifying extra flux in the segments of faint sources, resulting from background sources not detected in the catalogue \citep{davies2018}. 
The fact that this effect is most apparent in the FUV here points to this being an impact of the non-Poissonian noise in the FUV image, which exacerbates the Eddington bias effect. 

\begin{table*}
	\centering
	\caption{WAVES-Wide number counts for $FUV$ - $i$. Provided uncertainties include both Poisson and class error. Bold typeface is used to indicate bins that are incomplete. } 
	\resizebox{\linewidth}{!}{%
	\begin{tabular}{|r | cccccc |}
\hline
		& \multicolumn{6}{c|}{Galaxy number counts [$\rm{deg}^{-2}(0.5 \rm{mag})^{-1}$]} \\ \cline{2-7}
mag & $FUV$ & $NUV$ & $u$ & $g$ & $r$ & $i$  \\
\hline
9.25 &  - &  - & $0.00095\pm{0.00095}$ &  - &  - & $0.00095\pm{0.00095}$ \\ 
9.75 &  - &  - &  - & $0.0028\pm{0.0023}$ &  - & $0.0047\pm{0.003}$ \\ 
10.25 &  - &  - & $0.00095\pm{0.00095}$ & $0.0038\pm{0.0019}$ & $0.0019\pm{0.0013}$ & $0.0236\pm{0.0065}$ \\ 
10.75 &  - &  - & $0.00095\pm{0.00095}$ & $0.0123\pm{0.0052}$ & $0.0099\pm{0.0045}$ & $0.056\pm{0.011}$ \\ 
11.25 &  - &  - & $0.00095\pm{0.00095}$ & $0.0293\pm{0.0083}$ & $0.026\pm{0.0087}$ & $0.091\pm{0.014}$ \\ 
11.75 &  - &  - & $0.0076\pm{0.0046}$ & $0.034\pm{0.0089}$ & $0.058\pm{0.014}$ & $0.129\pm{0.018}$ \\ 
12.25 &  - &  - & $0.0118\pm{0.0067}$ & $0.057\pm{0.014}$ & $0.115\pm{0.015}$ & $0.239\pm{0.021}$ \\ 
12.75 &  - &  - & $0.0076\pm{0.0053}$ & $0.067\pm{0.012}$ & $0.223\pm{0.02}$ & $0.33\pm{0.025}$ \\ 
13.25 &  - & $0.00095\pm{0.00095}$ & $0.0118\pm{0.0089}$ & $0.134\pm{0.016}$ & $0.386\pm{0.027}$ & $0.554\pm{0.032}$ \\ 
13.75 & $0.00095\pm{0.00095}$ & $0.0019\pm{0.0013}$ & $0.0222\pm{0.0065}$ & $0.225\pm{0.021}$ & $0.678\pm{0.036}$ & $0.813\pm{0.039}$ \\ 
14.25 & $0.0028\pm{0.0016}$ & $0.0113\pm{0.005}$ & $0.0369\pm{0.0083}$ & $0.378\pm{0.027}$ & $1.112\pm{0.046}$ & $1.411\pm{0.052}$ \\ 
14.75 & $0.0132\pm{0.0049}$ & $0.026\pm{0.0077}$ & $0.071\pm{0.012}$ & $0.636\pm{0.035}$ & $1.907\pm{0.06}$ & $2.428\pm{0.068}$ \\ 
15.25 & $0.0302\pm{0.0074}$ & $0.0421\pm{0.0098}$ & $0.142\pm{0.016}$ & $1.172\pm{0.047}$ & $3.242\pm{0.078}$ & $4.557\pm{0.093}$ \\ 
15.75 & $0.0501\pm{0.0097}$ & $0.077\pm{0.012}$ & $0.361\pm{0.026}$ & $2.114\pm{0.063}$ & $5.81\pm{0.1}$ & $9.07\pm{0.13}$ \\ 
16.25 & $0.089\pm{0.013}$ & $0.158\pm{0.017}$ & $0.659\pm{0.035}$ & $4.039\pm{0.087}$ & $10.7\pm{0.14}$ & $16.96\pm{0.18}$ \\ 
16.75 & $0.184\pm{0.019}$ & $0.339\pm{0.026}$ & $1.202\pm{0.048}$ & $7.58\pm{0.12}$ & $19.93\pm{0.2}$ & $31.46\pm{0.25}$ \\ 
17.25 & $0.381\pm{0.027}$ & $0.622\pm{0.034}$ & $2.157\pm{0.064}$ & $14.21\pm{0.17}$ & $36.03\pm{0.26}$ & $56.52\pm{0.35}$ \\ 
17.75 & $0.705\pm{0.037}$ & $1.16\pm{0.047}$ & $3.98\pm{0.087}$ & $25.61\pm{0.22}$ & $64.52\pm{0.36}$ & $102.44\pm{0.56}$ \\ 
18.25 & $1.346\pm{0.052}$ & $2.273\pm{0.066}$ & $7.69\pm{0.12}$ & $43.63\pm{0.29}$ & $114.66\pm{0.53}$ & $180.4\pm{1.2}$ \\ 
18.75 & $2.7\pm{0.08}$ & $4.477\pm{0.094}$ & $15.0\pm{0.17}$ & $74.26\pm{0.42}$ & $198.56\pm{0.94}$ & $310.9\pm{3.4}$ \\ 
19.25 & $5.63\pm{0.12}$ & $9.17\pm{0.14}$ & $28.14\pm{0.24}$ & $125.32\pm{0.71}$ & $335.3\pm{2.5}$ & $525.7\pm{9.6}$ \\ 
19.75 & $11.69\pm{0.19}$ & $18.87\pm{0.21}$ & $51.8\pm{0.37}$ & $207.1\pm{1.8}$ & $554.6\pm{7.9}$ & $875.9\pm{23.6}$ \\ 
20.25 & $24.16\pm{0.28}$ & $37.61\pm{0.34}$ & $95.9\pm{0.66}$ & $348.5\pm{11.3}$ & $919.8\pm{37.0}$ & $1477.8\pm{65.9}$ \\ 
20.75 & $48.37\pm{0.42}$ & $73.24\pm{0.58}$ & $180.2\pm{3.1}$ & $574.4\pm{28.1}$ & $1462.7\pm{67.5}$ & $2439.9\pm{111.2}$ \\ 
21.25 & $98.91\pm{0.7}$ & $141.15\pm{0.86}$ & $339.2\pm{9.0}$ & $954.1\pm{56.7}$ & $2337.9\pm{108.8}$ & $3895.5\pm{169.3}$ \\ 
21.75 & $216.1\pm{1.5}$ & $278.6\pm{1.5}$ & $657.8\pm{20.5}$ & $1611.6\pm{98.7}$ & $3694.1\pm{159.9}$ & $6046.8\pm{238.7}$ \\ 
22.25 & $524.1\pm{4.0}$ & $595.5\pm{3.7}$ & $1430.0\pm{39.3}$ & $2821.8\pm{152.9}$ & $5785.0\pm{220.4}$ & $9071.1\pm{320.7}$ \\ 
22.75 & $1257.5\pm{10.9}$ & $1321.0\pm{9.4}$ & $3594.1\pm{66.2}$ & $5111.8\pm{220.9}$ & $9062.3\pm{291.4}$ & $\mathbf{11856.6\pm{417.3}}$ \\ 
23.25 & $2681.9\pm{25.7}$ & $2637.6\pm{20.8}$ & $7880.1\pm{101.7}$ & $9176.1\pm{305.9}$ & $13009.3\pm{374.3}$ & $\mathbf{11419.7\pm{530.7}}$ \\ 
23.75 & $4093.8\pm{51.8}$ & $4427.5\pm{41.3}$ & $\mathbf{11635.1\pm{147.5}}$ & $\mathbf{13362.5\pm{411.4}}$ & $\mathbf{13672.8\pm{471.1}}$ & $\mathbf{7024.0\pm{663.4}}$ \\ 
24.25 & $\mathbf{4901.2\pm{97.8}}$ & $6365.1\pm{79.2}$ & $\mathbf{11047.6\pm{205.1}}$ & $\mathbf{12467.8\pm{541.7}}$ & $\mathbf{7753.6\pm{583.5}}$ & $\mathbf{2262.6\pm{818.3}}$ \\ 
24.75 & $\mathbf{4575.2\pm{178.7}}$ & $\mathbf{7679.2\pm{144.9}}$ & $\mathbf{7355.9\pm{276.8}}$ & $\mathbf{6987.0\pm{702.0}}$ & $\mathbf{1290.2\pm{714.1}}$ & - \\ 
25.25 & $\mathbf{3737.0\pm{319.0}}$ & $\mathbf{7397.3\pm{240.2}}$ & $\mathbf{3819.4\pm{365.8}}$ & $\mathbf{2476.1\pm{898.6}}$ &  - & - \\ 
25.75 & $\mathbf{2241.5\pm{560.6}}$ & $\mathbf{5749.8\pm{372.6}}$ & $\mathbf{1567.0\pm{475.7}}$ &  - &  - & - \\ 
26.25 &  - & $\mathbf{3713.3\pm{554.7}}$ &  - &  - &  - & - \\ 
26.75 &  - & $\mathbf{1883.3\pm{802.9}}$ &  - &  - &  - & - \\ 
27.25 &  - & $\mathbf{399.8\pm{1138.8}}$ &  - &  - &  - & - \\ 
			\hline
\end{tabular}
}
	\label{tab:counts_1}
\end{table*}

\begin{table*}
	\centering
	\caption{WAVES-Wide number counts for $Z$ - $W2$. Provided uncertainties include both Poisson and class error. Bold typeface is used to indicate bins that are incomplete. } 
	\resizebox{\linewidth}{!}{%
		\begin{tabular}{|r | ccccccc |}
			\hline
			& \multicolumn{7}{c|}{Galaxy number counts [$\rm{deg}^{-2}(0.5 \rm{mag})^{-1}$]} \\ \cline{2-8}
			mag & $Z$ & $Y$ & $J$ & $H$ & $K_{\rm s}$ & $W1$ & $W2$ \\
			\hline
8.75 &  - &  - &  - & $0.00095\pm{0.00095}$ & $0.00095\pm{0.00095}$ &  - & - \\ 
9.25 &  - & $0.00095\pm{0.00095}$ & $0.00095\pm{0.00095}$ & $0.0019\pm{0.0013}$ &  - & $0.00095\pm{0.00095}$ & - \\ 
9.75 & $0.00095\pm{0.00095}$ & $0.0028\pm{0.0016}$ & $0.0028\pm{0.0016}$ & $0.0038\pm{0.0026}$ & $0.0028\pm{0.0016}$ & $0.00095\pm{0.00095}$ & $0.0019\pm{0.0013}$ \\ 
10.25 & $0.0047\pm{0.0021}$ & $0.0038\pm{0.0027}$ & $0.0057\pm{0.0032}$ & $0.0047\pm{0.003}$ & $0.0066\pm{0.0035}$ & $0.0047\pm{0.0028}$ & $0.0019\pm{0.0019}$ \\ 
10.75 & $0.0057\pm{0.0031}$ & $0.0142\pm{0.0051}$ & $0.0132\pm{0.0049}$ & $0.0151\pm{0.0053}$ & $0.0113\pm{0.0046}$ & $0.0066\pm{0.0035}$ & $0.0019\pm{0.0013}$ \\ 
11.25 & $0.0156\pm{0.0055}$ & $0.031\pm{0.01}$ & $0.025\pm{0.007}$ & $0.052\pm{0.0099}$ & $0.0274\pm{0.0072}$ & $0.0104\pm{0.0051}$ & $0.0076\pm{0.0037}$ \\ 
11.75 & $0.05\pm{0.011}$ & $0.059\pm{0.012}$ & $0.08\pm{0.014}$ & $0.099\pm{0.014}$ & $0.082\pm{0.012}$ & $0.0165\pm{0.0067}$ & $0.0076\pm{0.0037}$ \\ 
12.25 & $0.091\pm{0.015}$ & $0.138\pm{0.017}$ & $0.177\pm{0.02}$ & $0.222\pm{0.021}$ & $0.192\pm{0.02}$ & $0.066\pm{0.012}$ & $0.0203\pm{0.0073}$ \\ 
12.75 & $0.212\pm{0.021}$ & $0.286\pm{0.023}$ & $0.337\pm{0.026}$ & $0.433\pm{0.03}$ & $0.381\pm{0.028}$ & $0.139\pm{0.018}$ & $0.054\pm{0.011}$ \\ 
13.25 & $0.378\pm{0.027}$ & $0.542\pm{0.032}$ & $0.636\pm{0.035}$ & $0.868\pm{0.041}$ & $0.745\pm{0.038}$ & $0.378\pm{0.027}$ & $0.102\pm{0.015}$ \\ 
13.75 & $0.773\pm{0.038}$ & $1.09\pm{0.045}$ & $1.293\pm{0.05}$ & $1.735\pm{0.058}$ & $1.559\pm{0.055}$ & $0.746\pm{0.038}$ & $0.268\pm{0.025}$ \\ 
14.25 & $1.506\pm{0.053}$ & $2.101\pm{0.063}$ & $2.521\pm{0.07}$ & $3.404\pm{0.081}$ & $3.256\pm{0.079}$ & $1.357\pm{0.051}$ & $0.541\pm{0.032}$ \\ 
14.75 & $2.971\pm{0.075}$ & $4.237\pm{0.09}$ & $5.069\pm{0.099}$ & $7.05\pm{0.12}$ & $7.07\pm{0.12}$ & $2.518\pm{0.069}$ & $1.105\pm{0.046}$ \\ 
15.25 & $5.96\pm{0.11}$ & $8.53\pm{0.13}$ & $10.24\pm{0.14}$ & $13.76\pm{0.17}$ & $14.73\pm{0.17}$ & $4.848\pm{0.097}$ & $2.322\pm{0.068}$ \\ 
15.75 & $11.81\pm{0.15}$ & $16.21\pm{0.18}$ & $19.54\pm{0.21}$ & $26.43\pm{0.24}$ & $30.28\pm{0.25}$ & $9.99\pm{0.14}$ & $4.917\pm{0.099}$ \\ 
16.25 & $22.34\pm{0.21}$ & $30.27\pm{0.27}$ & $36.55\pm{0.3}$ & $49.91\pm{0.36}$ & $61.67\pm{0.38}$ & $20.4\pm{0.21}$ & $10.94\pm{0.15}$ \\ 
16.75 & $40.56\pm{0.31}$ & $55.17\pm{0.45}$ & $67.82\pm{0.53}$ & $95.07\pm{0.65}$ & $121.75\pm{0.62}$ & $42.2\pm{0.31}$ & $23.79\pm{0.23}$ \\ 
17.25 & $74.49\pm{0.52}$ & $100.34\pm{0.88}$ & $123.5\pm{1.2}$ & $176.9\pm{1.5}$ & $230.6\pm{1.2}$ & $92.25\pm{0.52}$ & $51.29\pm{0.36}$ \\ 
17.75 & $135.7\pm{1.2}$ & $181.4\pm{2.4}$ & $220.6\pm{3.0}$ & $321.4\pm{3.8}$ & $419.6\pm{2.9}$ & $208.14\pm{0.99}$ & $110.35\pm{0.58}$ \\ 
18.25 & $242.9\pm{3.4}$ & $320.0\pm{6.1}$ & $383.3\pm{7.3}$ & $573.7\pm{9.1}$ & $751.3\pm{6.9}$ & $464.5\pm{2.3}$ & $239.5\pm{1.1}$ \\ 
18.75 & $422.7\pm{8.5}$ & $555.5\pm{13.7}$ & $654.8\pm{15.6}$ & $1010.2\pm{19.0}$ & $1337.1\pm{15.0}$ & $993.1\pm{5.4}$ & $529.0\pm{2.4}$ \\ 
19.25 & $712.6\pm{19.0}$ & $955.9\pm{27.6}$ & $1118.9\pm{30.6}$ & $1775.2\pm{37.6}$ & $2325.4\pm{30.7}$ & $1986.7\pm{12.5}$ & $1229.2\pm{6.6}$ \\ 
19.75 & $1186.9\pm{39.3}$ & $1645.4\pm{57.3}$ & $1919.9\pm{61.3}$ & $3058.0\pm{75.8}$ & $3842.7\pm{63.6}$ & $3563.4\pm{30.1}$ & $2669.6\pm{17.9}$ \\ 
20.25 & $2002.2\pm{86.9}$ & $2820.9\pm{116.0}$ & $3277.3\pm{116.4}$ & $5054.2\pm{194.0}$ & $5911.5\pm{114.0}$ & $5622.3\pm{113.9}$ & $4750.6\pm{88.4}$ \\ 
20.75 & $3282.8\pm{136.9}$ & $4662.7\pm{171.0}$ & $5357.0\pm{168.2}$ & $7505.4\pm{292.9}$ & $8135.1\pm{171.2}$ & $7711.6\pm{203.5}$ & $6784.7\pm{164.6}$ \\ 
21.25 & $5217.3\pm{197.8}$ & $7430.9\pm{236.8}$ & $8169.5\pm{228.9}$ & $\mathbf{9347.4\pm{410.3}}$ & $\mathbf{9410.1\pm{241.1}}$ & $\mathbf{9123.9\pm{326.5}}$ & $8064.1\pm{275.3}$ \\ 
21.75 & $8039.6\pm{270.8}$ & $10350.9\pm{314.6}$ & $\mathbf{10493.7\pm{299.3}}$ & $\mathbf{9095.6\pm{547.4}}$ & $\mathbf{8492.5\pm{326.0}}$ & $\mathbf{8928.3\pm{478.1}}$ & $\mathbf{8098.3\pm{421.2}}$ \\ 
22.25 & $11197.6\pm{357.8}$ & $\mathbf{11007.3\pm{406.2}}$ & $\mathbf{10201.3\pm{381.0}}$ & $\mathbf{6740.2\pm{707.0}}$ & $\mathbf{5795.4\pm{428.7}}$ & $\mathbf{7135.8\pm{649.6}}$ & $\mathbf{6824.6\pm{598.4}}$ \\ 
22.75 & $\mathbf{12120.5\pm{461.2}}$ & $\mathbf{8349.0\pm{513.8}}$ & $\mathbf{7191.3\pm{475.3}}$ & $\mathbf{3814.4\pm{892.9}}$ & $\mathbf{2953.3\pm{552.3}}$ & $\mathbf{4772.3\pm{841.4}}$ & $\mathbf{4771.8\pm{810.4}}$ \\ 
23.25 & $\mathbf{8911.9\pm{583.7}}$ & $\mathbf{4455.2\pm{639.9}}$ & $\mathbf{3675.4\pm{584.0}}$ & $\mathbf{1556.9\pm{1109.2}}$ & $\mathbf{926.7\pm{700.8}}$ & $\mathbf{2622.4\pm{1056.8}}$ & $\mathbf{2630.5\pm{1064.0}}$ \\ 
23.75 & $\mathbf{3887.4\pm{728.3}}$ & $\mathbf{1494.2\pm{787.3}}$ & $\mathbf{1226.1\pm{709.0}}$ &  - &  - & $\mathbf{962.2\pm{1299.7}}$ & $\mathbf{1070.5\pm{1367.1}}$ \\ 
			\hline
		\end{tabular}
	}
	\label{tab:counts_2}
\end{table*}

\section{Summary}

We present in detail the methodology of deriving 13-band photometric catalogues across six WAVES regions spanning the $FUV/NUV/u/g/r/i/Z/Y/J/H/K_{\rm s}/W1/W2$ bands, with a coverage of 1,200 square degrees. Similar methodology is applied across the Wide and Deep Drill Field (DDF) regions, with slight differences allowing for the discrepancies in imaging quality. These steps are summarised in brief below:
\begin{itemize}
\item Raw imaging data have been accessed from GALEX, VST, VISTA, and WISE, which have then been warped onto a common pixel scale of 0.3" using a combination of SWarp and \textsc{ProPane}. 
\item Source detection is conducted on a stack of the $r$+$i$+$Z$+$Y$ images using \textsc{ProFound}, where individual images have been masked to avoid the most aggregious artefacts. 
\item Overly fragmented sources are fixed via a combination of automatic defragmentation and visual inspection. 
\item \textsc{ProFound} is used in ``measure" mode to extract photometry in individual bands. 
\item Postprocessing of outputs is conducted to identify detections that are imaging artefacts, identify masked regions (including a starmask around bright stars, a ghostmask to avoid ghosted regions from the VST imaging, and a polygon mask to avoid large foreground sources), derive fibre magnitudes, and implement astrometric correction. Finally, duplicates between neighbouring tiles are identified and flagged. 
\item Star/galaxy separation is conducted to $Z<22$ by combining the outputs of two method of template-based matching. 
\end{itemize}

Finally, we present a range of verifications on the catalogues, followed by a presentation of the galaxy number counts in all 13 photometric bands, which are useful for a range of studies including, for example, studies of the extragalactic background light. 
Combined with the use of photometric redshifts (see Suelves et al. in prep.), the photometric catalogue presented in this paper is a key data product for the WAVES survey and provides the opportunity for a vast wealth of science. 

\section*{Acknowledgements}

We thank the anonymous referee for their careful read of this manuscript, and their helpful feedback. 
We acknowledge the contributions made by the late Tom Jarrett in collating and making available the WISE photometry. 

SPD, SB, AM, and TSL acknowledge support via an ARC Australian Laureate Fellowship (FL220100191). 
LJMD and ASGR acknowledge support from the ARC Future Fellowship scheme (FT200100055 and FT200100375).
JL(iske) acknowledges support by the Deutsche Forschungsgemeinschaft (DFG, German Research Foundation) under Germany’s Excellence Strategy – EXC 2121 “Quantum Universe” – 390833306.
AD acknowledges support by the ERC Consolidator Grant (No. 770935). 
JL(oveday) acknowledges support by the Leverhulme International Fellowship. 
MS acknowledges the support of the Italian Ministry of University and Research (MUR) through PRIN 2022 grant 2022383WFT ``SUNRISE" (CUP C53D23000850006), and by VST funds.
ET was funded by the HTM (grant TK202), ETAg (grant PRG3034) and the EU Horizon Europe (EXCOSM, grant No. 101159513).
SP is supported by the Scientific and Technology Facilities Council (STFC), grant number ST/Y509620/1.
MB and GK are supported by the Polish National Science Center through grant no. 2020/38/E/ST9/00395 and by the Polish Ministry of Science and Higher Education under the agreement no. 2026/WK/06.

WAVES is a joint European-Australian project based around a spectroscopic campaign using the 4-metre Multi-Object Spectroscopic Telescope. The WAVES input catalogue is based on data taken from the European Southern Observatory’s VST and VISTA telescopes (ID 179.A-2004 and ID 177.A-3016). Complementary imaging of the WAVES regions is being obtained by a number of independent survey programmes including GALEX MIS, VST, WISE, Herschel-ATLAS, and ASKAP providing UV to radio coverage. WAVES is funded by the ARC (Australia) and the participating institutions. The WAVES website is \url{https://wavesurvey.org}.

This work was supported by resources provided by the \textit{Pawsey Supercomputing Centre} with funding from the Australian Government and the Government of Western Australia.
Some parts of this work used the \textit{DiRAC Data Intensive service (CSD3)} at the University of Cambridge, managed by the University of Cambridge University Information Services on behalf of the STFC DiRAC HPC Facility (\url{https://www.dirac.ac.uk}). The DiRAC component of CSD3 at Cambridge was funded by BEIS, UKRI and STFC capital funding and STFC operations grants. DiRAC is part of the UKRI Digital Research Infrastructure.

This work has made use of data from the European Space Agency (ESA) mission {\it Gaia} (\url{https://www.cosmos.esa.int/gaia}), processed by the {\it Gaia} Data Processing and Analysis Consortium (DPAC, \url{https://www.cosmos.esa.int/web/gaia/dpac/consortium}). Funding for the DPAC has been provided by national institutions, in particular the institutions participating in the {\it Gaia} Multilateral Agreement.

We have used \textsc{R} \citep{rcoreteam2017} and \textsc{python} for our data analysis, and acknowledge the use of \textsc{Matplotlib} \citep{hunter2007} and \textsc{CMasher} \citep{vandervelden2020} for the generation of plots in this paper. This research made use of \textsc{Topcat} \citep{taylor2005}, \textsc{Pandas} \citep{mckinney2010}, and \textsc{NumPy} \citep{harris2020}, as well as a suite of R packages made available by the \textsc{ProTools} suite \citep{robotham2023}.

\section*{Data Availability}

The WAVES photometry catalogue is available to all WAVES team members, and will be made available to the public in the first WAVES data release. 

WAVES data products exist in two forms: Delivered Information Packs (DIPs), which are internally shared data products, and Released Information Packs (RIPs), which are fully quality controlled data products that are prepared for public data releases, available through \url{https://datacentral.org.au/}.
This paper outlines the creation of the \texttt{photometry\_profound\_base v1} and \texttt{stargalsep\_various\_base v1} RIPs. 

\section*{Author Contributions}

\noindent \textbf{SB, SPD}: Project leads, curation of data and creation of photometry catalogues. 

\noindent \textbf{ASGR}: Development of ProTools suite used for source extraction and analysis. 

\noindent \textbf{SPD, JL(iske), SB, LJMD, ASGR}: WAVES leadership. 

\noindent \textbf{NRN, WJS, JL(oveday)}: Procurement of imaging observations. 

\noindent \textbf{KK, AHW, AD}: Processing of raw VST WAVES observations through KiDS and Astro-WISE pipelines. 

\noindent \textbf{MS}: Processing of raw VST imaging from the ESO archive. 

\noindent \textbf{SPD, AM}: Processing of UV and WISE data

\noindent \textbf{SB, SPD, LJMD, ASGR, RHWC, JET}: Visual defragmentation of WAVES-Wide sources. 

\noindent \textbf{AHW}: Provision of code to compute ghost positions for stars in VST imaging. 

\noindent \textbf{TC, LJMD}: Contributions towards the development of star/galaxy separation strategies. 

\noindent \textbf{IB, ET}: Template matching for star/galaxy separation

\noindent \textbf{SP}: Creation of survey masks and calculation of survey coverage. 

\noindent \textbf{BB, SP, KD, MB, GK}: Catalogue testing and analysis. 

\noindent \textbf{ST}: Computation of number counts. 

\noindent \textbf{TSL}: Development of quality control systems for the resulting catalogues.  

\noindent \textbf{SP, AHW, IB}: Formal quality control of photometry catalogues. 

\noindent \textbf{JL(iske)}: Formal quality control of star/galaxy separation catalogues. 

\bibliographystyle{mnras}
\bibliography{ZoteroLibrary}

~

\appendix

\section{ProFound calls}
\label{sec:ProFoundCalls}

\subsection{Source Detection}
\label{sec:ProFoundCallsDetect}

The detection phase was conducted using \textsc{ProFound} \texttt{v1.16.0}, and the call \textsc{ProFound} is given below. 

\begin{lstlisting}
	profoundProFound(image=stack$image+stack_sky$image, 
	header=kids_r$hdr, 
	sky=stack_sky$image, 
	skycut = 1.5, 
	pixcut = 9, 
	ext = 1, 
	tolerance = 15, 
	reltol = -10, 
	keepsegims = TRUE, 
	magzero = stack$magzero, 
	dotot = TRUE, 
	docol = TRUE, 
	dogrp = FALSE, 
	verbose = TRUE, 
	boxiters = 4, 
	box=100, 
	grid = 50, 
	roughpedestal = TRUE, 
	stats = TRUE, 
	groupstats = TRUE, 
	mask = 0, 
	app_diam = 1.4, 
	fluxtype = 'Jansky', 
	SBdilate=2, 
	redosky=FALSE) 
\end{lstlisting}

\subsection{Measurement of multi-band photometry}
\label{sec:ProFoundCallsMeasure}

The ProFound call used to extract photometry across the multiple bands using the segmentation map in WAVES-Wide defined in the detection phase is given below. 
\begin{lstlisting}
	profoundMultiBand(
	inputlist=InputImages, 
	segim_orig=fixed_segim_orig,  
	segim = fixed_segim,
	skycut = 2.0,  
	pixcut = 13, 
	ext = 1,
	tolerance = 15, 
	reltol = -10, 
	cliptol = 100, 
	iters_det = 6, 
	iters_tot = c(2,2,2,2,2,2,2,2,2,2,2,3,3),  
	totappend='t', 
	sizes_tot = c(5,5,5,5,5,5,5,5,5,5,5,15,15), 
	colappend='c', 
	detectbands=NULL, 
	multibands=c('FUV','NUV','u','g','r','i','Z','Y','J',
	'H','K','W1','W2'), 
	keepsegims = TRUE, 
	magzero = c(23.9,23.9,0,0,0,0,30,30,30,30,30,
	23.183,22.819), 
	dotot = TRUE, 
	docol = TRUE, 
	dogrp = TRUE, 
	verbose = TRUE, 
	box = c(100,100,100,100,100,100,100,100,100,100,100,
	200,200),
	boxiters = 4, 
	boxadd = c(50,50,50,50,50,50,50,50,50,50,50,50,50), 
	grid = c(50,50,50,50,50,50,50,50,50,50,50,50,50), 
	roughpedestal = TRUE, 
	redosegim = FALSE, 
	deblend = FALSE,
	groupstats = TRUE,
	mask = 0, 
	SBdilate = 1.0, 
	SBN100 = 100, 
	app_diam = 1.4,#4MOST fibre aperture, 
	fluxtype = 'Jansky'  
	)
\end{lstlisting}
The full measure script is available at \url{https://github.com/SabineBellstedt/WAVES-Photometry-Scripts/blob/main/Wide/profound_waves_measure.r}. 

The call used to measure the multi-band photometry in the DDF regions identical to the Wide region, except for the zeropoint values, which are presented below:
\begin{lstlisting}
	magzero = c(23.9, 23.9, 23.9, 23.9, 23.9, 23.9, 23.9, 23.9, 23.9, 23.9, 23.9, 23.183, 22.819), 
\end{lstlisting}

The full measure script is available at \url{https://github.com/SabineBellstedt/WAVES-Photometry-Scripts/blob/main/DDF/profound_wavesDDF_measure_riZY.r}. 

\section{WWS}

\begin{figure*}
	\centering     
	\includegraphics[width=\textwidth]{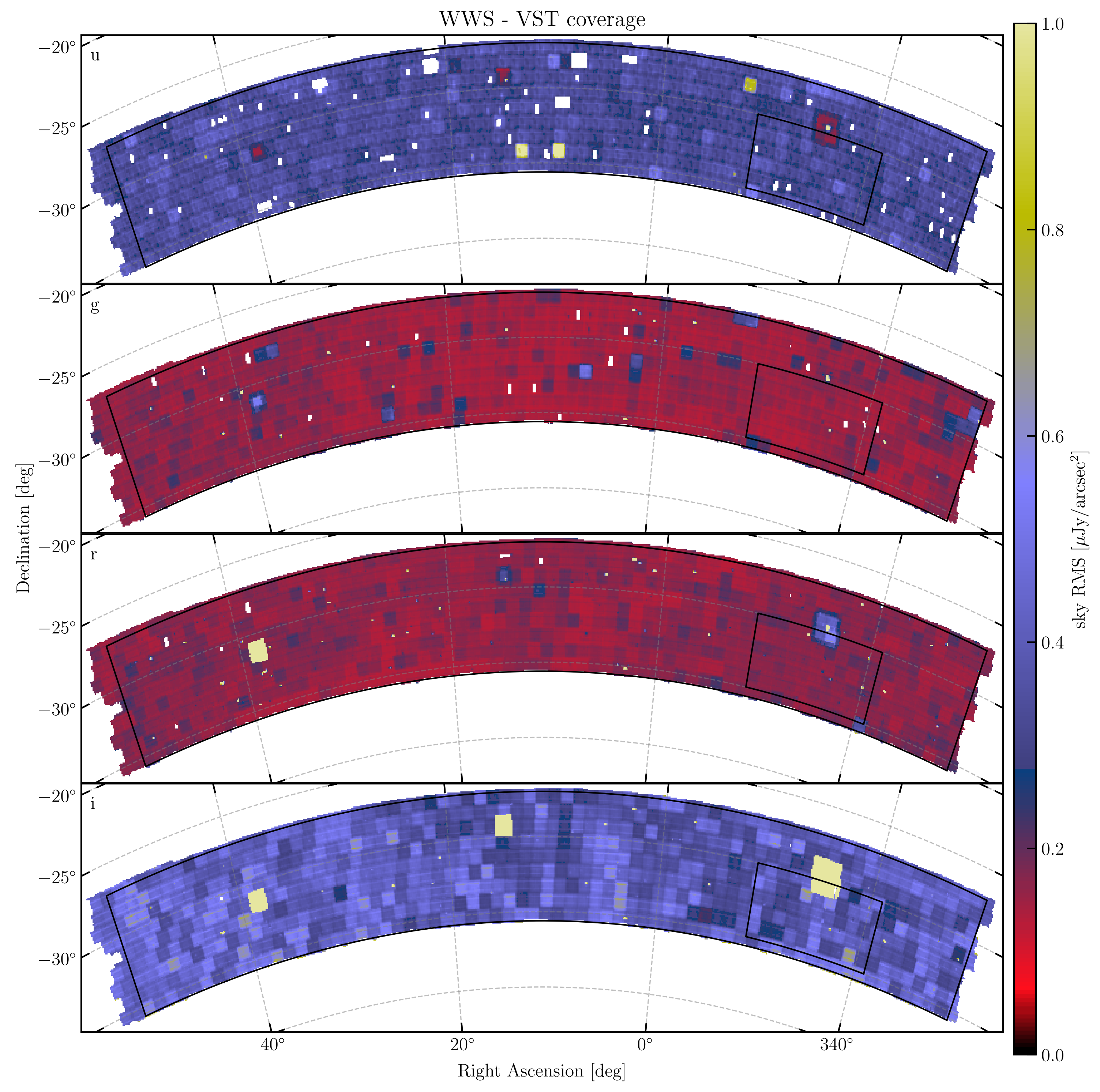}
	\caption{As Fig. \ref{fig:TilingWAVES-N_VST}, but for WWS. }
	\label{fig:TilingWAVES-S_VST}
\end{figure*}

\begin{figure*}
	\centering     
	\includegraphics[width=\textwidth]{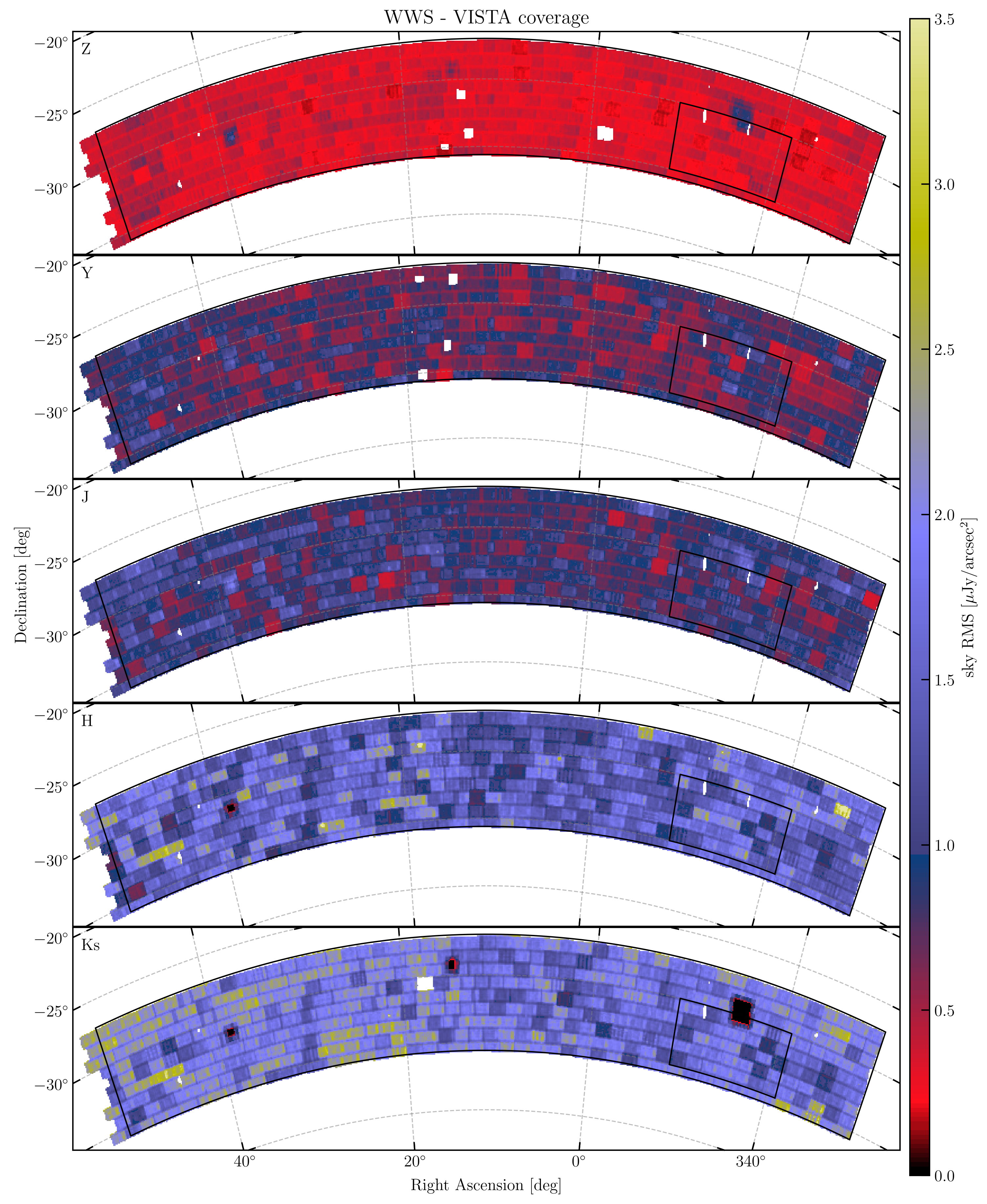}
	\caption{As Fig. \ref{fig:TilingWAVES-N_VISTA}, but for WWS. }
	\label{fig:TilingWAVES-S_VISTA}
\end{figure*}

\begin{figure*}
	\centering     
	\includegraphics[width=\textwidth]{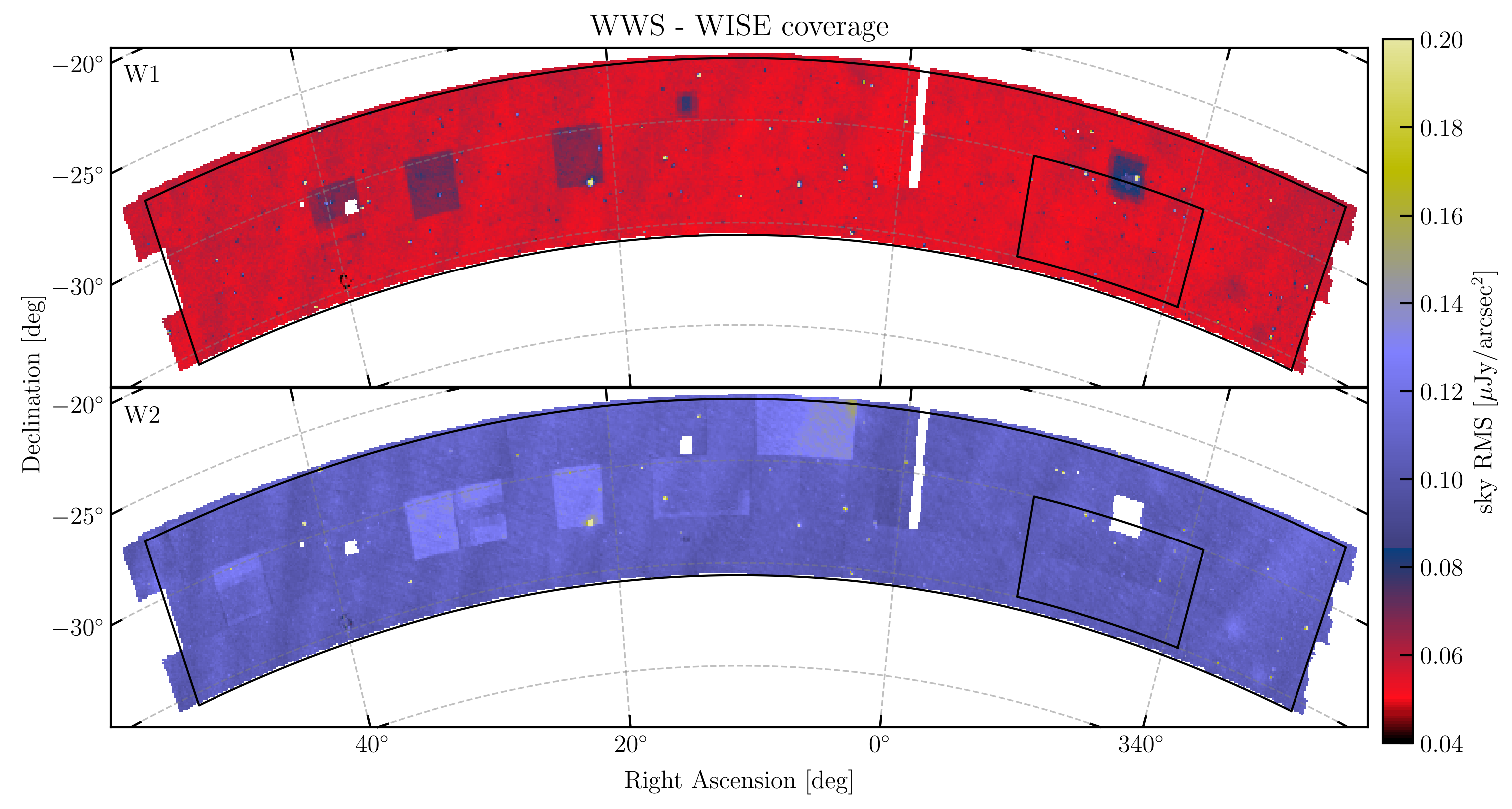}
	\caption{As Fig. \ref{fig:TilingWAVES-N_WISE}, but for WWS. }
	\label{fig:TilingWAVES-S_WISE}
\end{figure*}

\begin{figure*}
	\centering     
	\includegraphics[width=\textwidth]{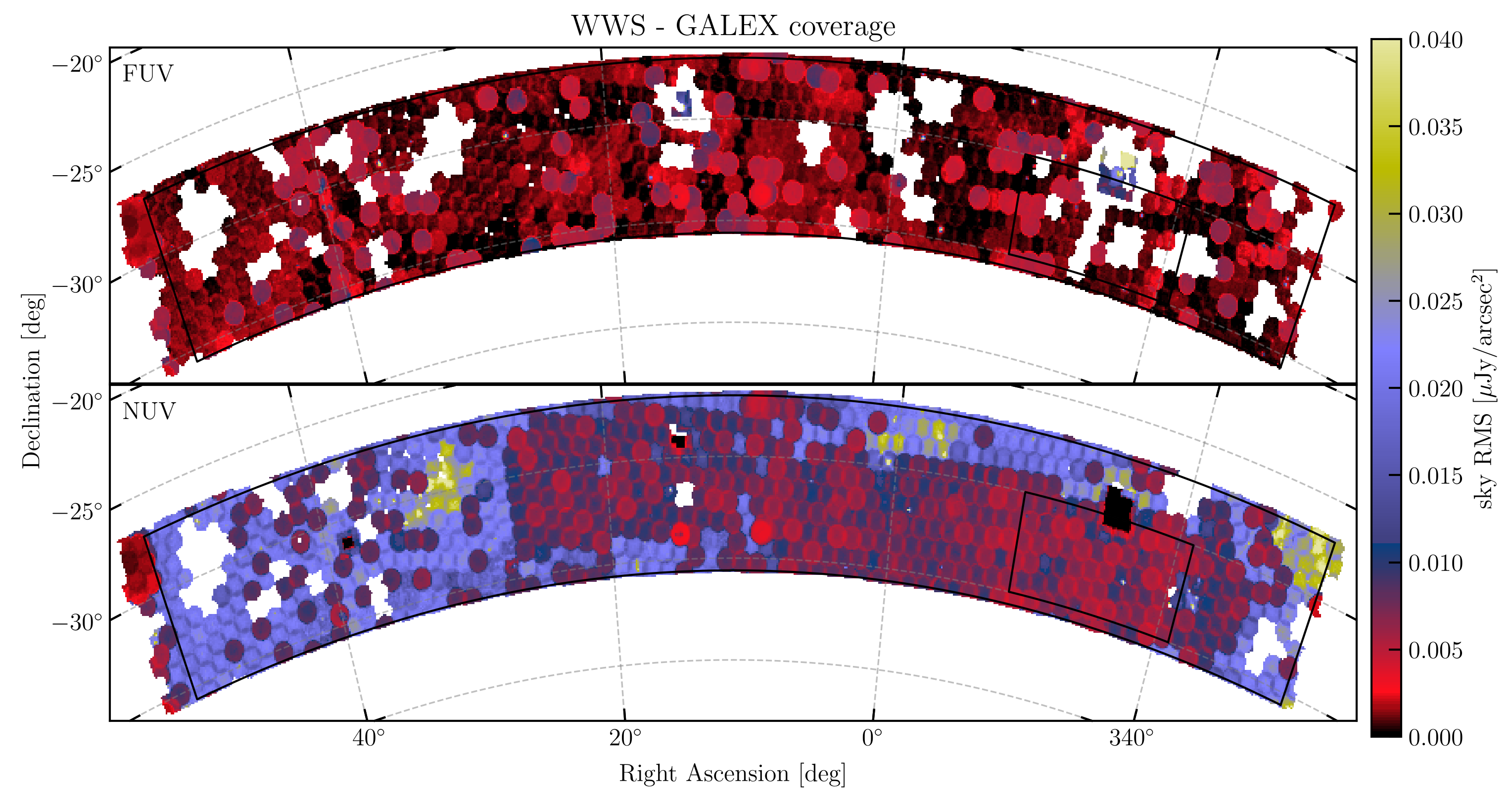}
	\caption{As Fig.  \ref{fig:TilingWAVES-N_GALEX}, but for WWS. }
	\label{fig:TilingWAVES-S_GALEX}
\end{figure*}

\begin{figure*}
	\centering
	\includegraphics[width=180mm]{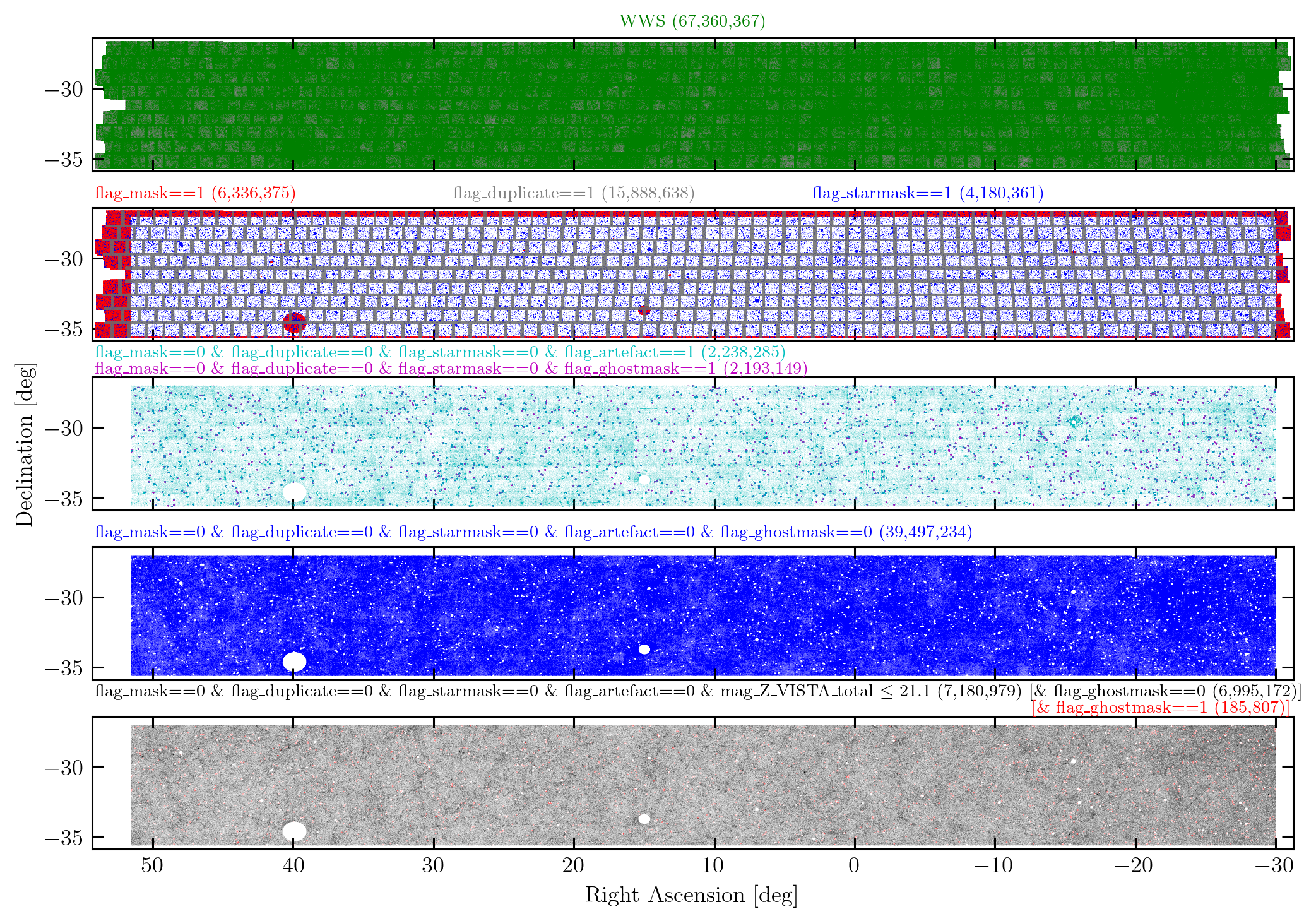}
	\caption{ As Fig. \ref{fig:DataFlow_WAVES-N}, but for WWS. }
	\label{fig:DataFlow_WAVES-S}
\end{figure*}

\begin{figure*}
	\centering
	\includegraphics[width=180mm]{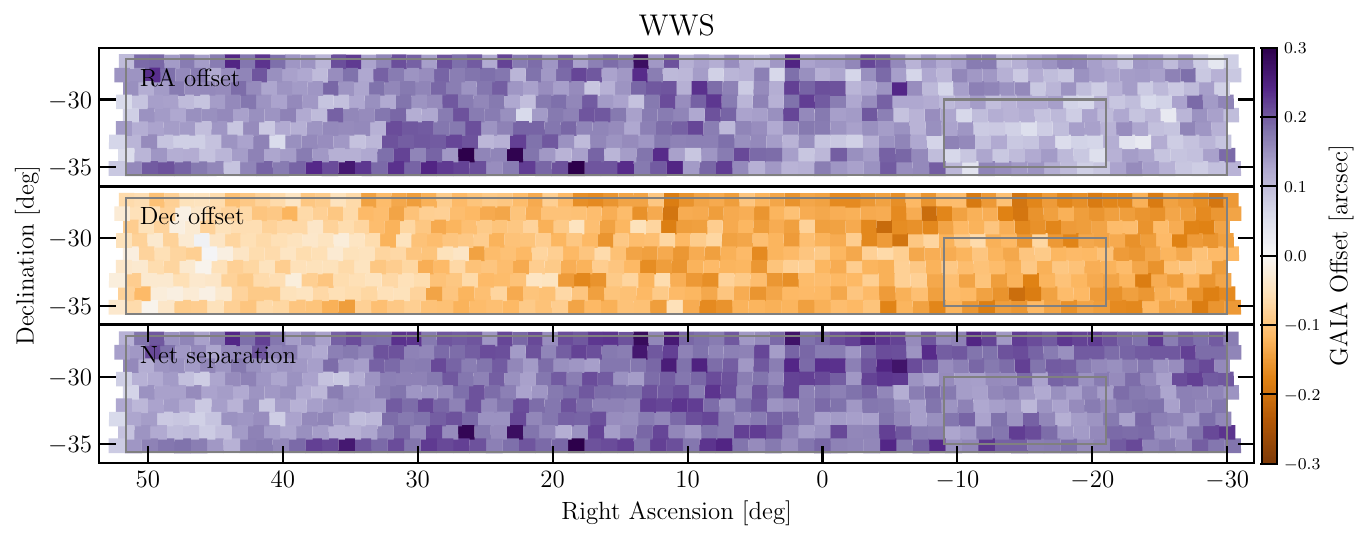}
	\caption{As Fig. \ref{fig:AstrometricCorrectionWAVESN}, but for WWS. }
	\label{fig:AstrometricCorrectionWAVESS}
\end{figure*}

To avoid the proliferation of large plots in the main body of this paper, detailed diagnostic plots for WWS are provided here showing the band coverage in Figs. \ref{fig:TilingWAVES-S_VST} - \ref{fig:TilingWAVES-S_GALEX}, the use of flags to depict the data flow in Fig. \ref{fig:DataFlow_WAVES-S}, and the extent of required shifts when making astrometric corrections in Fig. \ref{fig:AstrometricCorrectionWAVESS}.

\section{Glossary}

For easy reference, common acronyms (including surveys and telescopes) are expanded and described in Table \ref{tab:acronym}. Note that until 2020 `LSST' was the name of the facility, i.e.\ the Large Synoptic Survey Telescope. This facility is now known as the Vera C. Rubin Observatory, and LSST has been re-purposed as the name of the main survey to be conducted (as detailed in Table \ref{tab:acronym}).

\begin{table*}
	\caption{Quick reference for common astronomy acronyms, surveys, telescopes, and techniques used throughout this paper.}
	\begin{center}
		\resizebox{\linewidth}{!}{%
		\begin{tabular}{| l | p{5cm} | p{7cm} | l |}
			\hline
			
			Acronym & Expanded & Explanation & Reference (if relevant) \\
			
			\hline
			
			4MOST & 4m Multi-Object Spectroscopic Telescope & 2400 multi object spectrograph upgrade to VISTA & \citet{dejong2019} \\
			2dFGRS & 2-degree Field Galaxy Redshift Survey & Galaxy redshift survey conducted on the AAT & \citet{colless2001} \\
			AAT & Anglo Australian Telescope & 4m optical telescope in Australia & \\
			ASKAP & Australian Square Kilometre Array Pathfinder & Precurser facility for the SKA & \citet{johnston2008} \\
			ATCA & Australia Telescope Compact Array & Array of six 22m diameter antennas in Australia &  \\
			COSMOS & Cosmic Evolution Survey & Multi-facility survey targeting a $\sim$2 square degree field & \citet{koekemoer2007} \\
			CPU & Central Processing Unit & Processing core on a computer (usually one of many) & NA \\
			DDF & Deep Drill Field & & NA \\
			DEEP2 & Deep Extragalactic Evolution Probe 2 & Galaxy redshift survey conducted on Keck DEIMOS to $z\sim 1$ & \citet{newman2013} \\
			DESI & Dark Energy Spectroscopic Instrument & 5000-fiber multi-object spectrograph on the Mayall 4 m telescope at the Kitt Peak National Observatory & \citet{dey2019} \\
			DEVILS & Deep Extragalactic VIsible Legacy Survey & Major spectroscopic survey on the AAT & \citet{davies2018} \\
			eROSITA & extended Roentgen Survey with an Imaging Telescope Array & X-ray instrument built for the Russian-German mission & \citet{predehl2021} \\
			GAaP & Gaussian Aperture and Photometry & A technique for measuring accurate galaxy colours from images taken under different seeing conditions & \citet{kuijken2008} \\

			GALEX & Galaxy Evolutionary Explorer & UV space telescope & \citet{morrissey2007} \\
			GAMA & Galaxy And Mass Assembly & Major spectroscopic survey on the Anglo Australian Telescope & \citet{driver2011} \\
			KiDS & Kilo-Degree Survey & 1500-square-degree optical imaging survey on the VST & \citet{dejong2013}  \\
			KIDZ & & &  \\
			LSST & Legacy Survey of Space and Time & Major optical survey at the Vera C. Rubin Observatory & \citet{ivezic2019} \\
			NIR & Near Infra-Red & Wavelength range covering approximately 800--2500 nm & NA \\
			MIGHTEE & MeerKAT International GHz Tiered Extragalactic Exploration & Large radio survey of four deep regions on MeerKAT & \citet{jarvis2016} \\
			MIR & Mid Infra-Red & Wavelength range covering approximately 2.5--25 micron & NA \\
			MOONS & Multi-Object Optical and Near-infrared Spectrograph & 1000-fibre optical and NIR spectrograph on the VLT &  \citet{maiolino2020}\\
			MWA & Murchison Widefield Array & Radio telescope based in Western Australia & \citet{tingay2013} \\
			PFS & Prime Focus Spectrograph & Multiplexed fiber-fed optical and NIR spectrograph on the Subaru Telescope & \citet{takada2014} \\
			PSF & Point Spread Function & Profile of a point source (often a star) in an image & NA \\
			SDSS & Sloan Digital Sky Survey & & \citet{york2000} \\
			SED & Spectral Energy Distribution & Electromagnetic radiation of an astronomical source &  \\
			SFM & Scaled Flux Matching & Empirical template-matching technique used for source classification and photometric redshifting & \citet{baldry2021} \\
			SPHEREx & Spectro-Photometer for the History of the Universe, Epoch of Reionization, and Ices Explorer & 20cm space telescope conducting an all-sky NIR spectrophotometric survey & \citet{feder2024}  \\
			SWarp & Stands for Weighted Average Repixelisation Program & Program that resamples and co-adds together FITS images using any arbitrary astrometric projection & \citet{bertin2010} \\
			TOPz & Tartu Observatory Photo-z & Theoretical template matching technique for photo-z estimation & \citet{tempel2025} \\
			UltraVISTA & Ultra Deep Survey with the VISTA Telescope & NIR survey of COSMOS on VISTA & \citet{mccracken2012} \\
			UV & Ultra Violet & Wavelength range covering approximately 100--400 nm & NA \\
			VEILS & VISTA Extragalactic Infrared Legacy Survey & A 9 square degree field observed in $J$ and $Ks$ bands & \citet{honig2017}  \\
			VIDEO & VISTA Deep Extragalactic Observations Survey & Large deep NIR survey on VISTA & \citet{jarvis2013} \\
			VIKING & VISTA Kilo-Degree Infrared Galaxy Survey & Large wide NIR survey on VISTA & \citet{edge2013} \\
			VISTA & Visible and Infrared Survey Telescope for Astronomy& 4m NIR telescope located at Paranal Observatory (Chile) & \citet{sutherland2015} \\
			VOICE & VST Optical Imaging of the CDFS and ES1 Fields & Optical survey of two key fields using VST & \citet{vaccari2016} \\
			VST & Very Large Telescope Survey Telescope & 2.6m optical telescope located at Paranal Observatory (Chile) & NA \\
			WAVES & Wide Area VISTA Extragalactic Survey & Major spectroscopic survey on 4MOST & \citet{driver2019} \\
			WEAVE & WHT Enhanced Area Velocity Explorer & Multiplexed spectroscopic survey facility for the William Herschel Telescope &  \citet{jin2024}\\
			WISE & Wide-field Infrared Survey Explorer & NASA infrared astronomy space telescope &  \citet{wright2010}\\
			WCS & World Coordinate System & Converts image pixels to celestial coordinates & NA \\
			zCOSMOS &  Cosmic Evolution Survey & VLT/VIMOS $0 < z < 3$ redshift survey in the COSMOS field &  \citet{lilly2007} \\
			\hline
		\end{tabular}
	}
	\end{center}
	\label{tab:acronym}
\end{table*}%

\end{document}